\documentclass[12pt,a4paper]{article}
\usepackage{amsmath,amssymb}
\usepackage[text={450pt,650pt},centering]{geometry}
\usepackage{lmodern}
\usepackage[hidelinks]{hyperref}
\hypersetup{
  pdftitle={R-current level of the induced gauge theory for the Higgs-branch CFT2},
  pdfauthor={Bogdan Stefa\'nski, jr.}}
\usepackage{mathtools}
\DeclareMathOperator{\tr}{tr}
\usepackage{xcolor}
\numberwithin{equation}{section}
\usepackage{tikz}
\usetikzlibrary{calc,decorations.pathmorphing,decorations.markings}
\tikzset{%
  scalar/.style={thick,double},
  fermion/.style={thick,double,dashed},
  gluon/.style={thick,double,decorate,decoration={snake,amplitude=.25mm,segment length=1.25mm,post length=0.2mm,pre length=0.2mm}},
  hyp scalar/.style={thick},
  hyp fermion/.style={thick,dashed},
  adj fermion/.style={thick,double,dash pattern=on 0.5mm off 0.5mm},
  aux/.style={thick,double,dotted},
  ghost/.style={thick,double,dash dot},
  idx/.style={semithick,postaction={decorate},
    decoration={markings,mark=at position #1 with {\arrow{stealth}}}},
  idx/.default=0.3,
  flv/.style={thick,densely dotted,color=red!80!black}
}
\newcommand{\jins}[1]{%
  \draw[thick,fill=white] (#1) circle [radius=0.09cm];
  \draw[thick] ($(#1)+(-0.064cm,-0.064cm)$) -- ($(#1)+(0.064cm,0.064cm)$);
  \draw[thick] ($(#1)+(-0.064cm,0.064cm)$) -- ($(#1)+(0.064cm,-0.064cm)$);}

\newcommand{\suL}{\mathrm{SU}(2)_{L}}

\newcommand{\suR}{\mathrm{SU}(2)_{R}}

\newcommand{\suB}{\mathrm{SU}(2)_{\bullet}}

\newcommand{\suC}{\mathrm{SU}(2)_{\circ}}

\newcommand{\fpsiL}{\psi_{L}}
\newcommand{\fpsiR}{\psi_{R}}

\newcommand{\fD}{D_{\rm E}}

\newcommand{\fh}{H}

\newcommand{\flamL}{\lambda_{L}}
\newcommand{\flamR}{\lambda_{R}}

\newcommand{\Jp}{j_{+}}
\newcommand{\lev}{k}
\newcommand{\wreg}{\omega}
\newcommand{\ereg}{\epsilon}

\newcommand{\Nf}{N_f}
\newcommand{\intq}[1]{\mu^{d-D}\!\int\!\frac{d^{D}#1}{(2\pi)^{D}}\,}

\begin{document}
\thispagestyle{empty}
\vspace*{2em}
\begin{center}
  \textbf{\Large\mathversion{bold}
R-current level of the induced gauge theory \\[.5cm] for the Higgs-branch $\mathrm{CFT}_2$}

  \vspace{2em}
  \textrm{\large Bogdan Stefa\'nski, jr.}

  \vspace{4em}
  \begingroup\itshape
  Centre for Mathematics Innovation,\\
  City St George's, University of London,\\
  Northampton Square, EC1V\,0HB, London, UK
  \par\endgroup

  \vspace{1em}
  \texttt{bogdan.stefanski.1@citystgeorges.ac.uk}
\end{center}
\vspace{3em}

\begin{abstract}\noindent

We study the Higgs-branch $\mathrm{CFT}_2$ of the two-dimensional
$\mathcal N=(4,4)$ $U(N_c)$ gauge theory with $\Nf$ fundamental
hypermultiplets and one adjoint hypermultiplet, using Witten's induced
gauge theory description. With BRST quantisation and double
dimensional regularisation, we compute the level of its left-moving
$\suL$ R-current and find $k=N_c\Nf$ up to corrections of order
$1/\Nf$, as anomaly matching predicts. The calculation keeps the
nonlocal induced gaugino propagator in the Feynman diagrams. Although
this propagator vanishes in two dimensions, the gaugino contributes
through an infrared effect, where a fundamental scalar becomes soft.
Since the level depends on the normalisation of the current, we
further verify with the two-fermion Ward identity that the current
gives the fundamental fermions their expected $\suL$ charge.

\end{abstract}

\newpage
{\setcounter{tocdepth}{2}\footnotesize\tableofcontents}
\newpage

\section{Introduction}
\label{sec:intro}

Witten proposed an induced gauge theory to describe the Higgs-branch
$\mathrm{CFT}_2$ near a small-instanton singularity~\cite{Witten:1997yu}.
In the conventional ADHM sigma-model, the vector multiplet is auxiliary
and enforces the D- and F-term constraints. Integrating out the $\Nf$
fundamental hypermultiplets instead makes this multiplet dynamical,
with nonlocal kinetic terms and interactions.\footnote{Matter loops
also induce gauge kinetic terms in large-flavour expansions of QED in
three dimensions~\cite{ChesterPufu}, and in supersymmetric examples
they generate both gauge and gaugino
propagators~\cite{BenvenutiKhachatryan}. In two
dimensions, massless fundamental scalars make these loops infrared
singular.} The resulting induced
$\mathrm{CFT}_2$ ($\mathrm{iCFT}_2$) has a $1/\Nf$ expansion in which
we can study its quantum dynamics directly.

The BRST quantisation and double dimensional regularisation (DDR)
of~\cite{BRST} make this perturbative description precise. In particular,
the gauge fixing justifies the propagator used in the earlier
one-loop anomalous-dimension calculation of the $\mathfrak{so}(4)$
sector~\cite{OhlssonSax:2014jtq}. Here we use this construction to
calculate a protected observable, the level $k$ of the left-moving
$\suL$ R-current. Recovering its anomaly prediction tests whether the
induced diagrams account correctly for the charged degrees of freedom.
The two-fermion Ward identity then gives an independent check of the
current's action on the fields.

Since $k$ is the anomaly coefficient of the holomorphic $\suL$ R-symmetry on the Higgs branch~\cite{Witten:1997yu}, 't~Hooft anomaly matching~\cite{tHooft:1980Naturalness} with the ultraviolet gauge theory fixes it. In the full $U(N_c)$ theory, $\suL$ acts
on both left- and right-moving fermions. We write $\mathcal A_L$ for its
anomaly coefficient, normalised so that one complex left-moving doublet
contributes $+1$, while a right-moving doublet contributes $-1$. As a result, the fundamental hypermultiplets
contribute $N_c\Nf$ left-moving doublets. The left-moving fermion of the adjoint
hypermultiplet and the right-moving gaugino each have one complex doublet
per real colour generator after their reality constraints are imposed.
Their contributions are therefore $+N_c^2$ and $-N_c^2$, respectively, giving
\begin{equation}
\mathcal A_L^{\rm UV}=N_c\Nf+N_c^2-N_c^2=N_c\Nf.
\label{eq:intro-anomaly-count}
\end{equation}
Matching to the infrared theory then gives
\begin{equation}
\mathcal A_L^{\rm UV}=\mathcal A_L^{\rm IR}=k=N_c\Nf.
\label{eq:integrated-display-1}
\end{equation}
If the infrared theory has an unbroken small $\mathcal N=4$ algebra
with $\suL$ as its R-symmetry, its central charge is $c=6k=6N_c\Nf$,
six times the quaternionic dimension of the Higgs branch. It has the
same value as the central charge of the D1--D5 CFT with $N_c$
D1-branes and $\Nf$
D5-branes~\cite{Strominger:1996sh,Maldacena:1997re}.

We now ask how the induced Feynman diagrams reproduce this level. In the $\mathrm{iCFT}_2$, the free fundamental fermion loop with
two current insertions contributes $N_c\Nf$. This term is already present
in the induced action obtained by integrating out the fundamentals.
Similarly, the free adjoint fermion loop contributes $N_c^2$.
These positive terms follow from the usual free-fermion count. On the other hand, the gaugino
has only a nonlocal induced kinetic term, so its contribution cannot be
read off in the same way. We must recover the remaining $-N_c^2$ from
the interacting diagrams. Using the Feynman rules of~\cite{BRST}, collected in
Figure~\ref{fig:rules} of appendix~\ref{app:conv}, we evaluate the diagrams in Figure~\ref{fig:families} and find the expected correction from the following non-zero diagrams~\footnote{Single lines denote fundamental fields and double lines induced fields.
Solid, dashed and wavy lines denote scalars, fermions and the gauge field,
respectively. Circled crosses are current insertions.}
\begin{equation}
\Delta k=N_c^2\left(
\underbrace{\vcenter{\hbox{
\begin{tikzpicture}[scale=0.8,xscale=-1,baseline=-0.5ex]
\useasboundingbox (-1.3,-1.25) rectangle (1.3,1.25);
\draw[hyp fermion] (45:0.7cm) arc (45:315:0.7cm);
\draw[hyp scalar] (315:0.7cm) arc (315:405:0.7cm);
\draw[fermion] (45:0.7cm) -- (315:0.7cm);
\fill (45:0.7cm) circle[radius=0.0625cm];
\fill (315:0.7cm) circle[radius=0.0625cm];
\node at (1.0cm,0) {\scriptsize $\fh$};
\jins{90:0.7cm}
\jins{270:0.7cm}
\end{tikzpicture}
}}
+
\vcenter{\hbox{
\begin{tikzpicture}[scale=0.8,baseline=-0.5ex]
\useasboundingbox (-1.3,-1.25) rectangle (1.3,1.25);
\draw[hyp fermion] (45:0.7cm) arc (45:315:0.7cm);
\draw[hyp scalar] (315:0.7cm) arc (315:405:0.7cm);
\draw[fermion] (45:0.7cm) -- (315:0.7cm);
\fill (45:0.7cm) circle[radius=0.0625cm];
\fill (315:0.7cm) circle[radius=0.0625cm];
\node at (1.0cm,0) {\scriptsize $\fh$};
\jins{90:0.7cm}
\jins{270:0.7cm}
\end{tikzpicture}
}}}_{-2}
+
\underbrace{\vcenter{\hbox{
\begin{tikzpicture}[scale=0.8,baseline=-0.5ex]
\useasboundingbox (-1.3,-1.25) rectangle (1.3,1.25);
\coordinate (xT) at (0,1.05cm);
\coordinate (v1) at (-0.42cm,0.38cm); \coordinate (v2) at (0.42cm,0.38cm);
\coordinate (xB) at (0,-1.05cm);
\coordinate (w1) at (-0.42cm,-0.38cm); \coordinate (w2) at (0.42cm,-0.38cm);
\draw[hyp fermion] (xT) -- (v1);
\draw[hyp fermion] (xT) -- (v2);
\draw[hyp fermion] (xB) -- (w1);
\draw[hyp fermion] (xB) -- (w2);
\draw[hyp scalar] (v1) -- (v2);
\draw[hyp scalar] (w1) -- (w2);
\draw[fermion] (v1) -- (w1);
\draw[fermion] (v2) -- (w2);
\fill (v1) circle[radius=0.0625cm];
\fill (v2) circle[radius=0.0625cm];
\fill (w1) circle[radius=0.0625cm];
\fill (w2) circle[radius=0.0625cm];
\jins{xT}
\jins{xB}
\node at (0,0.2cm) {\scriptsize $\fh$};
\node at (0,-0.2cm) {\scriptsize $\fh$};
\end{tikzpicture}
}}}_{+1}
\right)=-N_c^2.
\label{eq:integrated-display-2}
\end{equation}
These non-zero contributions arise because infrared enhancement from the soft fundamental scalars compensates for the vanishing coefficients in the induced gaugino propagators. Adding the free matter contributions gives, at fixed finite $N_c$,
\begin{equation}
k=N_c\Nf+O(1/\Nf)\,.
\label{eq:intro-level-targets}
\end{equation}
We do not compute the terms of order $1/\Nf$. Anomaly matching
requires them to vanish.

Having obtained the expected level, we check with the two-fermion Ward identity that the current has the expected charge on $\lambda_L$. As we discuss in section~\ref{sec:discussion}, the fundamental and adjoint scalars $H$ and $T$ have engineering dimension zero but logarithmic correlations~\cite{Coleman:1973ci}. This excludes them as dressings of the current and, more generally, as polynomial factors in conformal operators of the $\mathrm{iCFT}_2$.

The parent gauge theory describes $N_c$ D1-branes and $\Nf$
D5-branes when the $T^4$ wrapped by the D5-branes is decompactified,
so that the 5--5 strings decouple. For $\Nf>1$ its Higgs-branch CFT is
related in this limit to the D1--D5 CFT~\cite{AharonyUrbach}. The Higgs and
Coulomb branches of this theory, and the singular CFT where they meet,
are discussed in~\cite{Diaconescu:1997gu,Seiberg:1999xz,Aharony:1999dw},
and the D1--D5 CFT and its moduli
in~\cite{Dijkgraaf:1998gf,Larsen:1999uk,OhlssonSax:2018hgc}. At finite torus
volume, the D1--D5 CFT is dual to string theory on
$\mathrm{AdS}_3\times S^3\times T^4$ with Ramond--Ramond
flux~\cite{Strominger:1996sh,Maldacena:1997re}. The worldsheet theory
is integrable~\cite{Babichenko:2009dk,OhlssonSax:2011ms}, as in the
$\mathrm{AdS}_5/\mathrm{CFT}_4$ case~\cite{Minahan:2002ve}, and its exact
S~matrix is known~\cite{Borsato:2013qpa,Borsato:2014exa,Borsato:2014hja,Lloyd:2014bsa}. Its
spectral problem has been formulated through the Quantum Spectral
Curve (QSC)~\cite{Cavaglia:2021eqr,Ekhammar:2021pys,Ekhammar:2024kzp} and the mirror
thermodynamic Bethe ansatz~\cite{Frolov:2021fmj}. The QSC gave the
first computation of the dimensions of low-lying operators at all
values of the coupling~\cite{Ekhammar:2026ykk}. At weak coupling,
these are consistent with the one-loop integrability of the
$\mathfrak{so}(4)$ sector of the induced
theory~\cite{OhlssonSax:2014jtq}. At strong coupling, they can be
compared with the Neveu--Schwarz--Ramond formalism and string field
theory~\cite{Cho:2018nzg,Alday:2026sft}.

This paper is organised as follows. We review the $\mathrm{iCFT}_2$
and its DDR prescription in sections~\ref{sec:model} and~\ref{sec:scheme}. We then consider the simpler abelian theory $N_c=1$, omitting its free adjoint
hypermultiplet.  We calculate the current two-point function in
section~\ref{sec:strict} and check the current normalisation independently in
section~\ref{sec:ward-identities}. In section~\ref{sec:nonabelian} we restore
the colour factors and adjoint hypermultiplet to obtain the $U(N_c)$ result.
The appendices collect the component conventions and supporting calculations.

\section{The model and the observable}
\label{sec:model}

We first recall how the $\mathrm{iCFT}_2$ is obtained from the parent gauge
theory~\cite{Witten:1997yu} and how we use it for perturbative calculations~\cite{BRST}.

\subsection{The induced theory}
\label{sec:fields}
\label{sec:action}

The parent theory is the two-dimensional $\mathcal N=(4,4)$ $U(N_c)$
gauge theory of $N_c$ D1-branes in the presence of $\Nf$ D5-branes,
with the 5--5 strings decoupled. It has a vector multiplet, $\Nf$
fundamental hypermultiplets and one adjoint hypermultiplet. Suppressing colour and
R-symmetry indices, their fields are
\begin{equation}
\begin{aligned}
V&=(A_\mu,\phi,\psi_L,\psi_R,D),\\
\mathcal H&=(H,\lambda_L,\lambda_R,F),\\
\mathcal T&=(T,\chi_L,\chi_R,G).
\end{aligned}
\label{eq:model-multiplets}
\end{equation}
Here $\phi$ consists of four real scalars, $D$ is an auxiliary triplet,
and $F,G$ are the hypermultiplet auxiliary fields. The UV and IR 
Lagrangians are
\begin{equation}
\mathcal L_{\rm UV}
=\frac{1}{g_{\rm YM}^2}\mathcal L_V+\mathcal L_{\mathcal H}+\mathcal L_{\mathcal T},\qquad
\mathcal L_{\rm IR}=\mathcal L_{\mathcal H}+\mathcal L_{\mathcal T}.
\label{eq:model-uv-ir}
\end{equation}
Their components are given in~(A.1)--(A.3) of~\cite{BRST}. Both
hypermultiplet actions include their couplings to the vector
multiplet. After continuation to Euclidean signature
(appendix~\ref{app:conv}), with $\nabla_\mu=\partial_\mu-iA_\mu$,
$\nabla_\pm=\nabla_1\pm i\nabla_2$ and colour and flavour indices
implicit, the fundamental action is
\begin{equation}
\begin{aligned}
\mathcal L_{{\rm E},\mathcal H}={}&\tfrac12(\nabla_\mu H)^\dagger\nabla_\mu H
 +\tfrac12H^\dagger\phi^I\phi^IH-\tfrac i2H^\dagger D_{\rm E}H\\
&+\bar\lambda_L\nabla_+\lambda_L+\bar\lambda_R\nabla_-\lambda_R
 +\bar\lambda_L\phi^I\gamma^I\lambda_R
 +\bar\lambda_R\phi^I\widetilde\gamma^I\lambda_L\\
&-\sqrt2H^\dagger\bar\psi_R\lambda_L+\sqrt2\bar\lambda_L\psi_RH
 +\sqrt2H^\dagger\bar\psi_L\lambda_R-\sqrt2\bar\lambda_R\psi_LH .
\end{aligned}
\label{eq:LH-euclidean}
\end{equation}
The matrices $\gamma^I$ and $\widetilde\gamma^I$ are given
in~\eqref{eq:phi-gamma-pauli}. The adjoint action enters only through
the kinetic terms~\eqref{eq:adjoint-frame} and
couplings~\eqref{eq:adjoint-mixed} of $\chi$, needed in
section~\ref{sec:nonabelian}. Since $g_{\rm YM}$ has mass dimension
one, Witten argued that $\mathcal L_V$ is irrelevant and should be
dropped along the infrared flow~\cite{Witten:1997yu}. The
vector fields acquire dimensions $\dim(A)=\dim(\phi)=1$,
$\dim(\psi)=3/2$ and $\dim(D)=2$, and the hypermultiplet fields
keep their canonical dimensions.

Away from the singular origin of the Higgs branch, integrating out the
vector multiplet gives the ADHM sigma-model description. Witten
proposed that states near the singularity could instead be described by
an \textit{induced} gauge theory. We obtain this theory by integrating out the
fundamental hypermultiplets while retaining the adjoint:
\begin{equation}
\begin{aligned}
e^{-S_{\rm ind}[V,T,\chi]}
&=\int\mathcal D H\,\mathcal D\lambda\,
  e^{-S_{\mathcal H}[H,\lambda;V]-S_{\mathcal T}[T,\chi;V]},\\
S_{\rm ind}[V,T,\chi]&=\Nf\,\Gamma_1[V]+S_{\mathcal T}[T,\chi;V].
\end{aligned}
\label{eq:model-induced-action}
\end{equation}
Here $\Gamma_1$ is the contribution of one fundamental hypermultiplet.
The matter action is quadratic in $H$ and $\lambda$, so $\Gamma_1$ is
obtained exactly from the one-loop determinant. The adjoint action is unchanged because
the two kinds of hypermultiplet do not couple directly. The fundamental
determinant generates kinetic terms for the
vector fields and an infinite set of nonlocal interactions. Each
vertex in $\Nf\Gamma_1$ carries a factor of $\Nf$, and each vector
propagator carries $1/\Nf$. At fixed $N_c$, this gives the
$1/\Nf$ expansion used below.

The induced gauge kernel is transverse, so, as in an ordinary gauge
theory, it must be gauge fixed before it can be inverted. We use
BRST quantisation~\cite{BRST} and the DDR prescription
of~\cite{BRST}, reviewed in section~\ref{sec:scheme}, with the
conventions of appendix~\ref{app:conv}.

\subsection{The R-symmetry current}
\label{sec:flow}
\label{sec:signchain}
\label{sec:measures}

In $\mathcal L_{\rm IR}$, the $\suL$-charged fields with derivative
terms are $\lambda_L$ and $\chi_L$. Their Noether current
is\footnote{In Lorentzian signature the kinetic terms of $\lambda_L$
and $\chi_L$ have the same sign, (A.2) and (A.3) of~\cite{BRST}. The
continuations (A.10) and (A.11) of~\cite{BRST} give
$\lambda_L^\dagger\lambda_L\to i\bar\lambda_L\lambda_L$ and
$\chi_L^\dagger\chi_L\to-i\bar\chi_L\chi_L$, hence the opposite signs
of the Euclidean kinetic terms in~\eqref{eq:LH-euclidean}
and~\eqref{eq:adjoint-frame}. This relative sign is a convention:
continuing $\chi_L$ as $\lambda_L$ would remove it. Each term of the
current has the sign
of its kinetic term, so $\lambda_L$ and $\chi_L$ carry the same
charge.}
\begin{equation}
\mathcal J^i
=\frac12\bar\lambda_{L\,\dot\alpha}(\sigma^i)^{\dot\alpha}{}_{\dot\beta}
 \lambda_L^{\dot\beta}
-\frac12\tr\bigl[\bar\chi_{L\,\dot\alpha b}
 (\sigma^i)^{\dot\alpha}{}_{\dot\beta}\chi_L^{\dot\beta b}\bigr].
\label{eq:full-current}
\end{equation}
In sections~\ref{sec:ward-identities} and~\ref{sec:nonabelian} we use
the two-fermion Ward identity to check that this normalisation gives
$\lambda_L$ its expected $\suL$ charge. Section~\ref{sec:nonabelian}
also shows that only the free $\chi_L$ term enters at order $\Nf^0$.

For $N_c=1$, the adjoint hypermultiplet is free and contributes $1$
to the level. It does not interact with the induced fields, so we
omit it from the abelian calculation. Equations~\eqref{eq:intro-anomaly-count}
and~\eqref{eq:integrated-display-1} then predict\footnote{At $\Nf=1$
the Higgs branch has quaternionic dimension zero. The prediction
$k=0$ is conditional on the existence of the corresponding quantum
theory~\cite{Witten:1997yu}.}
\begin{equation}
\lev=\Nf-1.
\label{eq:target}
\end{equation}
The current is
\begin{equation}
\mathcal J^i=\frac12\bar\lambda_{L\,\dot\alpha}
(\sigma^i)^{\dot\alpha}{}_{\dot\beta}\lambda_L^{\dot\beta}.
\label{eq:mix-current}
\end{equation}
We couple it to a background field by
\begin{equation}
\Delta\mathcal L_B=iB_+^i\mathcal J^i,
\label{eq:source-coupling}
\end{equation}
and use the Euclidean current
\begin{equation}
\Jp^i=\frac{\delta S}{\delta B_+^i}=i\mathcal J^i,
\qquad j_-^i=0 .
\label{eq:current}
\end{equation}
Retaining this source when the fundamentals are integrated out generates
the current vertices on induced lines as well as their kinetic kernels.

For nonzero momentum, with $p_\pm=p_1\pm ip_2$, we define the level
through the current two-point function, up to contact terms,
\begin{equation}
\bigl\langle \Jp^{i}(p)\,\Jp^{j}(-p)\bigr\rangle
=\delta^{ij}\,\frac{\lev}{8\pi}\,\frac{p_-}{p_+}\,.
\label{eq:fit}
\end{equation}
The free loop in Figure~\ref{fig:families}(a) immediately gives
$k=\Nf$ by~\eqref{eq:chainresult}. In the next two sections we set up
the regulated calculation and find the remaining $-1$
required by~\eqref{eq:target}.

\section{Induced dynamics and currents}
\label{sec:scheme}

We recall the BRST and DDR construction of the induced theory. We then define the regulated
current insertions.

\subsection{The BRST and DDR construction}
\label{sec:ddr}
\label{sec:s2}
\label{sec:brst-inputs}

The quadratic part of the induced action~\eqref{eq:model-induced-action}
comes from the fundamental loops shown below, as in (4.7)
of~\cite{BRST}, with the massless fundamental
propagators~\eqref{eq:props}.

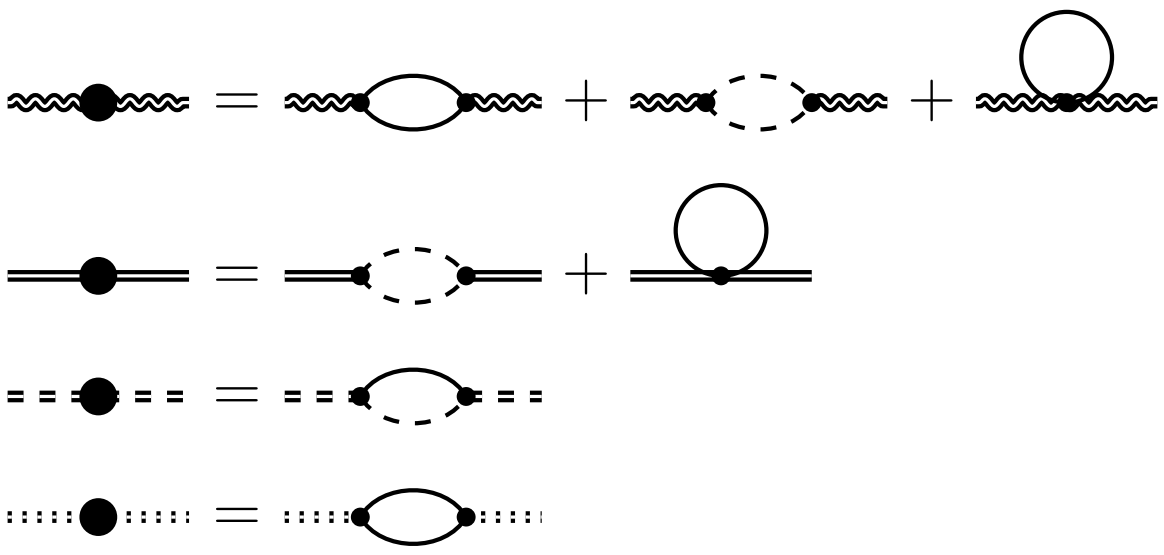
\begin{equation}\label{eq:inducedblobs}
\begin{aligned}
  \begin{tikzpicture}[baseline=-0.5ex]
    \draw [gluon] (-0.6cm,0) -- (0.6cm,0);
    \fill [] (0,0) circle [radius=0.125cm];
  \end{tikzpicture}
  &=
  \begin{tikzpicture}[baseline=-0.5ex]
    \coordinate (v1) at (-0.35cm,0); \coordinate (v2) at (0.35cm,0);
    \draw [gluon] (-0.85cm,0) -- (v1);
    \draw [gluon] (v2) -- (0.85cm,0);
    \draw [hyp scalar,out=60,in=120] (v1) to (v2);
    \draw [hyp scalar,out=300,in=240] (v1) to (v2);
    \fill [] (v1) circle [radius=0.0625cm];
    \fill [] (v2) circle [radius=0.0625cm];
  \end{tikzpicture}
  +
  \begin{tikzpicture}[baseline=-0.5ex]
    \coordinate (v1) at (-0.35cm,0); \coordinate (v2) at (0.35cm,0);
    \draw [gluon] (-0.85cm,0) -- (v1);
    \draw [gluon] (v2) -- (0.85cm,0);
    \draw [hyp fermion,out=60,in=120] (v1) to (v2);
    \draw [hyp fermion,out=300,in=240] (v1) to (v2);
    \fill [] (v1) circle [radius=0.0625cm];
    \fill [] (v2) circle [radius=0.0625cm];
  \end{tikzpicture}
  +
  \begin{tikzpicture}[baseline=-0.5ex]
    \draw [gluon] (-0.6cm,0) -- (0.6cm,0);
    \draw [hyp scalar] (0,0.3cm) circle [radius=0.3cm];
    \fill [] (0,0) circle [radius=0.0625cm];
  \end{tikzpicture}
  \\[4pt]
  \begin{tikzpicture}[baseline=-0.5ex]
    \draw [scalar] (-0.6cm,0) -- (0.6cm,0);
    \fill [] (0,0) circle [radius=0.125cm];
  \end{tikzpicture}
  &=
  \begin{tikzpicture}[baseline=-0.5ex]
    \coordinate (v1) at (-0.35cm,0); \coordinate (v2) at (0.35cm,0);
    \draw [scalar] (-0.85cm,0) -- (v1);
    \draw [scalar] (v2) -- (0.85cm,0);
    \draw [hyp fermion,out=60,in=120] (v1) to (v2);
    \draw [hyp fermion,out=300,in=240] (v1) to (v2);
    \fill [] (v1) circle [radius=0.0625cm];
    \fill [] (v2) circle [radius=0.0625cm];
  \end{tikzpicture}
  +
  \begin{tikzpicture}[baseline=-0.5ex]
    \draw [scalar] (-0.6cm,0) -- (0.6cm,0);
    \draw [hyp scalar] (0,0.3cm) circle [radius=0.3cm];
    \fill [] (0,0) circle [radius=0.0625cm];
  \end{tikzpicture}
  \\[4pt]
  \begin{tikzpicture}[baseline=-0.5ex]
    \draw [fermion] (-0.6cm,0) -- (0.6cm,0);
    \fill [] (0,0) circle [radius=0.125cm];
  \end{tikzpicture}
  &=
  \begin{tikzpicture}[baseline=-0.5ex]
    \coordinate (v1) at (-0.35cm,0); \coordinate (v2) at (0.35cm,0);
    \draw [fermion] (-0.85cm,0) -- (v1);
    \draw [fermion] (v2) -- (0.85cm,0);
    \draw [hyp scalar,out=60,in=120] (v1) to (v2);
    \draw [hyp fermion,out=300,in=240] (v1) to (v2);
    \fill [] (v1) circle [radius=0.0625cm];
    \fill [] (v2) circle [radius=0.0625cm];
  \end{tikzpicture}
  \\[4pt]
  \begin{tikzpicture}[baseline=-0.5ex]
    \draw [aux] (-0.6cm,0) -- (0.6cm,0);
    \fill [] (0,0) circle [radius=0.125cm];
  \end{tikzpicture}
  &=
  \begin{tikzpicture}[baseline=-0.5ex]
    \coordinate (v1) at (-0.35cm,0); \coordinate (v2) at (0.35cm,0);
    \draw [aux] (-0.85cm,0) -- (v1);
    \draw [aux] (v2) -- (0.85cm,0);
    \draw [hyp scalar,out=60,in=120] (v1) to (v2);
    \draw [hyp scalar,out=300,in=240] (v1) to (v2);
    \fill [] (v1) circle [radius=0.0625cm];
    \fill [] (v2) circle [radius=0.0625cm];
  \end{tikzpicture}
\end{aligned}
\end{equation}

The rows give the gauge, scalar, gaugino and auxiliary-field
kernels. Single solid and dashed lines denote $H$ and $\lambda$,
respectively.
The tadpoles are scaleless and vanish under dimensional continuation.
These kernels give the quadratic action (4.12) of~\cite{BRST},

\begin{equation}
\begin{aligned}
\Gamma_{\rm ind}^{(2)}=\int d^dx\,\Bigl[&
 \tfrac12 F_{12}\mathcal B F_{12}
 +\tfrac14\partial_\mu\phi_{\alpha\dot\alpha}
       \mathcal B\partial_\mu\phi^{\alpha\dot\alpha}
 +\tfrac12D_{\rm E}^r\mathcal B D_{\rm E}^r\\
 &+\bar\psi_{L\,\alpha\dot a}\mathcal B\partial_+\psi_L^{\alpha\dot a}
  +\bar\psi_{R\,\dot\alpha\dot a}\mathcal B\partial_-\psi_R^{\dot\alpha\dot a}
 \Bigr].
\end{aligned}
\label{eq:brst-quadratic-action-2d}
\end{equation}

Here $D_{\rm E}^r$ are the three Euclidean auxiliary components.\footnote{The fermion terms sum
over the full constrained components of~\eqref{eq:smw}.}
The defining dimension $d$ is taken to two only at the end, for
physical quantities, as in DDR~\cite{BRST}. It enters, together with
the fundamental-loop regulator $\widehat D$, through the common scalar
form factor
\begin{equation}
\mathcal B(p^2)=2\Nf B_{d,\widehat D}(p),
\qquad \mathcal B\equiv\mathcal B(-\partial^2),
\label{eq:brst-common-form-factor}
\end{equation}
where~\cite{BRST}
\begin{equation}
\begin{aligned}
B_{d,\widehat D}(p;\mu)
 &=\mu^{d-\widehat D}
   \int\!\frac{d^{\widehat D}q}{(2\pi)^{\widehat D}}
   \frac{1}{q^2(q+p)^2}\\
 &=\mu^{d-\widehat D}(4\pi)^{-\widehat D/2}
   \frac{\Gamma(2-\widehat D/2)\Gamma(\widehat D/2-1)^2}
        {\Gamma(\widehat D-2)}
   (p^2)^{\widehat D/2-2}.
\end{aligned}
\label{eq:brst-BdDhat}
\end{equation}
Taking $\widehat D\to d=2+2\omega$ gives
\begin{equation}
B_{d,d}(p)=b_\omega(p^2)^{\omega-1},
\qquad
b_\omega=(4\pi)^{-1-\omega}
 \frac{\Gamma(1-\omega)\Gamma(\omega)^2}{\Gamma(2\omega)}.
\label{eq:bomega}
\end{equation}
Its small-$\omega$ expansion is
\begin{equation}
 b_\omega=\frac{1}{2\pi\omega}
  +\frac{\gamma_{\rm E}-\log(4\pi)}{2\pi}+O(\omega),
 \qquad
 b_\omega^{-1}=2\pi\omega+O(\omega^2).
\label{eq:bomega-limit}
\end{equation}
The inverse kernels therefore carry a factor $1/(\Nf b_\omega)$,
as in~\eqref{eq:brst-input-kernels}.

Once $\widehat D$ has been taken to $d$, we hold
the kernels and vertices fixed and integrate induced loops in the
independent dimension $D=d-\epsilon$. Near two dimensions we
choose\footnote{In this window the simplest induced integral,
$\int d^D\ell\,(\ell^2)^{-\omega}[(\ell+p)^2]^{-1}$ with $p$ physical
and nonzero, converges at $\ell=0$ ($D>2\omega$), at $\ell=-p$ ($D>2$)
and at large $\ell$ ($D<d$).}
\begin{equation}
 d=2+2\omega,\qquad 2<D<d,\qquad 0<\epsilon<2\omega .
 \label{eq:ddr-window}
\end{equation}
A soft fundamental scalar is regulated by the dimension of the loop
that contains it: $d$ inside a fundamental loop, and $D$ when an
induced integration is done first. The two measures and the order of limits of~\cite{BRST} are
\begin{equation}
\int_q^{(d)}\equiv\int\frac{d^dq}{(2\pi)^d},\qquad
\int_q^{(D)}\equiv\mu^\epsilon\int\frac{d^Dq}{(2\pi)^D},
\qquad \epsilon\longrightarrow0^+\ \hbox{before}\ \omega\longrightarrow0^+ .
\label{eq:ordered-measures}
\end{equation}
The ultraviolet poles are those of divergent subgraphs. At this order they are
cancelled by a wavefunction counterterm for $\lambda_L$ and a
counterterm for the current source,
\begin{equation}
 \delta\mathcal L
 =\delta Z_\lambda\bar\lambda_L\partial_+\lambda_L
   +\tfrac i2\delta c_B B_+^i\bar\lambda_L\sigma^i\lambda_L .
 \label{eq:ward-counterterms}
\end{equation}
We use minimal
subtraction, retaining the finite coefficient in the Laurent expansion:
\begin{equation}
X(\epsilon,\omega)=\frac{X_{-1}(\omega)}{\epsilon}
 +X_0(\omega)+O(\epsilon)
\quad\Longrightarrow\quad
[X]_{\mathrm{MS}}=X_0(\omega).
\label{eq:ward-finite-part-definition}
\end{equation}
No finite counterterm is added.

\subsection{The regulated current and evanescent terms}
\label{sec:evanescent}
\label{sec:s3}

The propagator $G_{\lambda_L}(q)=-iq_-/q^2$ of the $\lambda_L$ in
the current~\eqref{eq:mix-current} has a two-dimensional numerator and
a denominator in $d$ or $D$ dimensions, so $q_+q_-\neq q^2$. As for $\gamma_5$ in dimensional
regularisation~\cite{Buras:1989xd,Dugan:1990df}, and as explained in
section~6 of~\cite{BRST}, terms that vanish on the physical plane must
be kept until the loop integrals are done. We keep numerators
two-dimensional, use the dimension of the loop for denominators and
tensor integrals, and keep external momenta in the physical plane,
$p^2=p_+p_-$.

Terms containing the squared momentum outside the physical plane,
\begin{equation}
\widehat q^{\,2}=q^2-q_+q_- ,
\label{eq:evan}
\end{equation}
are evanescent. For the induced gaugino, the full-component
kernel~\eqref{eq:brst-input-kernels} gives
\begin{equation}
G_{\psi_R}(q)=\frac{-iq_+(q^2)^{-\wreg}}{2\Nf b_\wreg},
\qquad K_{\psi_R}(q)=2i\Nf q_- b_\wreg(q^2)^{\wreg-1},
\qquad
G_{\psi_R}K_{\psi_R}=1-\frac{\widehat q^{\,2}}{q^2}.
\label{eq:GK}
\end{equation}

For a current insertion, place the vertex $\tfrac i2\sigma^i$ between two fundamental
propagators of momenta $q$ and $q+p$. Contracting with $p_+$ and
removing the common factor $-\tfrac i2\sigma^i$ gives the identity
\begin{equation}
p_+\frac{q_-(q+p)_-}{q^2(q+p)^2}
=\frac{q_-}{q^2}-\frac{(q+p)_-}{(q+p)^2}
+\frac{p_-\widehat q^{\,2}}{q^2(q+p)^2}.
\label{eq:current-identity}
\end{equation}
The first two terms remove one or the other adjacent propagator, as in
a Ward identity. The last term is evanescent and remains inside the
fundamental loop, where its numerator is averaged in the dimension of
the loop using
\begin{equation}
\int d\Omega_n\,(q_+q_-)^j
=\frac{2^j j!(q^2)^j}{n(n+2)\cdots(n+2j-2)},\qquad
\int d\Omega_n\,q_+^m q_-^r=0\quad(m\ne r),
\label{eq:pairing}
\end{equation}
with $n=d$ in fundamental loops and $n=D$ in induced loops, as derived
in~\eqref{eq:angular-pairing-derivation}.

\section{The abelian current level}
\label{sec:strict}

This section computes the order-one correction to the free result
$\lev=\Nf$. A connected graph with $V$ fundamental loops and $I$ induced
propagators has the flavour factor
$\Nf^{V-I}=\Nf^{1-n_L}$, where $n_L=I-V+1$ counts its
independent induced loops. The free loop has $n_L=0$, and the
order-one correction comes from graphs with $n_L=1$.
Figure~\ref{fig:rules} of appendix~\ref{app:conv} collects the Feynman
rules.

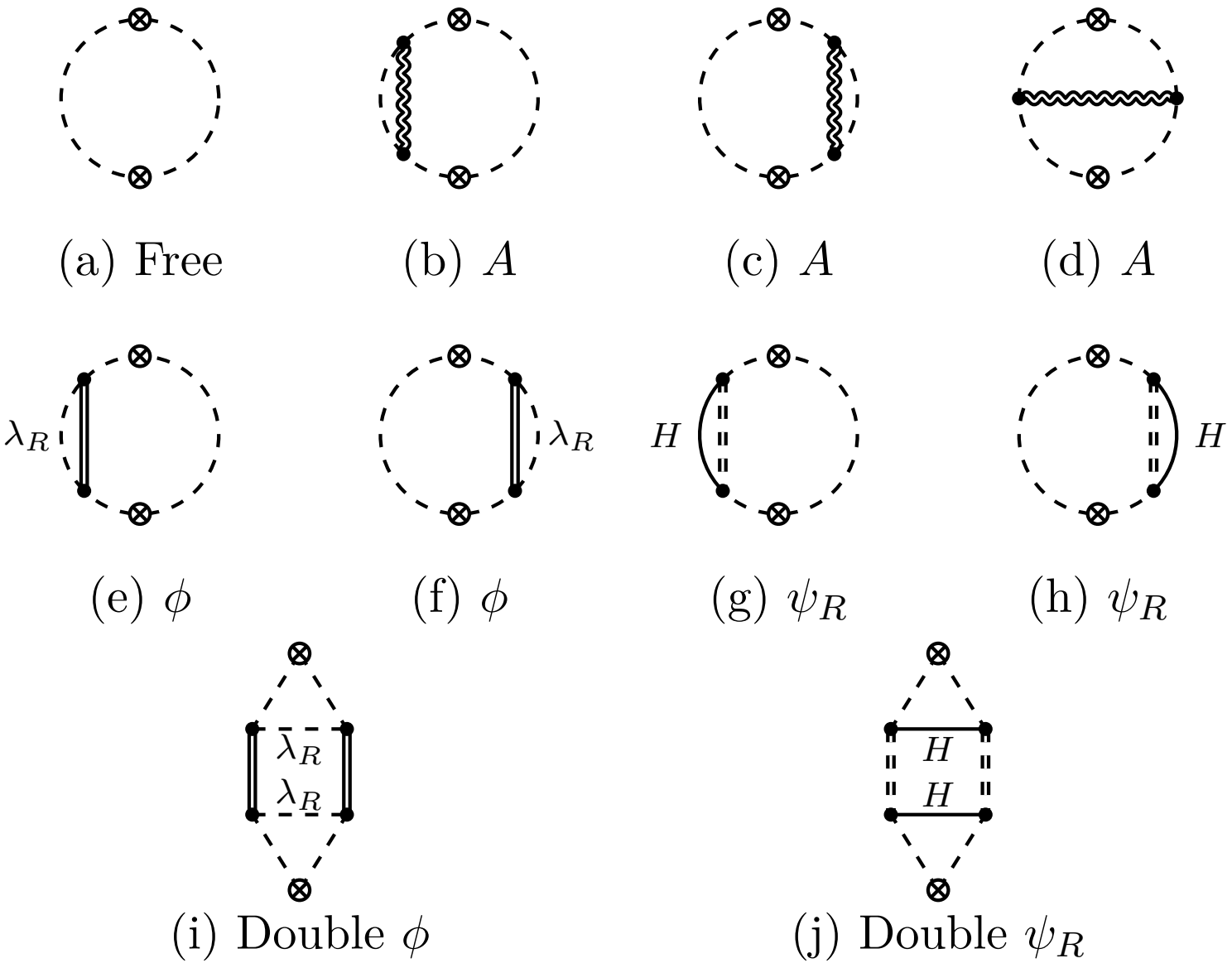
\begin{figure}[!htbp]
\centering
\setlength{\tabcolsep}{3pt}
\begin{tabular}{cccc}
\begin{tabular}{@{}c@{}}
\begin{tikzpicture}[scale=0.9,baseline=-0.5ex]
\useasboundingbox (-1.3,-1.25) rectangle (1.3,1.25);
\draw[hyp fermion] (0,0) circle[radius=0.7cm];
\jins{90:0.7cm}
\jins{270:0.7cm}

\end{tikzpicture}\\[-2pt]
{\small (a) Free}
\end{tabular}
&
\begin{tabular}{@{}c@{}}
\begin{tikzpicture}[scale=0.9,xscale=-1,baseline=-0.5ex]
\useasboundingbox (-1.3,-1.25) rectangle (1.3,1.25);
\draw[hyp fermion] (45:0.7cm) arc (45:315:0.7cm);
\draw[hyp fermion] (315:0.7cm) arc (315:405:0.7cm);
\draw[gluon] (45:0.7cm) -- (315:0.7cm);
\fill (45:0.7cm) circle[radius=0.0625cm];
\fill (315:0.7cm) circle[radius=0.0625cm];
\jins{90:0.7cm}
\jins{270:0.7cm}

\end{tikzpicture}\\[-2pt]
{\small (b) $A$}
\end{tabular}
&
\begin{tabular}{@{}c@{}}
\begin{tikzpicture}[scale=0.9,baseline=-0.5ex]
\useasboundingbox (-1.3,-1.25) rectangle (1.3,1.25);
\draw[hyp fermion] (45:0.7cm) arc (45:315:0.7cm);
\draw[hyp fermion] (315:0.7cm) arc (315:405:0.7cm);
\draw[gluon] (45:0.7cm) -- (315:0.7cm);
\fill (45:0.7cm) circle[radius=0.0625cm];
\fill (315:0.7cm) circle[radius=0.0625cm];
\jins{90:0.7cm}
\jins{270:0.7cm}

\end{tikzpicture}\\[-2pt]
{\small (c) $A$}
\end{tabular}
&
\begin{tabular}{@{}c@{}}
\begin{tikzpicture}[scale=0.9,baseline=-0.5ex]
\useasboundingbox (-1.3,-1.25) rectangle (1.3,1.25);
\draw[hyp fermion] (0,0) circle[radius=0.7cm];
\draw[gluon] (180:0.7cm) -- (0:0.7cm);
\fill (180:0.7cm) circle[radius=0.0625cm];
\fill (0:0.7cm) circle[radius=0.0625cm];
\jins{90:0.7cm}
\jins{270:0.7cm}

\end{tikzpicture}\\[-2pt]
{\small (d) $A$}
\end{tabular}\\[5pt]
\begin{tabular}{@{}c@{}}
\begin{tikzpicture}[scale=0.9,xscale=-1,baseline=-0.5ex]
\useasboundingbox (-1.3,-1.25) rectangle (1.3,1.25);
\draw[hyp fermion] (45:0.7cm) arc (45:315:0.7cm);
\draw[hyp fermion] (315:0.7cm) arc (315:405:0.7cm);
\draw[scalar] (45:0.7cm) -- (315:0.7cm);
\fill (45:0.7cm) circle[radius=0.0625cm];
\fill (315:0.7cm) circle[radius=0.0625cm];
\node at (1.0cm,0) {\scriptsize $\flamR$};
\jins{90:0.7cm}
\jins{270:0.7cm}

\end{tikzpicture}\\[-2pt]
{\small (e) $\phi$}
\end{tabular}
&
\begin{tabular}{@{}c@{}}
\begin{tikzpicture}[scale=0.9,baseline=-0.5ex]
\useasboundingbox (-1.3,-1.25) rectangle (1.3,1.25);
\draw[hyp fermion] (45:0.7cm) arc (45:315:0.7cm);
\draw[hyp fermion] (315:0.7cm) arc (315:405:0.7cm);
\draw[scalar] (45:0.7cm) -- (315:0.7cm);
\fill (45:0.7cm) circle[radius=0.0625cm];
\fill (315:0.7cm) circle[radius=0.0625cm];
\node at (1.0cm,0) {\scriptsize $\flamR$};
\jins{90:0.7cm}
\jins{270:0.7cm}

\end{tikzpicture}\\[-2pt]
{\small (f) $\phi$}
\end{tabular}
&
\begin{tabular}{@{}c@{}}
\begin{tikzpicture}[scale=0.9,xscale=-1,baseline=-0.5ex]
\useasboundingbox (-1.3,-1.25) rectangle (1.3,1.25);
\draw[hyp fermion] (45:0.7cm) arc (45:315:0.7cm);
\draw[hyp scalar] (315:0.7cm) arc (315:405:0.7cm);
\draw[fermion] (45:0.7cm) -- (315:0.7cm);
\fill (45:0.7cm) circle[radius=0.0625cm];
\fill (315:0.7cm) circle[radius=0.0625cm];
\node at (1.0cm,0) {\scriptsize $\fh$};
\jins{90:0.7cm}
\jins{270:0.7cm}

\end{tikzpicture}\\[-2pt]
{\small (g) $\psi_R$}
\end{tabular}
&
\begin{tabular}{@{}c@{}}
\begin{tikzpicture}[scale=0.9,baseline=-0.5ex]
\useasboundingbox (-1.3,-1.25) rectangle (1.3,1.25);
\draw[hyp fermion] (45:0.7cm) arc (45:315:0.7cm);
\draw[hyp scalar] (315:0.7cm) arc (315:405:0.7cm);
\draw[fermion] (45:0.7cm) -- (315:0.7cm);
\fill (45:0.7cm) circle[radius=0.0625cm];
\fill (315:0.7cm) circle[radius=0.0625cm];
\node at (1.0cm,0) {\scriptsize $\fh$};
\jins{90:0.7cm}
\jins{270:0.7cm}

\end{tikzpicture}\\[-2pt]
{\small (h) $\psi_R$}
\end{tabular}\\[5pt]
\multicolumn{2}{c}{\begin{tabular}{@{}c@{}}
\begin{tikzpicture}[scale=0.9,baseline=-0.5ex]
\useasboundingbox (-1.3,-1.25) rectangle (1.3,1.25);
\coordinate (xT) at (0,1.05cm);
\coordinate (v1) at (-0.42cm,0.38cm); \coordinate (v2) at (0.42cm,0.38cm);
\coordinate (xB) at (0,-1.05cm);
\coordinate (w1) at (-0.42cm,-0.38cm); \coordinate (w2) at (0.42cm,-0.38cm);
\draw[hyp fermion] (xT) -- (v1);
\draw[hyp fermion] (xT) -- (v2);
\draw[hyp fermion] (xB) -- (w1);
\draw[hyp fermion] (xB) -- (w2);
\draw[hyp fermion] (v1) -- (v2);
\draw[hyp fermion] (w1) -- (w2);
\draw[scalar] (v1) -- (w1);
\draw[scalar] (v2) -- (w2);
\fill (v1) circle[radius=0.0625cm];
\fill (v2) circle[radius=0.0625cm];
\fill (w1) circle[radius=0.0625cm];
\fill (w2) circle[radius=0.0625cm];
\jins{xT}
\jins{xB}
\node at (0,0.2cm) {\scriptsize $\flamR$};
\node at (0,-0.2cm) {\scriptsize $\flamR$};

\end{tikzpicture}\\[-2pt]
{\small (i) Double $\phi$}
\end{tabular}}
&
\multicolumn{2}{c}{\begin{tabular}{@{}c@{}}
\begin{tikzpicture}[scale=0.9,baseline=-0.5ex]
\useasboundingbox (-1.3,-1.25) rectangle (1.3,1.25);
\coordinate (xT) at (0,1.05cm);
\coordinate (v1) at (-0.42cm,0.38cm); \coordinate (v2) at (0.42cm,0.38cm);
\coordinate (xB) at (0,-1.05cm);
\coordinate (w1) at (-0.42cm,-0.38cm); \coordinate (w2) at (0.42cm,-0.38cm);
\draw[hyp fermion] (xT) -- (v1);
\draw[hyp fermion] (xT) -- (v2);
\draw[hyp fermion] (xB) -- (w1);
\draw[hyp fermion] (xB) -- (w2);
\draw[hyp scalar] (v1) -- (v2);
\draw[hyp scalar] (w1) -- (w2);
\draw[fermion] (v1) -- (w1);
\draw[fermion] (v2) -- (w2);
\fill (v1) circle[radius=0.0625cm];
\fill (v2) circle[radius=0.0625cm];
\fill (w1) circle[radius=0.0625cm];
\fill (w2) circle[radius=0.0625cm];
\jins{xT}
\jins{xB}
\node at (0,0.2cm) {\scriptsize $\fh$};
\node at (0,-0.2cm) {\scriptsize $\fh$};

\end{tikzpicture}\\[-2pt]
{\small (j) Double $\psi_R$}
\end{tabular}}
\end{tabular}

\caption{The free loop and the five interacting families, with all
current placements shown. Single solid and dashed lines are $H$ and
$\lambda$. Double solid, dashed and wavy lines are $\phi$, $\psi_R$
and $A$. Circled crosses are currents, and unlabelled fermions are
$\lambda_L$.}

\label{fig:families}
\end{figure}

Figure~\ref{fig:families} draws the free loop and these graphs. In
Figure~\ref{fig:families}(b) to (h), both currents lie on one
fundamental loop and one induced propagator joins two points on it.
In (i) and (j), each current lies on its own fundamental loop, and
two induced propagators join the loops.
Appendix~\ref{app:diagram-count} shows that no other graphs contribute
at this order.

We label the five interacting families
by their induced lines, $X=A$, $\phi$, $\psi_R$, $\phi\phi$ and
$\psi_R\psi_R$, and write the contribution of family $X$
to~\eqref{eq:fit} as $\delta^{ij}(k_X/8\pi)\,p_-/p_+$. Power counting in $\omega$ shows which $k_X$ can be nonzero. Each induced propagator carries
$b_\omega^{-1}=O(\omega)$, by~\eqref{eq:bomega-limit}, so a family
contributes at order one only if an integration compensates each such
factor with a factor $1/\omega$. This comes only from the soft region
of an $H$ line, the one fundamental line without a momentum numerator.
In units where the upper radial scale is one, its $1/q^2$ propagator
and the $d$-dimensional radial measure give
\begin{equation}
\int_0^1dq\,q^{2\wreg-1}=\frac{1}{2\wreg}.
\label{eq:soft}
\end{equation}
An $H$ line appears on the $\lambda_L$ loop only where a $\psi_R$ is
attached, so only the two $\psi_R$ families can contribute, as
Table~\ref{tab:families} summarises.

\begin{table}[!htbp]
\centering
\renewcommand{\arraystretch}{1.25}
\setlength{\tabcolsep}{7pt}
\begin{tabular}{lcccccc}
\hline
Family $X$ & Figure~\ref{fig:families} & induced lines
 & $\lambda_L$ becomes & soft $1/\omega$ & order & $k_X$\\
\hline
$A$ & (b), (c), (d) & 1 & $\lambda_L$ & none & $O(\omega)$ & $0$\\
$\phi$ & (e), (f) & 1 & $\lambda_R$ & none & $O(\omega^2)$ & $0$\\
$\psi_R$ & (g), (h) & 1 & $H$ & one & $O(1)$ & $-2$\\
$\phi\phi$ & (i) & 2 & $\lambda_R$ & none & $O(\omega^2)$ & $0$\\
$\psi_R\psi_R$ & (j) & 2 & $H$ & two & $O(1)$ & $+1$\\
\hline
\end{tabular}
\caption{The five interacting families. Each induced line carries
$b_\omega^{-1}=O(\omega)$, and each soft $H$ region gives $1/\omega$.}
\label{tab:families}
\end{table}

The explicit calculation confirms this counting and gives
\begin{equation}
\bigl(k_A,k_\phi,k_{\psi_R},k_{\phi\phi},k_{\psi_R\psi_R}\bigr)
=(0,0,-2,0,+1),
\label{eq:assembly}
\end{equation}
so that
\begin{equation}
\lev=\Nf-1+O(1/\Nf).
\label{eq:final}
\end{equation}

The two nonzero values have a simple reading in terms of the
$\lambda_L$ self-energy $\Sigma_\psi$ and the current-vertex correction
$\Gamma_\psi^i$ from $\psi_R$ exchange, given
in~\eqref{eq:ward-direct-selfenergies}
and~\eqref{eq:ward-direct-vertices}. Figure~\ref{fig:families}(g) and
(h) are the free loop with $\Sigma_\psi$ inserted on one or the other
of its two $\lambda_L$ propagators. For a $\lambda_L$ line of momentum
$q$, the minimally subtracted $\Sigma_\psi(q)$ tends to
$iq_+/\Nf$ as
$\omega\to0$~\eqref{eq:ward-direct-selfenergy-results}, so the inverse
propagator $iq_+$ becomes $iq_+(1+1/\Nf)$. Each insertion
therefore contributes $-1/\Nf$ times the free loop, and the two give
$k_{\psi_R}=-2$. Diagram~(j) is the free loop with one current vertex
$\tfrac i2\sigma^i$ replaced by $\Gamma_\psi^i$, and its value $+1$ is the free loop
$\Nf$ times the finite vertex correction $1/\Nf$
of~\eqref{eq:ward-test}. The order-one terms are therefore
\begin{equation}
\lev=\Nf\Bigl(1-\frac2\Nf+\frac1\Nf\Bigr)+O(1/\Nf),
\label{eq:level-skeleton}
\end{equation}
the expansion of $\Nf(1+1/\Nf)^{-2}(1+1/\Nf)$: two dressed
propagators, one dressed vertex and one bare vertex, as in the
Schwinger--Dyson form of a two-point
function~\cite{Dyson:1949ha,Schwinger:1951ex}.

Readers interested in how the values~\eqref{eq:assembly} are computed
can follow subsections~\ref{sec:single-psi}--\ref{sec:gauge-exchange}.
Others can go directly to section~\ref{sec:ward-identities}, which
shows that the bilinear~\eqref{eq:mix-current} is correctly normalised,
so that~\eqref{eq:final} is its level, as~\eqref{eq:target} predicts.

\subsection{Single \texorpdfstring{$\psi_R$}{psi R} exchange}
\label{sec:single-psi}

The diagrams in Figure~\ref{fig:families}(g) and (h) insert a
$\psi_R$--$H$ loop on a $\lambda_L$ line.

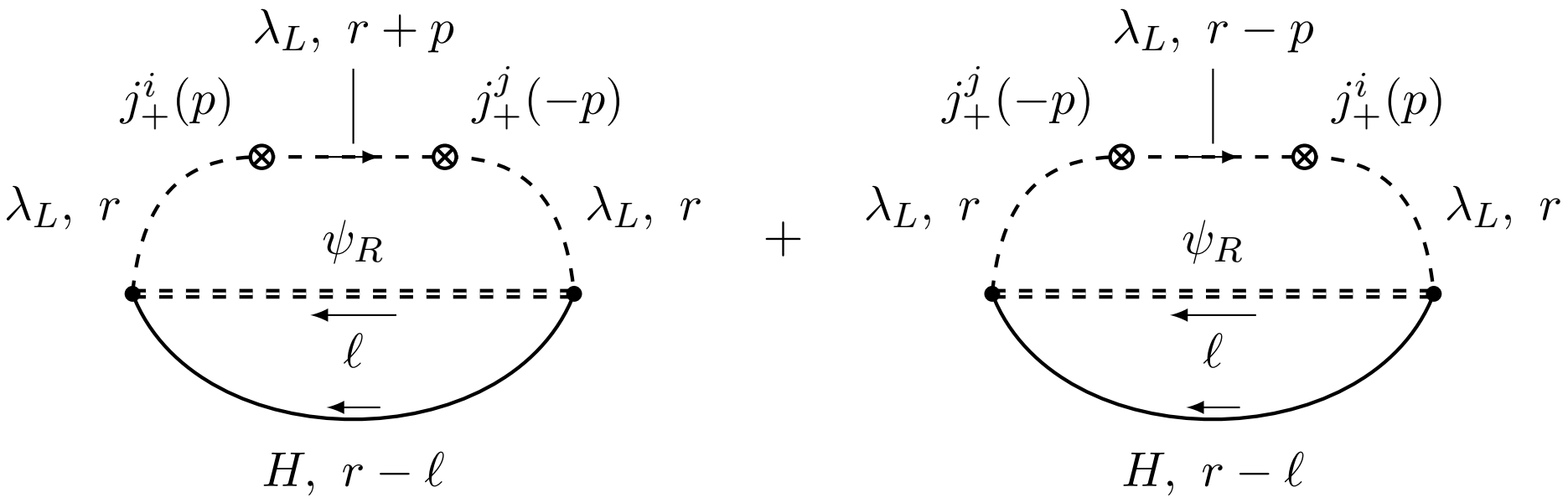
\begin{figure}[htbp]
\centering
\begingroup
\newcommand{\psiexchangegraph}[3]{%
\begin{tikzpicture}[x=0.85cm,y=0.8cm,font=\small,baseline=(current bounding box.center)]
  \coordinate (L) at (-2.05,0); \coordinate (R) at (2.05,0);
  \coordinate (a) at (-0.85,1.35); \coordinate (b) at (0.85,1.35);
  \draw[hyp fermion] (L) .. controls (-1.95,1.15) and (-1.4,1.35) .. (a);
  \draw[hyp fermion] (a) -- (b);
  \draw[-latex] (-0.25,1.35) -- (0.25,1.35);
  \draw[hyp fermion] (b) .. controls (1.4,1.35) and (1.95,1.15) .. (R);
  \draw[hyp scalar] (R) .. controls (1.45,-1.65) and (-1.45,-1.65) .. (L);
  \draw[fermion] (L) -- (R);
  \fill (L) circle[radius=0.0625cm]; \fill (R) circle[radius=0.0625cm];
  \jins{a}\jins{b}
  \node[above left=2pt] at (a) {$#1$};
  \node[above right=2pt] at (b) {$#2$};
  \node[above] at (0,0.12) {$\psi_R$};
  \draw[-latex] (0.40,-0.21) -- (-0.40,-0.21) node[midway,below] {$\ell$};
  \node[left] at (-1.98,0.85) {$\lambda_L,\ r$};
  \node[right] at (1.98,0.85) {$\lambda_L,\ r$};
  \node[above] at (0,2.2) {$\lambda_L,\ r #3 p$};
  \draw[thin] (0,2.22) -- (0,1.48);
  \node[below] at (0,-1.38) {$H,\ r-\ell$};
  \draw[-latex] (0.25,-1.12) -- (-0.25,-1.12);
\end{tikzpicture}}
\psiexchangegraph{j_+^i(p)}{j_+^j(-p)}{+}
\hspace{2mm}$+$\hspace{2mm}
\psiexchangegraph{j_+^j(-p)}{j_+^i(p)}{-}
\endgroup
\caption{The two current orderings for single $\psi_R$ exchange.
The induced $\psi_R$ propagator is double dashed, the $\lambda_L$
propagators are dashed, and the $H$ propagator is solid.}
\label{fig:single-psi-orderings}
\end{figure}

The vertices follow from the Yukawa terms of~\eqref{eq:action},
\begin{equation}
\mathcal L_{\lambda H\psi}
=-\sqrt2 H^\dagger\bar\psi_R\lambda_L
 +\sqrt2\bar\lambda_L\psi_RH.
\label{eq:psi-yukawa}
\end{equation}
Each current contributes $\tfrac i2\sigma^i$ through~\eqref{eq:source-coupling}.
With the propagators~\eqref{eq:props}, the continued $\psi_R$
line~\eqref{eq:GK} and the kernels~\eqref{eq:brst-input-kernels},
the two diagrams give
\begin{equation}
\left.\langle j_+^i(p)j_+^j(-p)\rangle\right|_{\psi_R}
=\frac{\delta^{ij}}{b_\omega}
\int_r^{(d)}\int_\ell^{(D)}
\frac{\ell_+r_-^2}{(\ell^2)^\omega(r^2)^2(r-\ell)^2}
\left[\frac{r_-+p_-}{(r+p)^2}+\frac{r_--p_-}{(r-p)^2}\right].
\label{eq:sg-main-raw}
\end{equation}
The integral notation is defined in~\eqref{eq:ordered-measures}.
The bracket sums the two current orderings of
Figure~\ref{fig:single-psi-orderings}, which differ only in the
momentum $r\pm p$ of the $\lambda_L$ line between the currents. We
write the induced $\ell$ integral inside because we do it first, at
fixed $r$: it is then the self-energy subgraph. The order does not
change the result: once the $\ell$ integrand is symmetrised under
$\ell\mapsto-\ell$ and a term with vanishing angular average is
removed, the double integral converges absolutely
(appendix~\ref{app:single-exchange-analyticity}).
The $N_f$ sum in the fundamental loop cancels the inverse $N_f$ of the
$\psi_R$ line. The barred $\psi_R$ components are fixed by the unbarred
ones through~\eqref{eq:smw}, so the closed $\psi_R$ loop of the
induced action contributes
one half of the trace over all spinor components. This factor cancels the
trace over the two spectator spinor components, on which the current does
not act. The complete contraction is given
in~\eqref{eq:psi-diagram-coefficients}. Momentum squares are full
continued norms, while $+$ and $-$ components lie in the
physical plane.

The $r$ integral is in $d$ dimensions and the $\ell$ integral
in $D$. The divergent $\psi_R$--$H$
subgraph is the $\lambda_L$ self-energy $\Sigma_\psi$ from gaugino
exchange, up to the factor in~\eqref{eq:ward-direct-selfenergies}. It
corrects the $\lambda_L$ kinetic term. Its pole is cancelled by inserting the wavefunction
counterterm $\delta Z_\lambda$ of~\eqref{eq:ward-counterterms} into the
remaining current loop.

The two current orderings in~\eqref{eq:sg-main-raw} are equal by
the reflection $(r,\ell)\mapsto(-r,-\ell)$. After the local subtraction, we can evaluate
the self-energy first and insert its finite part into the fundamental
fermion loop. Appendix~\ref{app:single-exchange-analyticity}
shows that both steps are allowed: the $\ell$ integral may be done
first, and the bubble formula below, derived as if $r$ lay in the
$D$-dimensional space of $\ell$, gives the correct subtracted result
although $r$ is a $d$-dimensional momentum.
The bracket below denotes its minimally subtracted
$\epsilon\to0$ limit at fixed $\omega$:
\begin{equation}
\left.\langle j_+^i(p)j_+^j(-p)\rangle\right|_{\psi_R,\mathrm{MS}}
=\frac{2\delta^{ij}}{b_\omega}
\int_r^{(d)}\frac{r_-^2(r_-+p_-)}{(r^2)^2(r+p)^2}
\left[\int_\ell^{(D)}
\frac{\ell_+}{(\ell^2)^\omega(r-\ell)^2}\right]_{\mathrm{MS}}.
\label{eq:psi-sequential-reduction}
\end{equation}
To evaluate the inner bubble, combine its two denominators with
\begin{equation}
\frac1{A^\omega B}=\omega\int_0^1dx\,\frac{x^{\omega-1}}{[xA+(1-x)B]^{1+\omega}},
\qquad A=\ell^2,\quad B=(r-\ell)^2,
\label{eq:psi-feynman-identity}
\end{equation}
and set $k=\ell-(1-x)r$:
\begin{equation}
\int_\ell^{(D)}\frac{\ell_+}{(\ell^2)^\omega(r-\ell)^2}
=\omega\int_0^1dx\,x^{\omega-1}
\int_k^{(D)}\frac{k_++(1-x)r_+}{[k^2+x(1-x)r^2]^{1+\omega}}.
\label{eq:psi-feynman-parameter}
\end{equation}
The term odd in $k$ integrates to zero. The radial integral gives
$[x(1-x)r^2]^{-\epsilon/2}$, leaving the parameter integral
(the radial formula is~\eqref{eq:psi-radial-integral}):
\begin{equation}
\int_0^1 dx\,x^{\omega-1-\epsilon/2}(1-x)^{1-\epsilon/2}
=\mathrm B\!\left(\omega-\frac\epsilon2,2-\frac\epsilon2\right).
\label{eq:psi-beta}
\end{equation}
With the radial formula and this parameter integral, the bubble is
\begin{equation}
\int_\ell^{(D)}\frac{\ell_+}{(\ell^2)^\omega(r-\ell)^2}
=\frac{r_+\,\Gamma(\epsilon/2)\,\Gamma(\omega-\epsilon/2)\,\Gamma(2-\epsilon/2)}
{(4\pi)^{1+\omega-\epsilon/2}\,\Gamma(\omega)\,\Gamma(2+\omega-\epsilon)}
\left(\frac{\mu^2}{r^2}\right)^{\epsilon/2}.
\label{eq:psi-bubble-gamma}
\end{equation}
Expanding at fixed $\omega$ gives
\begin{equation}
\begin{split}
\int_\ell^{(D)}
\frac{\ell_+}{(\ell^2)^\omega(r-\ell)^2}
&=\frac{r_+}{(4\pi)^{1+\omega}\Gamma(2+\omega)}\\
&\quad\times
\left[\frac2\epsilon+\log\frac{4\pi\mu^2}{r^2}
 +\psi(2+\omega)+\frac1{1+\omega}+\frac1\omega-1
 +O(\epsilon)\right],
\end{split}
\label{eq:psi-bubble-laurent}
\end{equation}
where $\psi=\Gamma'/\Gamma$.\footnote{The constant follows from
$\psi(2)=1-\gamma_{\rm E}$, which cancels the $\gamma_{\rm E}$ of
$\Gamma(\epsilon/2)$, and from
$2\psi(2+\omega)-\psi(\omega)=\psi(2+\omega)+1/\omega+1/(1+\omega)$.}
Minimal subtraction removes the pole $2/\epsilon$, which the
counterterm $\delta Z_\lambda$ cancels. Three kinds of term remain in
the bracket: the logarithm $\log(4\pi\mu^2/r^2)$, the constants
$\psi(2+\omega)+1/(1+\omega)-1$, which stay finite as $\omega\to0$,
and the explicit $1/\omega$. Inserted into the $r$ integral, the first
two give integrals that are finite as $\omega\to0$, as we show below,
so they do not survive the factor $b_\omega^{-1}=O(\omega)$. The
$1/\omega$ term is the only singular coefficient as $d\to2$.
It comes from $x=0$ in~\eqref{eq:psi-beta}, where the $H$ momentum
$r-\ell$ vanishes. This soft endpoint lies in the $D$-dimensional
$\ell$ integral and is regulated by $D-2=2\omega-\epsilon$.
In~\eqref{eq:psi-bubble-gamma} it gives
$\Gamma(\omega-\epsilon/2)/\Gamma(\omega)=1-\tfrac\epsilon2\psi(\omega)
+O(\epsilon^2)$, with $-\psi(\omega)=1/\omega+O(1)$, and this term
multiplies the pole $2/\epsilon$. The finite term $1/\omega$ therefore
survives minimal subtraction. It is not an artefact of the subtraction:
at $\epsilon=0$ the ball $|r-\ell|<\tau$ alone gives the same
coefficient $r_+/(4\pi\omega)$, by the soft
integral~\eqref{eq:psi-triangle-soft-bubble}.

For the $r$-independent terms of the bracket, the remaining $r$ integral
at general $d$ is the case $\nu=1$ of~\eqref{eq:sg-main-Q},
\begin{equation}
\int_r^{(d)}
\frac{r_+r_-^2(r_-+p_-)}{(r^2)^2(r+p)^2}
=-\frac{b_\omega\omega(2-\omega)}{4(1+2\omega)}
 p_-^2(p^2)^{\omega-1}
\xrightarrow{\omega\to0}-\frac{p_-}{4\pi p_+}.
\label{eq:psi-remaining-bubble}
\end{equation}
The integral with $\log(r^2/\mu^2)$ is also finite in this limit:
its general-$d$ value~\eqref{eq:lambda-log-finite} has no pole at
$\omega=0$, and its limit is~\eqref{eq:lambda-log-master}.
Consequently, only the $1/\omega$ term in~\eqref{eq:psi-bubble-laurent}
survives the factor $b_\omega^{-1}=2\pi\omega+O(\omega^2)$.
At fixed nonzero physical $p$ and fixed $\mu$,
\begin{equation}
\begin{split}
\left.\langle j_+^i(p)j_+^j(-p)\rangle\right|_{\psi_R,\mathrm{MS}}
&=\frac{2\delta^{ij}}{b_\omega}
 \frac1{(4\pi)^{1+\omega}\Gamma(2+\omega)}
 \left[\frac1\omega\left(-\frac{p_-}{4\pi p_+}+O(\omega)\right)
 +O(1)\right]\\
&=-\frac{\delta^{ij}}{4\pi}\frac{p_-}{p_+}+O(\omega).
\end{split}
\label{eq:sg-main-value}
\end{equation}
Comparing with~\eqref{eq:fit} gives $k_{\psi_R}=-2$. Taking the
limit of the $\psi_R$ propagator before the $\ell$ integral would miss
this contribution.

\subsection{Two \texorpdfstring{$\psi_R$}{psi R} exchanges}
\label{sec:double-psi}

\begin{figure}[htbp]
\centering
\begin{tikzpicture}[x=0.95cm,y=0.9cm,font=\small]
  \coordinate (a) at (-3.8,0); \coordinate (b) at (3.8,0);
  \coordinate (LT) at (-2.3,1); \coordinate (LB) at (-2.3,-1);
  \coordinate (RT) at (2.3,1); \coordinate (RB) at (2.3,-1);
  \draw[hyp fermion] (LB) -- (a) -- (LT);
  \draw[hyp fermion] (RT) -- (b) -- (RB);
  \draw[hyp scalar] (LT) -- (LB);
  \draw[hyp scalar] (RB) -- (RT);
  \draw[fermion] (LT) -- (RT);
  \draw[fermion] (RB) -- (LB);
  \foreach \v in {LT,LB,RT,RB}{\fill (\v) circle[radius=0.0625cm];}
  \jins{a}\jins{b}
  \node[left=4pt] at (a) {$j_+^i(p)$};
  \node[right=4pt] at (b) {$j_+^j(-p)$};
  \node[above left=1pt] at (-3.05,0.5) {$\lambda_L,\ r+p$};
  \node[below left=1pt] at (-3.05,-0.5) {$\lambda_L,\ r$};
  \node[above right=1pt] at (3.05,0.5) {$\lambda_L,\ s+p$};
  \node[below right=1pt] at (3.05,-0.5) {$\lambda_L,\ s$};
  \node[right=3pt] at (-2.3,0) {$H,\ r-\ell$};
  \node[left=3pt] at (2.3,0) {$H,\ s-\ell$};
  \node[above=2pt] at (0,1) {$\psi_R,\ \ell+p$};
  \node[below=2pt] at (0,-1) {$\psi_R,\ \ell$};
  \draw[-latex] (-2.855,-0.63) -- (-3.245,-0.37);
  \draw[-latex] (-3.245,0.37) -- (-2.855,0.63);
  \draw[-latex] (2.855,0.63) -- (3.245,0.37);
  \draw[-latex] (3.245,-0.37) -- (2.855,-0.63);
  \draw[-latex] (-2.3,0.3) -- (-2.3,-0.3);
  \draw[-latex] (2.3,-0.3) -- (2.3,0.3);
  \draw[-latex] (-0.3,1) -- (0.3,1);
  \draw[-latex] (0.3,-1) -- (-0.3,-1);
\end{tikzpicture}
\caption{Two $\psi_R$ propagators join two fundamental matter triangles.
Each triangle contains one $H$ propagator and two $\lambda_L$ propagators.
The fundamental loop momenta $r$ and $s$ are integrated in $d$ dimensions.
The induced loop momentum is $\ell$.}
\label{fig:double-psi-triangles}
\end{figure}
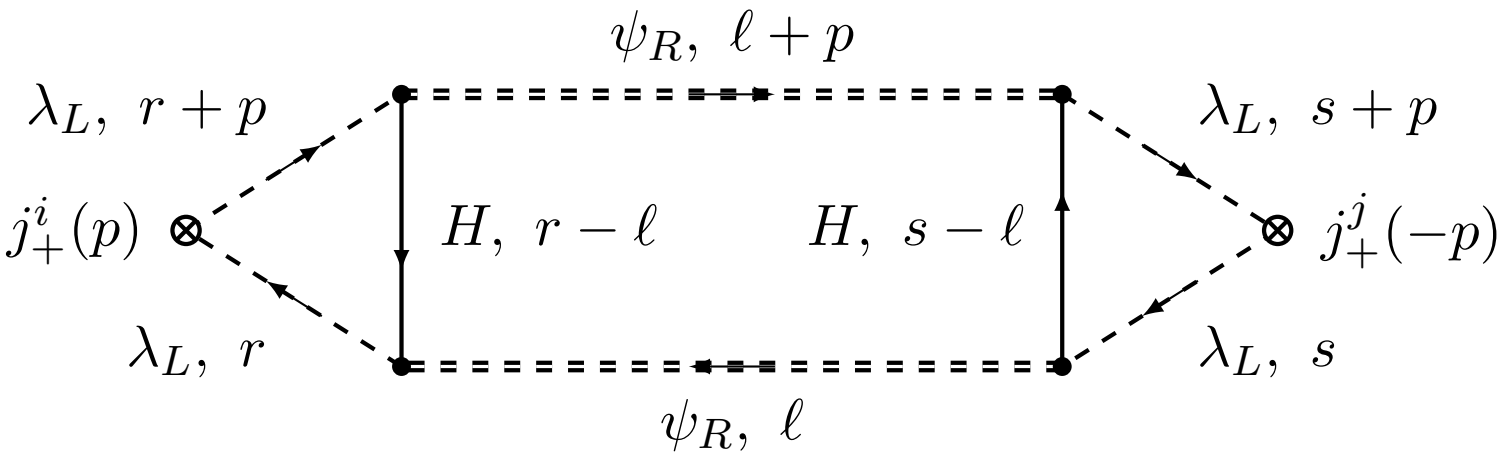

We now compute Figure~\ref{fig:families}(j), shown with its momenta
in Figure~\ref{fig:double-psi-triangles}.

Using the vertices~\eqref{eq:psi-yukawa} and the propagators
\eqref{eq:props} and~\eqref{eq:brst-input-kernels}, the graph is
\begin{equation}
\begin{split}
G_{\omega,\epsilon}^{ij}(p)
&\equiv\left.\langle j_+^i(p)j_+^j(-p)\rangle\right|_{\psi_R\psi_R}
\\
&=-\frac{2\delta^{ij}}{b_\omega^2}
\int_\ell^{(D)}\int_r^{(d)}\int_s^{(d)}
\\[-2pt]
&\qquad\times
\frac{\ell_+(\ell+p)_+\,r_-(r+p)_-\,s_-(s+p)_-}
{(\ell^2)^\omega[(\ell+p)^2]^\omega
(r-\ell)^2(s-\ell)^2r^2(r+p)^2s^2(s+p)^2}.
\end{split}
\label{eq:bb-main-raw}
\end{equation}
The factor $b_\omega^{-2}$ comes from the two induced $\psi_R$
propagators. The two flavour sums cancel the two factors of
$N_f^{-1}$ from these propagators. As in
subsection~\ref{sec:single-psi}, the factor $1/2$ for independent
$\psi_R$ components cancels the trace over the two spectator spinor components,
on which the current does not act. This leaves the current trace and
Yukawa factors in the coefficient of
\eqref{eq:bb-main-raw}, as evaluated in~\eqref{eq:psi-diagram-coefficients}.

The $r$ and $s$ integrals over the two fundamental triangles are done
in $d$ dimensions, where they converge at fixed positive $\omega$ and
$\ell\ne0,-p$. We do them first, at fixed induced momentum $\ell$, and
then the $\ell$ integral, which has an ultraviolet divergence, in $D$
dimensions.\footnote{Doing the $r$ and $s$ integrals first does not
change the result. As for the single exchange
(appendix~\ref{app:single-exchange-analyticity}), the integral
converges absolutely once a term that integrates to zero is removed.
Here absolute convergence fails only where $r$, $s$ and $\ell$ are all
large, and there the integrand is the square of the first term
of the large-momentum form~\eqref{eq:psi-remainder-bound} of the
triangle, whose angular factor
$n_+^2n_-^4$ averages to zero (appendix~\ref{app:double-psi-uv}).} Each triangle, normalised by the factor $2/b_\omega$, is
\begin{equation}
V_\omega(\ell,p)=\frac2{b_\omega}\int_r^{(d)}
\frac{r_-(r+p)_-}{(r-\ell)^2r^2(r+p)^2},
\label{eq:bb-main-triangle}
\end{equation}
and the graph becomes
\begin{equation}
G_{\omega,\epsilon}^{ij}(p)
=-\frac{\delta^{ij}}2
\int_\ell^{(D)}
\frac{\ell_+(\ell+p)_+}{(\ell^2)^\omega[(\ell+p)^2]^\omega}
\,V_\omega(\ell,p)^2.
\label{eq:psi-outer-integral-main}
\end{equation}
Since $b_\omega^{-2}\sim\omega^2$ by~\eqref{eq:bomega-limit}, a finite
contribution requires a factor $1/\omega$ from each triangle. By the
counting at the start of this section, it can only come from the
soft-$H$ region. We now show that each of these regions gives a
$1/\omega$ contribution. Appendix~\ref{app:bubble-uniform-bounds} shows
that no other region contributes at this order once the ultraviolet
divergence has been minimally subtracted.

Fix $\ell\ne0,-p$ and change variables
in~\eqref{eq:bb-main-triangle} to the $H$ momentum $k=r-\ell$. Choose
$\tau<\frac12\min(|\ell|,|\ell+p|)$. Inside the ball $|k|<\tau$,
neither $\lambda_L$ denominator vanishes, and we can Taylor expand the
integrand about $k=0$, apart from its factor $1/k^2$:
\begin{equation}
\frac{(\ell+k)_-(\ell+k+p)_-}{k^2(\ell+k)^2(\ell+k+p)^2}
=\frac1{k^2}\left[\frac{\ell_-(\ell+p)_-}{\ell^2(\ell+p)^2}
+\text{terms containing }k\right].
\label{eq:psi-soft-taylor-main}
\end{equation}
The constant term multiplies an elementary soft integral,
\begin{equation}
\int_{|k|<\tau}\frac{d^dk}{(2\pi)^d}\frac1{k^2}
=\frac{\tau^{2\omega}}
{(4\pi)^{1+\omega}\Gamma(1+\omega)\omega}
=\frac1{4\pi\omega}+O(\omega^0).
\label{eq:psi-triangle-soft-bubble}
\end{equation}
By~\eqref{eq:bomega-limit}, this is $b_\omega/2$ at leading order, so
the prefactor $2/b_\omega$ in~\eqref{eq:bb-main-triangle} turns it
into one. The cut-off $\tau$ affects the finite terms but not the
coefficient of $1/\omega$.

In appendix~\ref{app:psi-fixed} we show that all other regions of the
$r$ integration contribute at $O(\omega)$. Therefore
\begin{equation}
V_\omega(\ell,p)=\frac{\ell_-(\ell+p)_-}{\ell^2(\ell+p)^2}+O(\omega)
\qquad(\ell\ne0,-p).
\label{eq:psi-triangle-soft}
\end{equation}
The $s$ triangle is the same function, with soft region $s-\ell\to0$.
In the surviving term both $H$ momenta are soft, so the four
$\lambda_L$ propagators are evaluated at the two $\psi_R$ momenta,
and the integrand of~\eqref{eq:psi-outer-integral-main}
reduces to that of the $\lambda_L$ current bubble, up to the continued
components of $\ell$ and induced powers that tend to one.

These statements hold at fixed $\ell$, and
appendix~\ref{app:bubble-uniform-bounds} shows that they survive the
$\ell$ integral. At fixed $\omega$ that integral has an ultraviolet
pole. It comes from large $\ell$, where one triangle is hard, with all
its momenta large, while the other has its loop momentum of order $p$.
The hard triangle is then the $\psi_R$ correction $\Gamma_\psi^i$ to the
current vertex~\eqref{eq:ward-direct-vertices}, inserted into the free
$\lambda_L$ loop, so the pole is cancelled by the counterterm
$\delta c_B$ of~\eqref{eq:ward-counterterms} that already cancels the
pole of the current vertex. Its minimally subtracted finite part
vanishes as $\omega\to0$. After the subtraction, large $\ell$, the
neighbourhoods of $\ell=0$ and $\ell=-p$, and the continued components
of $\ell$ contribute nothing in the limit. The minimally subtracted
graph $G_{\mathrm{MS}}$ therefore reduces to the current bubble:
\begin{equation}
\lim_{\omega\to0}G_{\mathrm{MS}}^{ij}(p)
=-\frac{\delta^{ij}}2\lim_{\omega\to0}
\int_\ell^{(d)}
\frac{\ell_-(\ell+p)_-}{\ell^2(\ell+p)^2}.
\label{eq:psi-bubble-comparison}
\end{equation}

It remains to evaluate the current bubble at general $d$ before
taking its limit. The tensor identity~\eqref{eq:bubble} gives
\begin{equation}
\int_\ell^{(d)}
\frac{\ell_-(\ell+p)_-}{\ell^2(\ell+p)^2}
=-\frac{\omega b_\omega}{2(1+2\omega)}p_-^2(p^2)^{\omega-1}.
\label{eq:psi-final-current-bubble}
\end{equation}
Combining~\eqref{eq:psi-bubble-comparison} and
\eqref{eq:psi-final-current-bubble}, we obtain
\begin{equation}
G_{\mathrm{MS}}^{ij}(p)
\xrightarrow{\ \omega\to0\ }
\frac{\delta^{ij}}{8\pi}\frac{p_-}{p_+}.
\label{eq:bb-main-value}
\end{equation}
Comparing with~\eqref{eq:fit} gives $k_{\psi_R\psi_R}=+1$.

\subsection{Single \texorpdfstring{$\phi$}{phi} exchange}
\label{sec:single-phi}

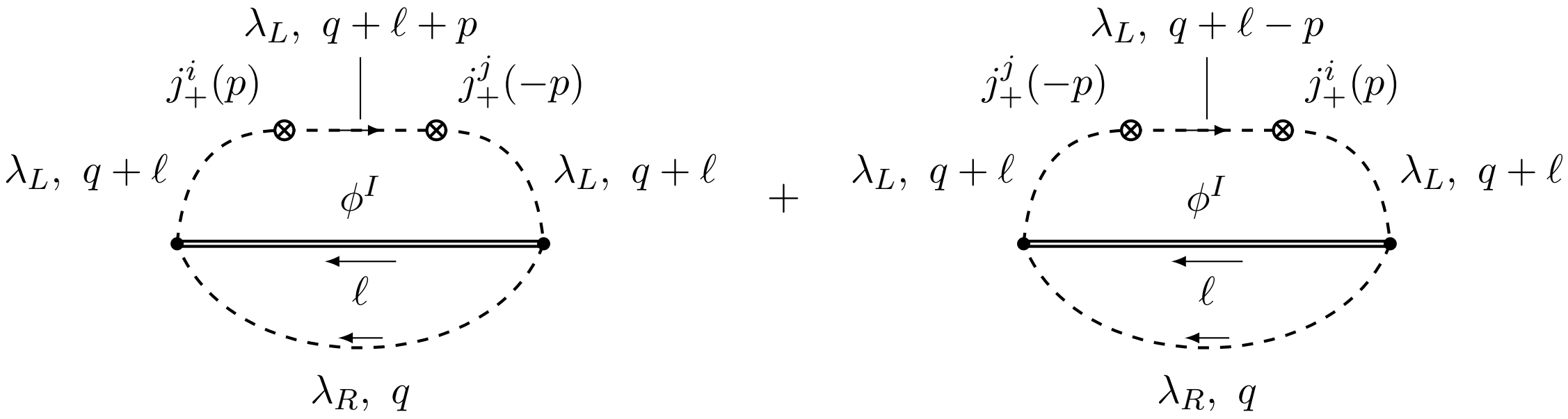
\begin{figure}[htbp]
\centering
\begingroup
\newcommand{\phigraph}[3]{%
\begin{tikzpicture}[x=0.85cm,y=0.8cm,font=\small,baseline=(current bounding box.center)]
  \coordinate (L) at (-2.05,0); \coordinate (R) at (2.05,0);
  \coordinate (a) at (-0.85,1.35); \coordinate (b) at (0.85,1.35);
  \draw[hyp fermion] (L) .. controls (-1.95,1.15) and (-1.4,1.35) .. (a);
  \draw[hyp fermion] (a) -- (b);
  \draw[-latex] (-0.25,1.35) -- (0.25,1.35);
  \draw[hyp fermion] (b) .. controls (1.4,1.35) and (1.95,1.15) .. (R);
  \draw[hyp fermion] (R) .. controls (1.45,-1.65) and (-1.45,-1.65) .. (L);
  \draw[scalar] (L) -- (R);
  \fill (L) circle[radius=0.0625cm]; \fill (R) circle[radius=0.0625cm];
  \jins{a}\jins{b}
  \node[above left=2pt] at (a) {$#1$};
  \node[above right=2pt] at (b) {$#2$};
  \node[above] at (0,0.12) {$\phi^I$};
  \draw[-latex] (0.40,-0.21) -- (-0.40,-0.21) node[midway,below] {$\ell$};
  \node[left] at (-1.98,0.85) {$\lambda_L,\ q+\ell$};
  \node[right] at (1.98,0.85) {$\lambda_L,\ q+\ell$};
  \node[above] at (0,2.2) {$\lambda_L,\ q+\ell #3 p$};
  \draw[thin] (0,2.22) -- (0,1.48);
  \node[below] at (0,-1.38) {$\lambda_R,\ q$};
  \draw[-latex] (0.25,-1.12) -- (-0.25,-1.12);
\end{tikzpicture}}
\phigraph{j_+^i(p)}{j_+^j(-p)}{+}
\hspace{2mm}$+$\hspace{2mm}
\phigraph{j_+^j(-p)}{j_+^i(p)}{-}
\endgroup
\caption{The two current orderings for single $\phi$ exchange. The double
solid line is the induced $\phi^I$ propagator. The dashed lines are
$\lambda_L$ and $\lambda_R$, with momenta as indicated. The circled
crosses denote the current insertions.}
\label{fig:single-phi-orderings}
\end{figure}

The diagrams in Figure~\ref{fig:families}(e) and (f) insert a
$\phi$--$\lambda_R$ loop on a $\lambda_L$ line. The two
current orderings are shown in Figure~\ref{fig:single-phi-orderings}.
We will reduce the calculation to two successive one-loop integrals,
subtract the ultraviolet pole at fixed $d=2+2\omega$, and then take
$d\to2$.

It is useful to write the relevant Yukawa interaction with the four
real fields $\phi^I$, $I=1,\ldots,4$:
\begin{equation}
\mathcal L_{\lambda\phi}
=\phi^I\left[
\bar\lambda_{L\dot\alpha}(\gamma^I)^{\dot\alpha}{}_{\beta}\lambda_R^\beta
+\bar\lambda_{R\alpha}(\widetilde\gamma^I)^{\alpha}{}_{\dot\beta}
\lambda_L^{\dot\beta}\right].
\label{eq:phi-yukawa}
\end{equation}
The matrices $\gamma^I$ and $\widetilde\gamma^I$ are defined
in~\eqref{eq:phi-gamma-epsilon}--\eqref{eq:phi-gamma-pauli}.
Each current insertion contributes $\tfrac i2\sigma^i$ through the source
coupling~\eqref{eq:source-coupling}. Contracting the $\phi$ indices
between the two Yukawa vertices gives
\begin{equation}
\frac14\sum_{I=1}^4\operatorname{tr}_2
 (\sigma^i\sigma^j\gamma^I\widetilde\gamma^I)
=\operatorname{tr}_2(\sigma^i\sigma^j)=2\delta^{ij}.
\label{eq:main-scalar-traces-proposal}
\end{equation}
Here we used the gamma-matrix identity~\eqref{eq:phi-gamma-sum}.
The sum over the $N_f$ flavours in the $\lambda$ loop cancels the
$1/N_f$ in the $\phi$ propagator~\eqref{eq:phi-lines}. With both
current orderings and both orders of the scalar legs in the fundamental
loop included, and with the real-boson determinant exponent $-1/2$
stated after~\eqref{eq:ledger}, the two diagrams give
\begin{equation}
\begin{split}
\left.\langle j_+^i(p)j_+^j(-p)\rangle\right|_\phi
={}&\frac{\delta^{ij}}{b_\omega}
\int_\ell^{(D)}\int_q^{(d)}
\frac{q_+(q+\ell)_-^2}
 {(\ell^2)^\omega q^2[(q+\ell)^2]^2}\\
&\quad\times\left[
 \frac{(q+\ell+p)_-}{(q+\ell+p)^2}
+\frac{(q+\ell-p)_-}{(q+\ell-p)^2}\right].
\end{split}
\label{eq:main-scalar-single-proposal}
\end{equation}
As in subsection~\ref{sec:single-psi}, the $\phi$--$\lambda_R$
subgraph is a self-energy, $\Sigma_\phi$
of~\eqref{eq:ward-direct-selfenergies}. Its pole
in~\eqref{eq:phi-bubble-laurent} is proportional to the $\lambda_L$
kinetic operator and is cancelled by $\delta Z_\lambda$.

With $r=q+\ell$, the subtracted graph reduces to
\begin{equation}
\left.\langle j_+^i(p)j_+^j(-p)\rangle\right|_{\phi,\mathrm{MS}}
=\frac{2\delta^{ij}}{b_\omega}
\int_r^{(d)}
\frac{r_-^2(r_-+p_-)}{(r^2)^2(r+p)^2}
\left[\int_\ell^{(D)}
\frac{(r-\ell)_+}{(\ell^2)^\omega(r-\ell)^2}
\right]_{\mathrm{MS}}.
\label{eq:phi-sequential-reduction}
\end{equation}
The two current orderings give equal integrals by momentum reflection.
The bracket denotes the same subtracted limit as in
\eqref{eq:psi-sequential-reduction}. The last paragraph of
appendix~\ref{app:single-exchange-analyticity} proves this reduction.

The $\ell$ integral in~\eqref{eq:phi-sequential-reduction} is the
second line of~\eqref{eq:main-scalar-convolution-proposal} at
$v=\omega-\epsilon/2$. Expanding at fixed $\omega$, with
$\mu^\epsilon$ restored,
\begin{equation}
\begin{split}
&\int_\ell^{(D)}
 \frac{(r-\ell)_+}{(\ell^2)^\omega(r-\ell)^2}\\
&\quad=
\frac{\omega r_+}{(4\pi)^{1+\omega}\Gamma(2+\omega)}
\left[\frac2\epsilon+\log\frac{4\pi\mu^2}{r^2}
 +\psi(2+\omega)+\frac1{1+\omega}+O(\epsilon)\right].
\end{split}
\label{eq:phi-bubble-laurent}
\end{equation}
Minimal subtraction removes the
$2/\epsilon$ term. The remaining bracket contains a constant and
$-\log(r^2/\mu^2)$. Their $r$ integrals
are~\eqref{eq:psi-remaining-bubble} and~\eqref{eq:lambda-log-finite},
both finite as $\omega\to0$. The subtracted bubble carries the explicit
factor $\omega$ of~\eqref{eq:phi-bubble-laurent}, and the induced $\phi$
propagator contributes $b_\omega^{-1}=O(\omega)$. Since the $r$
integral has no singularity that can compensate them, at fixed nonzero
physical $p$
\begin{equation}
\left.\langle j_+^i(p)j_+^j(-p)\rangle\right|_{\phi,\mathrm{MS}}
=\delta^{ij}\frac{p_-}{p_+}\,O(\omega^2).
\label{eq:phi-single-leading}
\end{equation}
This contribution vanishes in the physical limit and gives
$k_\phi=0$ in~\eqref{eq:fit}.

\subsection{Two \texorpdfstring{$\phi$}{phi} exchanges}
\label{sec:double-phi}

\begin{figure}[htbp]
\centering
\begin{tikzpicture}[x=0.95cm,y=0.9cm,font=\small]
  \coordinate (a) at (-3.8,0); \coordinate (b) at (3.8,0);
  \coordinate (LT) at (-2.3,1); \coordinate (LB) at (-2.3,-1);
  \coordinate (RT) at (2.3,1); \coordinate (RB) at (2.3,-1);
  \draw[hyp fermion] (LB) -- (a) -- (LT);
  \draw[hyp fermion] (RT) -- (b) -- (RB);
  \draw[hyp fermion] (LT) -- (LB);
  \draw[hyp fermion] (RB) -- (RT);
  \draw[scalar] (LT) -- (RT);
  \draw[scalar] (RB) -- (LB);
  \foreach \v in {LT,LB,RT,RB}{\fill (\v) circle[radius=0.0625cm];}
  \jins{a}\jins{b}
  \node[left=4pt] at (a) {$j_+^i(p)$};
  \node[right=4pt] at (b) {$j_+^j(-p)$};
  \node[above left=1pt] at (-3.05,0.5) {$\lambda_L,\ r+p$};
  \node[below left=1pt] at (-3.05,-0.5) {$\lambda_L,\ r$};
  \node[above right=1pt] at (3.05,0.5) {$\lambda_L,\ s+p$};
  \node[below right=1pt] at (3.05,-0.5) {$\lambda_L,\ s$};
  \node[right=3pt] at (-2.3,0) {$\lambda_R,\ r-\ell$};
  \node[left=3pt] at (2.3,0) {$\lambda_R,\ s-\ell$};
  \node[above=2pt] at (0,1) {$\phi^J,\ \ell+p$};
  \node[below=2pt] at (0,-1) {$\phi^I,\ \ell$};
  \draw[-latex] (-2.855,-0.63) -- (-3.245,-0.37);
  \draw[-latex] (-3.245,0.37) -- (-2.855,0.63);
  \draw[-latex] (2.855,0.63) -- (3.245,0.37);
  \draw[-latex] (3.245,-0.37) -- (2.855,-0.63);
  \draw[-latex] (-2.3,0.3) -- (-2.3,-0.3);
  \draw[-latex] (2.3,-0.3) -- (2.3,0.3);
  \draw[-latex] (-0.3,1) -- (0.3,1);
  \draw[-latex] (0.3,-1) -- (-0.3,-1);
\end{tikzpicture}
\caption{Two induced $\phi$ propagators join two fundamental triangles.
The segments meeting a current are $\lambda_L$, while the third segment in
each triangle is $\lambda_R$. Both induced $\phi$ propagators are
double solid. The two fundamental loop momenta are $r$ and $s$.}
\label{fig:double-phi-triangles}
\end{figure}
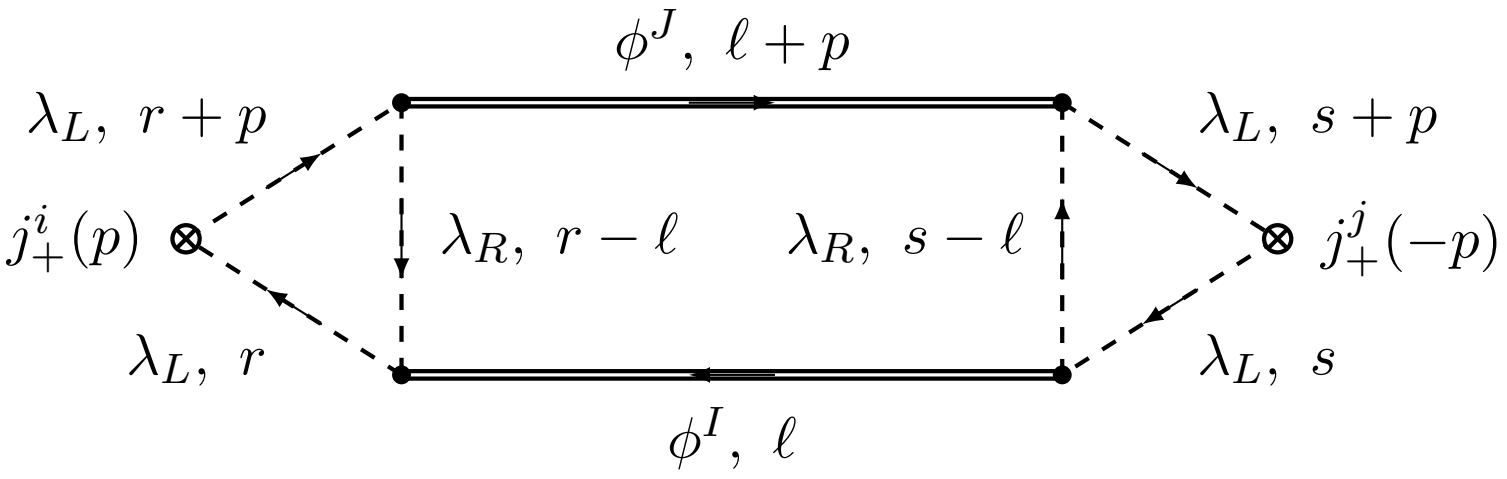

Figure~\ref{fig:families}(i), shown with its momenta in
Figure~\ref{fig:double-phi-triangles}, has two induced $\phi$
propagators joining two fundamental triangles.
Each triangle contains two $\lambda_L$ propagators meeting at the
current and a $\lambda_R$ propagator on its third side. As in
subsection~\ref{sec:double-psi}, the two induced propagators give
$b_\omega^{-2}=O(\omega^2)$ by \eqref{eq:bomega-limit}.
Here there is no $H$ propagator whose soft region could
compensate it. The $\lambda_R$ line carries the numerator
$(r-\ell)_+$, so the triangle $T_\omega$ below has no soft $1/k^2$ region
or factor $1/\omega$. We subtract the ultraviolet pole
of the leading large-$\ell$ terms, as in subsection~\ref{sec:double-psi},
and bound the remainder. Both are $O(\omega^2)$.

Using the Yukawa vertices~\eqref{eq:phi-yukawa} and the
propagators~\eqref{eq:phi-lines}, write the contribution
$G_{\phi\phi,\omega,\epsilon}^{ij}(p)
\equiv\left.\langle j_+^i(p)j_+^j(-p)\rangle\right|_{\phi\phi}$ as
\begin{equation}
\begin{aligned}
G_{\phi\phi,\omega,\epsilon}^{ij}(p)
&=\frac{2\delta^{ij}}{b_\omega^2}
\int_\ell^{(D)}
\frac{T_\omega(\ell,p)^2}
{(\ell^2)^\omega[(\ell+p)^2]^\omega},\\
T_\omega(\ell,p)
&=\int_r^{(d)}
\frac{(r-\ell)_+r_-(r+p)_-}
{(r-\ell)^2r^2(r+p)^2}.
\end{aligned}
\label{eq:phiphi-graph}
\end{equation}
The two flavour sums cancel the two inverse factors of $N_f$
from the induced $\phi$ propagators. The two orders of the Yukawa
vertices in a triangle give the current trace
$\tfrac12\operatorname{tr}_2[\sigma^i(\gamma^I\widetilde\gamma^J
-\gamma^J\widetilde\gamma^I)]$. The scalar indices are reversed
in the oppositely oriented triangle, so their contraction is
$16\delta^{ij}$, as evaluated in~\eqref{eq:scalar-current-trace}.
The factor $\tfrac12$ of the real-$\phi$ determinant, the
contraction $16$ and the two propagators~\eqref{eq:phi-lines} with their
flavour sums give $\tfrac12\cdot16\cdot N_f^2/(2N_fb_\omega)^2=2/b_\omega^2$.
This is the magnitude of the coefficient in~\eqref{eq:phiphi-graph};
appendix~\ref{app:ward-yukawa} collects the remaining phases. The momentum reversals
used to put both triangles in the same form are
\eqref{eq:scalar-triangle-routings}.

The numerator is $T_\omega^2$, not its absolute square.
This matters below: under a rotation of the physical plane by an
angle $\theta$, the squares of the two large-$\ell$ terms of $T_\omega$
carry phases $e^{\mp2i\theta}$ and average to zero over $\theta$.
The fundamental triangle is UV finite. Only the $\ell$ integral has a UV pole.

The regions $r\sim\ell$ and $r\sim p$ of the triangle, evaluated
exactly in~\eqref{eq:phiphi-soft}--\eqref{eq:phiphi-hard}, give the
complete leading large-$\ell$ form $\widetilde T_\omega$ of
the triangle,
\begin{equation}
\widetilde T_\omega(\ell,p)=\frac{\omega b_\omega}{2(1+2\omega)}
\Bigl\{\ell_-(\ell^2)^{\omega-1}
\bigl[1+\omega+(1-\omega)\tfrac{\widehat\ell^{\,2}}{\ell^2}\bigr]
+\tfrac{\ell_+}{\ell^2}p_-^2(p^2)^{\omega-1}\Bigr\},
\label{eq:phiphi-reference}
\end{equation}
with a remainder smaller by one power of $|\ell|$, up to a
logarithm~\eqref{eq:phiphi-triangle-UV}. The structure is as in
appendix~\ref{app:double-psi-uv}. The squares of the two terms
in~\eqref{eq:phiphi-reference} are proportional to $\ell_-^2$ and
$\ell_+^2$ and average to zero over $\theta$, while their
cross term survives and produces the ultraviolet pole. Each term
of~\eqref{eq:phiphi-reference} carries $\omega b_\omega$, so the cross
term cancels $b_\omega^{-2}$ only up to a factor $\omega^2$, and the
pole and its minimally subtracted finite part are $O(\omega^2)$. As in
subsection~\ref{sec:double-psi}, the pole is a current-vertex
subdivergence, here $\Gamma_\phi^i$ of~\eqref{eq:ward-direct-vertices}
inserted into the free $\lambda_L$ loop, and it is cancelled by
$\delta c_B$. Unlike the two-$\psi_R$ case, nothing compensates the
factor $b_\omega^{-2}$ in the rest of the graph. Away from
$\ell=0,-p$ the triangle is bounded uniformly in $\omega$, at these two
points it grows only logarithmically~\eqref{eq:phiphi-collision}, and
after the subtraction its large-$\ell$ terms are integrable.
Appendix~\ref{app:phi-subtraction} shows that the subtracted remainder
is bounded uniformly in $\omega$. Restoring $b_\omega^{-2}$ gives
\begin{equation}
G_{\phi\phi,\mathrm{MS}}^{ij}(p)
=\delta^{ij}\frac{p_-}{p_+}O(\omega^2)
\longrightarrow0.
\label{eq:phiphi-result}
\end{equation}
The two-$\phi$ contribution to the level in~\eqref{eq:fit} therefore vanishes.

\subsection{Gauge exchange}
\label{sec:gauge-exchange}

The final diagrams, Figure~\ref{fig:families}(b), (c) and (d), have one induced
gauge propagator joining two points on the current loop. Gauge vertices preserve chirality,
so all four matter lines are $\lambda_L$ and both attachments
are $-iA_+\bar\lambda_L\lambda_L$.
The induced gauge propagator follows from the transverse kernel $K_A$
of~\eqref{eq:brst-input-kernels} once the gauge is fixed. With the BRST
gauge fixing of~\cite{BRST}, whose subsection~4.3 derives it, it is
\begin{equation}
G_{A,\mu\nu}(\ell)=\frac{(\ell^2)^{-\omega}}{2N_fb_\omega}
(P_{\mu\nu}+\xi L_{\mu\nu}),\qquad
P_{\mu\nu}=\delta_{\mu\nu}-L_{\mu\nu},\quad
L_{\mu\nu}=\frac{\ell_\mu\ell_\nu}{\ell^2}.
\label{eq:brst-input-gauge}
\end{equation}
Here $\xi$ is the dimensionless parameter of the gauge-fixing term
of~\cite{BRST}, $(\partial\cdot A)(-\partial^2)^{\omega-1}(\partial\cdot
A)/\xi$ up to normalisation, which has the momentum dependence of the
induced kinetic term. It is normalised so that at $\xi=1$ the
propagator is proportional to $\delta_{\mu\nu}$.

Each attachment selects $e_+^\mu=(1,i,0,\ldots)$. Since this
vector is null,
\begin{equation}
e_+^\mu P_{\mu\nu}e_+^\nu=-\frac{\ell_+^2}{\ell^2},
\qquad
e_+^\mu L_{\mu\nu}e_+^\nu=\frac{\ell_+^2}{\ell^2},
\label{eq:gauge-null-projections}
\end{equation}
and hence, for $\xi=1$,
\begin{equation}
e_+^\mu G_{A,\mu\nu}(\ell)e_+^\nu
=\frac{\xi-1}{2N_fb_\omega}
\frac{\ell_+^2}{(\ell^2)^{1+\omega}}=0.
\label{eq:main-gauge-zero-proposal}
\end{equation}
Every diagram therefore vanishes before integration in the
Feynman-like gauge $\xi=1$ of~\cite{BRST}, including in the
continued dimension. The longitudinal term from integrating
out the Nakanishi--Lautrup field $b$ is essential to this
cancellation. The abelian ghost and $b$ determinants are
independent of the current source. Unlike the scalar and gaugino
cases, there is no family with two induced gauge propagators. It
would need a fundamental loop carrying one current and two gauge
attachments, as in Figure~\ref{fig:families}(i) and (j). The gauge
field couples to $\lambda_L$ through the identity in $\suL$, so the
trace over the $\suL$ doublet in such a loop is
$\operatorname{tr}_2\sigma^i=0$. Mixed pairs, such as one gauge and one
scalar propagator, are excluded by chirality and field content in
appendix~\ref{app:diagram-count}.

At $\xi=1$ the gauge contribution to the level therefore vanishes. As a
check that this does not depend on the gauge parameter within the
ordered DDR limits, appendix~\ref{app:gauge-general} repeats the
calculation at general fixed finite $\xi$. Every gauge diagram is then
proportional to $(\xi-1)/b_\omega=O(\omega)$. At general $\xi$
the diagrams no longer vanish before integration. Diagrams (b) and (c)
of Figure~\ref{fig:families}, with both gauge attachments on the same
segment of the loop between the currents, are products of two bubbles.
The current identity~\eqref{eq:current-identity} reduces diagram (d),
with one attachment on each segment, to the same kind of product and a remainder
$R_A$ with two hatted numerators~\eqref{eq:gauge-alternating-reduction}. The subtracted bubble
terms, \eqref{eq:gauge-adjacent-ms} for (b) and (c) and the statement
after~\eqref{eq:gauge-alternating-residue} for (d), and the
remainder~\eqref{eq:gauge-R-bound} produce no compensating
$1/\omega$, so
\begin{equation}
\left.\langle j_+^i(p)j_+^j(-p)\rangle
\right|_{\text{gauge diagrams},\,\mathrm{MS}}
=\delta^{ij}\frac{p_-}{p_+}\,O(\omega)\longrightarrow0
\label{eq:gauge-ordered-bound}
\end{equation}
at every fixed finite gauge parameter $\xi$.

\section{Identifying the physical current}
\label{sec:current-mixing}
\label{sec:ward-identities}

Equation~\eqref{eq:final} gives $\lev=\Nf-1+O(1/\Nf)$ from the
two-point function of the bilinear~\eqref{eq:mix-current}. To read
this coefficient as the R-current level, we test whether the
regulated insertion has the required symmetry charge or needs a
finite normalisation factor. A relative normalization change of order $1/\Nf$ would
change the leading order-$\Nf$ two-point function at order one,
precisely where the $-1$ occurs. We therefore test the charge
independently of the anomaly prediction.

We write a possible correction as
\begin{equation}
 \mathcal J_{\rm phys}^i
 =\left(1+\frac{z_1}{\Nf}\right)\mathcal J_{\rm reg}^i
  +\frac1{\Nf}\delta\mathcal J^i+O(\Nf^{-2}).
 \label{eq:mix-finite}
\end{equation}
Here $\mathcal J^i_{\rm reg}$ is the regulated bilinear~\eqref{eq:mix-current}
whose two-point function section~\ref{sec:strict} computes, and
$\delta\mathcal J^i$ contains operators with the same charges and
engineering dimension. Since $H$ is an $\suL$ singlet of engineering
dimension zero, these include normal-ordered dressings such as
$:\!H^\dagger H\mathcal J^i\!:$. The two-fermion Ward identity fixes
$z_1$. It has no external $H$ legs and does not see such dressings,
which we exclude in section~\ref{sec:discussion}. We work in the abelian
theory, to the accuracy of the constant term in the level.

\label{sec:ward-two-fermion}
\label{sec:ward-defects}

Let $K_{\lambda_L,\rm eff}=G_{\lambda_L,\rm full}^{-1}$ be the interacting inverse
fermion propagator and $\Gamma_j^i$ the amputated proper vertex of
$j_+^i=i\mathcal J^i$. Their free values are $i\kappa_+$ and
$\tfrac i2\sigma^i$. Inserting the divergence of the current
between two fermion legs should give the symmetry transformation of
each external fermion:
\begin{equation}
 p_+\Gamma_j^i(\kappa+p,\kappa)
 =\tfrac12\bigl[K_{\lambda_L,\rm eff}(\kappa+p)\sigma^i-\sigma^iK_{\lambda_L,\rm eff}(\kappa)\bigr].
 \label{eq:ward-residual}
\end{equation}
This identity compares the current coupling with the fermion's own
normalisation. A common correction leaves the canonically normalised charge unchanged.

\begin{figure}[tbp]
\centering
\begingroup
\begin{tikzpicture}[x=0.8cm,y=0.8cm,font=\small, every node/.style={inner sep=1.5pt}]
  \begin{scope}
    \coordinate (L) at (1.3,0); \coordinate (R) at (3.7,0);
    \draw[hyp fermion] (0,0)--(L);
    \draw[hyp fermion] (R)--(5.0,0);
    \draw[fermion] (L) to[out=65,in=115] (R);
    \draw[hyp scalar] (L) to[out=-65,in=-115] (R);
    \fill (L) circle (0.045cm); \fill (R) circle (0.045cm);
    \node at (0.5,0.3) {$\kappa$}; \node at (4.5,0.3) {$\kappa$};
    \node at (0.5,-0.33) {$\lambda_L$};
    \node at (4.5,-0.33) {$\lambda_L$};
    \node at (2.5,1.1) {$\psi_R(\ell)$};
    \node at (2.5,-1.1) {$H(\kappa-\ell)$};
    \node at (2.5,-1.75) {$\Sigma_\psi(\kappa)$};
  \end{scope}
  \begin{scope}[xshift=5.5cm]
    \coordinate (L) at (1.3,0); \coordinate (R) at (4.3,0);
    \coordinate (V) at (2.8,0.95);
    \draw[hyp fermion] (0,0)--(L);
    \draw[hyp fermion] (R)--(5.6,0);
    \draw[fermion] (L) to[out=65,in=180] (V);
    \draw[fermion] (V) to[out=0,in=115] (R);
    \draw[hyp scalar] (L) to[out=-55,in=-125] (R);
    \draw[->] (2.8,1.75)--(2.8,1.12);
    \draw[thick,fill=white] (V) circle (0.12cm);
    \fill (L) circle (0.045cm); \fill (R) circle (0.045cm);
    \node at (0.5,0.3) {$\kappa$}; \node at (5.0,0.3) {$\kappa+p$};
    \node at (0.5,-0.33) {$\lambda_L$};
    \node at (5.0,-0.33) {$\lambda_L$};
    \node[anchor=east] at (2.2,1.3) {$\psi_R(\ell)$};
    \node[anchor=west] at (3.4,1.3) {$\psi_R(\ell+p)$};
    \node[anchor=west] at (2.85,1.6) {$p$};
    \node at (2.8,0.45) {$j^i$};
    \node at (2.8,-1.1) {$H(\kappa-\ell)$};
    \node at (2.8,-1.75) {$\Gamma_\psi^i(\kappa+p,\kappa)$};
  \end{scope}
  \begin{scope}[yshift=-3.6cm]
    \coordinate (L) at (1.3,0); \coordinate (R) at (3.7,0);
    \draw[hyp fermion] (0,0)--(L);
    \draw[hyp fermion] (R)--(5.0,0);
    \draw[scalar] (L) to[out=65,in=115] (R);
    \draw[hyp fermion] (L) to[out=-65,in=-115] (R);
    \fill (L) circle (0.045cm); \fill (R) circle (0.045cm);
    \node at (0.5,0.3) {$\kappa$}; \node at (4.5,0.3) {$\kappa$};
    \node at (0.5,-0.33) {$\lambda_L$};
    \node at (4.5,-0.33) {$\lambda_L$};
    \node at (2.5,1.1) {$\phi(\ell)$};
    \node at (2.5,-1.1) {$\lambda_R(\kappa-\ell)$};
    \node at (2.5,-1.75) {$\Sigma_\phi(\kappa)$};
  \end{scope}
  \begin{scope}[xshift=5.5cm,yshift=-3.6cm]
    \coordinate (L) at (1.3,0); \coordinate (R) at (4.3,0);
    \coordinate (V) at (2.8,0.95);
    \draw[hyp fermion] (0,0)--(L);
    \draw[hyp fermion] (R)--(5.6,0);
    \draw[scalar] (L) to[out=65,in=180] (V);
    \draw[scalar] (V) to[out=0,in=115] (R);
    \draw[hyp fermion] (L) to[out=-55,in=-125] (R);
    \draw[->] (2.8,1.75)--(2.8,1.12);
    \draw[thick,fill=white] (V) circle (0.12cm);
    \fill (L) circle (0.045cm); \fill (R) circle (0.045cm);
    \node at (0.5,0.3) {$\kappa$}; \node at (5.0,0.3) {$\kappa+p$};
    \node at (0.5,-0.33) {$\lambda_L$};
    \node at (5.0,-0.33) {$\lambda_L$};
    \node[anchor=east] at (2.2,1.3) {$\phi(\ell)$};
    \node[anchor=west] at (3.4,1.3) {$\phi(\ell+p)$};
    \node[anchor=west] at (2.85,1.6) {$p$};
    \node at (2.8,0.45) {$j^i$};
    \node at (2.8,-1.1) {$\lambda_R(\kappa-\ell)$};
    \node at (2.8,-1.75) {$\Gamma_\phi^i(\kappa+p,\kappa)$};
  \end{scope}
\end{tikzpicture}
\endgroup
\caption{The two charged exchange channels in the two-fermion Ward
identity: self-energies on the left, current insertions on the right.
Single solid and dashed lines are $H$ and $\lambda$, double solid and
dashed lines $\phi$ and $\psi_R$. The charged line carries momentum
from left to right. An open circle is its induced one-current vertex,
with current momentum $p$ entering along the thin leg. Phases and
component factors are in~\eqref{eq:ward-direct-selfenergies} and~\eqref{eq:ward-direct-vertices}.}
\label{fig:ward-fermion}
\end{figure}
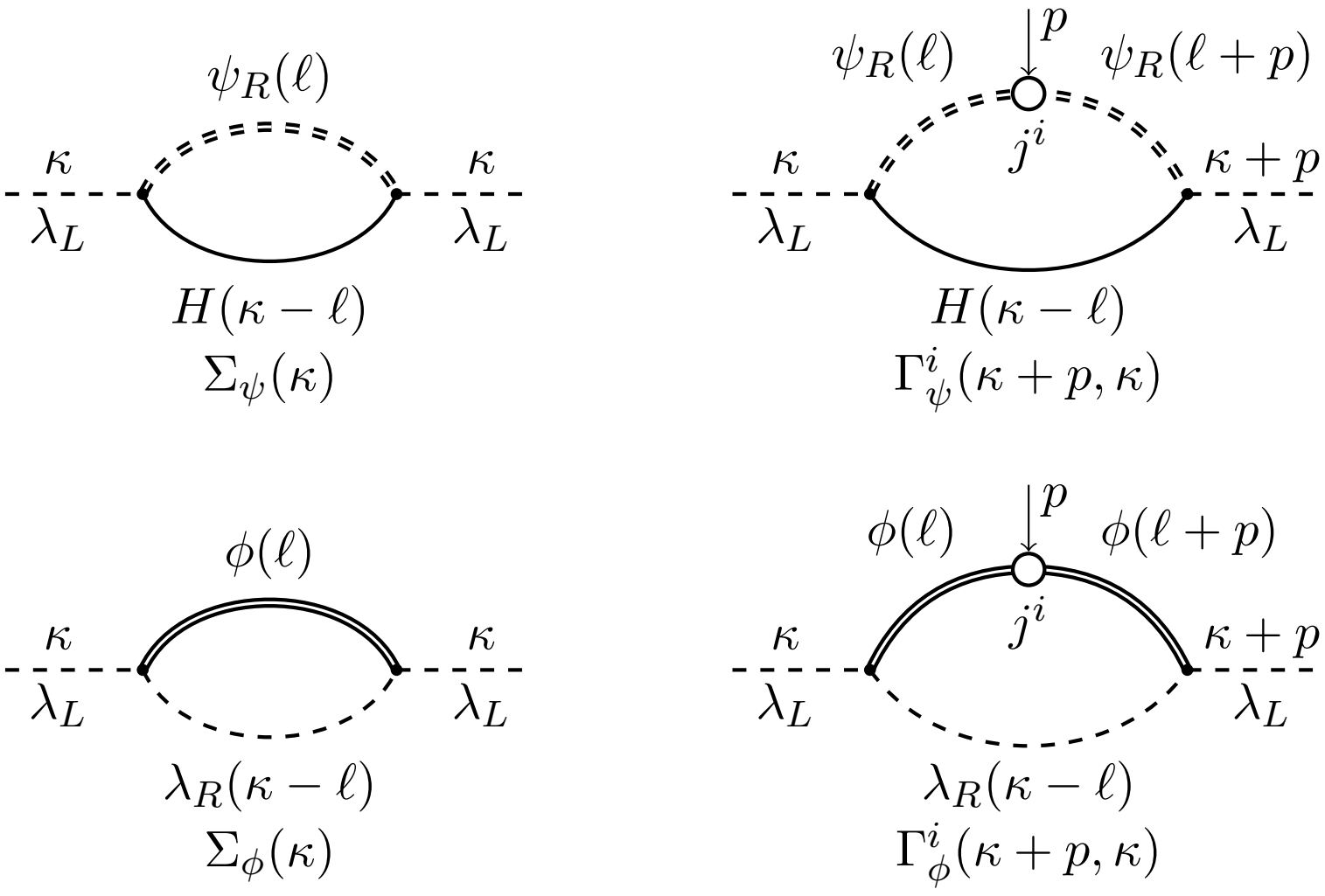

We evaluate both amplitudes at fixed physical Euclidean momenta,
with $\kappa^2,p^2,(\kappa+p)^2>0$, using the subtraction and ordered
limits of section~\ref{sec:scheme}. The two exchange channels are
$\psi_R$--$H$ and $\phi$--$\lambda_R$, shown in
Figure~\ref{fig:ward-fermion}. In the Feynman-like gauge,
\eqref{eq:main-gauge-zero-proposal} sets the gauge contribution to
zero.

The self-energy is the additive correction to $K_{\lambda_L,\rm eff}$. The
two bubbles~\eqref{eq:ward-direct-selfenergies} give
\begin{equation}
 \lim_{\wreg\to0^+}[\Sigma_\psi(\kappa)]_{\mathrm{MS}}
 =\frac{i\kappa_+}{\Nf},\qquad
 [\Sigma_\phi(\kappa)]_{\mathrm{MS}}
 =O(\wreg^2/\Nf).
 \label{eq:ward-direct-selfenergy-results}
\end{equation}
The finite gaugino term is the soft-$H$ term of
subsection~\ref{sec:single-psi}, \eqref{eq:ward-selfenergy-bubble}
and~\eqref{eq:ward-selfenergy-finite}. The $\phi$--$\lambda_R$ bubble, whose
$\lambda_R$ line carries a numerator, has no soft endpoint and vanishes
as $\omega\to0$.

We must now find whether the current vertex receives the same
correction. Contracting its fundamental triangle with $p_+$ uses
the current identity~\eqref{eq:current-identity}. The first two terms cancel matter propagators and give the
self-energy difference in~\eqref{eq:ward-residual}. In strictly two
dimensions this would finish the test. With the continued momenta,
the last term remains, and the continued induced propagator leaves
a second contribution proportional to $\widehat\ell^{\,2}$. These
terms must be integrated before their physical limit is taken.

The vertex integrals are given in~\eqref{eq:ward-direct-vertices}.
We subtract their poles and those of the self-energies using
\eqref{eq:ward-counterterms}, with no finite additions. Keeping the
regulator-dependent factors through this subtraction, the
order-$1/\Nf$ part of~\eqref{eq:ward-residual} gives, channel by
channel,
\begin{align}
 \bigl[p_+\Gamma_\psi^i
   -\tfrac12\bigl(\Sigma_\psi(\kappa+p)-\Sigma_\psi(\kappa)\bigr)\sigma^i\bigr]_{\mathrm{MS}}
 &=O(\wreg/\Nf),
 \label{eq:ward-direct-psi-finite}\\
 \bigl[p_+\Gamma_\phi^i
   -\tfrac12\bigl(\Sigma_\phi(\kappa+p)-\Sigma_\phi(\kappa)\bigr)\sigma^i\bigr]_{\mathrm{MS}}
 &=O(\wreg^2/\Nf).
 \label{eq:ward-direct-scalar-finite}
\end{align}
with the vertices at $(\kappa+p,\kappa)$ and the remnants evaluated or
bounded in~\eqref{eq:ward-bound-inverse-finite},
\eqref{eq:ward-bound-positive-triangles}
and~\eqref{eq:ward-bound-scalar-finite}. The Ward identity therefore
holds once the poles are subtracted and the regulators removed, though
not at finite regulators.\footnote{The chiral
anomaly is a background-source term. Its matter derivatives vanish
at zero background, so it does not contribute to these identities.}
At nonzero $p_+$, \eqref{eq:ward-direct-psi-finite} and the
self-energies~\eqref{eq:ward-direct-selfenergy-results} give
$\Gamma_\psi^i\to\tfrac i2\sigma^i/\Nf$, while $\Gamma_\phi^i$
vanishes, so
\begin{equation}
 \begin{aligned}
 K_{\lambda_L,\rm eff}(\kappa)&=i\kappa_+\left(1+\frac1\Nf\right)
                        +O(\Nf^{-2}),\\
 \Gamma_j^i(\kappa+p,\kappa)&=\frac i2\sigma^i\left(1+\frac1\Nf\right)
                        +O(\Nf^{-2}).
 \end{aligned}
 \label{eq:ward-test}
\end{equation}
The corrections are equal. Rescaling both external fields
by $(1+1/\Nf)^{1/2}$ gives
\begin{equation}
 \left(1+\frac1\Nf\right)^{-1}\Gamma_j^i
 =\frac i2\sigma^i+O(\Nf^{-2}).
 \label{eq:ward-canonical-charge}
\end{equation}
The charge remains $\sigma^i/2$, so $z_1=0$ in~\eqref{eq:mix-finite}.

\section{The nonabelian theory}
\label{sec:nonabelian}

We now restore the adjoint hypermultiplet and extend the calculation
to $U(N_c)$, with $N_c$ fixed in the large-$\Nf$ expansion.
The adjoint hypermultiplet enters the current~\eqref{eq:full-current}
through $\chi_L$. Its free loop has two
propagators and two source vertices, so it does not depend on the
signs of its kinetic and current terms. The sum over $b$ gives a factor two, and the
reality condition on $\chi_L$ in~\eqref{eq:adjoint-frame} halves it,
as for the gaugino in~\eqref{eq:gaugino-rule}. The free $\lambda_L$
and $\chi_L$ loops, Figure~\ref{fig:double-line}(a) and (b), therefore
give $N_c\Nf$ and $N_c^2$.

At order $\Nf^0$ the counting of section~\ref{sec:strict} again gives
the five interacting families of Figure~\ref{fig:families}. A
fundamental loop with one induced leg still vanishes, in a traceless
colour direction because $\tr T^A=0$ and in the central direction as
in the abelian theory (appendix~\ref{app:diagram-count}). Apart from
the free loop, every fundamental loop therefore has at least two
induced legs. Adjoint and ghost loops carry no factor $\Nf$~\cite{BRST},
so a graph in which such a loop has induced legs needs more induced
propagators than fundamental loops and is $O(\Nf^{-1})$, as in
Figure~\ref{fig:completeness}(e). Since the ghosts are $\suL$
singlets, the only adjoint or ghost loop at order $\Nf^0$ is the free
$\chi_L$ loop.

\begin{figure}[!htbp]
\centering
\setlength{\tabcolsep}{4pt}
\begin{tabular}{ccccc}
\begin{tabular}{@{}c@{}}
\begin{tikzpicture}[baseline=-0.5ex]
\useasboundingbox (-1.05,-1.4) rectangle (1.05,1.4);
\draw[idx=0.375] (0,0) circle[radius=0.75cm];
\draw[flv] (0,0) circle[radius=0.91cm];
\jins{90:0.75cm}
\jins{270:0.75cm}
\end{tikzpicture}\\[-2pt]
{\small (a) $N_c\Nf$}
\end{tabular}
&
\begin{tabular}{@{}c@{}}
\begin{tikzpicture}[baseline=-0.5ex]
\useasboundingbox (-1.05,-1.4) rectangle (1.05,1.4);
\draw[idx=0.375] (0,0) circle[radius=0.82cm];
\draw[idx=0.375] (0:0.64cm) arc[start angle=0,end angle=-360,radius=0.64cm];
\jins{90:0.73cm}
\jins{270:0.73cm}
\end{tikzpicture}\\[-2pt]
{\small (b) $N_c^2$}
\end{tabular}
&
\begin{tabular}{@{}c@{}}
\begin{tikzpicture}[baseline=-0.5ex]
\useasboundingbox (-1.05,-1.4) rectangle (1.05,1.4);
\pgfmathsetmacro{\aone}{acos(0.23/0.75)}
\pgfmathsetmacro{\atwo}{acos(0.37/0.75)}
\draw[idx] (\aone:0.75cm) arc[start angle=\aone,end angle={360-\aone},radius=0.75cm] -- cycle;
\draw[idx] ({-\atwo}:0.75cm) arc[start angle={-\atwo},end angle=\atwo,radius=0.75cm] -- cycle;
\draw[flv] (0,0) circle[radius=0.91cm];
\jins{90:0.75cm}
\jins{270:0.75cm}
\end{tikzpicture}\\[-2pt]
{\small (c) $N_c^2\,\Nf\,\Nf^{-1}$}
\end{tabular}
&
\begin{tabular}{@{}c@{}}
\begin{tikzpicture}[baseline=-0.5ex]
\useasboundingbox (-1.05,-1.4) rectangle (1.05,1.4);
\pgfmathsetmacro{\ao}{acos(0.32/0.45)}
\pgfmathsetmacro{\ai}{acos(0.18/0.45)}
\draw[idx] ($(0,0.72)+({-\ao}:0.45cm)$)
  arc[start angle={-\ao},end angle={180+\ao},radius=0.45cm]
  -- ($(0,-0.72)+({180-\ao}:0.45cm)$)
  arc[start angle={180-\ao},end angle={360+\ao},radius=0.45cm] -- cycle;
\draw[idx] ($(0,0.72)+({180+\ai}:0.45cm)$)
  arc[start angle={180+\ai},end angle={360-\ai},radius=0.45cm]
  -- ($(0,-0.72)+(\ai:0.45cm)$)
  arc[start angle=\ai,end angle={180-\ai},radius=0.45cm] -- cycle;
\draw[flv] (0,0.72) circle[radius=0.33cm];
\draw[flv] (0,-0.72) circle[radius=0.33cm];
\jins{0,1.17}
\jins{0,-1.17}
\end{tikzpicture}\\[-2pt]
{\small (d) $N_c^2\,\Nf^2\,\Nf^{-2}$}
\end{tabular}
&
\begin{tabular}{@{}c@{}}
\begin{tikzpicture}[baseline=-0.5ex]
\useasboundingbox (-1.15,-1.4) rectangle (1.15,1.4);
\draw[idx] (-1.1cm,-0.3cm) -- (-0.57cm,-0.3cm)
  arc[start angle=180,end angle=0,radius=0.57cm] -- (1.1cm,-0.3cm);
\draw[idx=0.75] (-0.43cm,-0.3cm) -- (0.43cm,-0.3cm)
  arc[start angle=0,end angle=180,radius=0.43cm] -- cycle;
\draw[flv] (-1.1cm,-0.42cm) -- (1.1cm,-0.42cm);
\jins{0,-0.3}
\end{tikzpicture}\\[-2pt]
{\small (e) $N_c\,\Nf^{-1}$}
\end{tabular}
\end{tabular}
\caption{Colour and flavour flow in 't~Hooft's double-line notation.
Solid lines are colour index lines and dotted lines flavour index
lines: a fundamental field carries one of each, and an adjoint field,
induced or matter, two colour lines. Each closed colour line gives
$N_c$, each closed flavour line $\Nf$ and each induced propagator
$\Nf^{-1}$. Circled crosses are the currents, which are colour and
flavour singlets. (a) and (b) are the free $\lambda_L$ and $\chi_L$ loops,
(c) is Figure~\ref{fig:families}(g) or (h), and (d) is
Figure~\ref{fig:families}(j). (e) is an induced exchange on an external
$\lambda_L$ line, as in the self-energy and current-vertex corrections.}
\label{fig:double-line}
\end{figure}

Figure~\ref{fig:double-line} shows the colour and flavour flow in
't~Hooft's double-line notation~\cite{tHooft:1973jz}, which is exact
for $U(N_c)$. With $X=X^AT^A$ for an
induced field $X$, the kernels~\eqref{eq:brst-input-kernels} come from
fundamental loops with $\tr(T^AT^B)=T_F\delta^{AB}$, including the
central generator. The completeness relation of $U(N_c)$ then makes
the propagator of $X^i{}_j$ and $X^k{}_l$ equal to
$\delta^i{}_l\delta^k{}_j$ times the abelian propagator. In
Figure~\ref{fig:families}(g) and (h) the
induced line splits the fundamental loop into two colour lines,
Figure~\ref{fig:double-line}(c). In (j) the two induced lines join the
two fundamental loops into an outer and an inner colour line,
Figure~\ref{fig:double-line}(d). In both, each closed flavour line
cancels one induced propagator, so each diagram is $N_c^2$ times its abelian value. The vanishing
families have the same two colour flows. Hence
\begin{equation}
 \bigl(k_A,k_\phi,k_{\psi_R},k_{\phi\phi},k_{\psi_R\psi_R}\bigr)
 =N_c^2(0,0,-2,0,+1),
 \label{eq:nonabelian-families}
\end{equation}
and, with the free loops,
\begin{equation}
 k=N_c\Nf+N_c^2-N_c^2+O(\Nf^{-1})
  =N_c\Nf+O(\Nf^{-1}),
 \label{eq:nonabelian-level}
\end{equation}
as anomaly matching predicts. The trace part of the adjoint
hypermultiplet is free, since its couplings to the vector multiplet
are commutators. Removing it gives $k=N_c\Nf-1+O(\Nf^{-1})$, which
is~\eqref{eq:final} at $N_c=1$.

In the two-fermion Ward identity of section~\ref{sec:ward-identities},
the induced exchange in each graph of Figure~\ref{fig:ward-fermion}
closes one colour line between its ends, Figure~\ref{fig:double-line}(e),
so the self-energy and current-vertex corrections in~\eqref{eq:ward-test}
both become $1+N_c/\Nf$ and the charge remains $\sigma^i/2$. A correction of
order $1/\Nf$ to the $\chi_L$ term in~\eqref{eq:full-current}
would change the level only at $O(\Nf^{-1})$, since the free $\chi_L$
loop has no factor $\Nf$.

\section{Discussion}
\label{sec:discussion}

We have calculated the level of the left-moving $\suL$ R-current in
Witten's induced description of the Higgs-branch
$\mathrm{CFT}_2$~\cite{Witten:1997yu}, using the BRST quantisation and
DDR of~\cite{BRST}. For $U(N_c)$ at any fixed $N_c$ we find
$k=N_c\Nf$ up to corrections of order $1/\Nf$, in agreement with
't~Hooft anomaly matching. If the infrared theory has an unbroken small
$\mathcal N=4$ superconformal algebra with $\suL$ as its R-symmetry,
its central charge is then $c=6k=6N_c\Nf$, the expected value for the
Higgs-branch CFT. The two-fermion Ward identity fixes the
current normalisation independently. The right-moving $\suR$ current
follows in the same way, with $\lambda_R$ and $\psi_L$ in the roles of
$\lambda_L$ and $\psi_R$.

The level is a natural first observable for the induced theory. It is
the coefficient of the two-point function of a gauge-invariant local
operator at separated points, and anomaly matching fixes it exactly, so
it is a non-trivial test of the induced description with no free
parameters. The free loops give $N_c\Nf+N_c^2$, and the remaining
$-N_c^2$ must come from diagrams whose induced propagators all vanish
as $d\to2$. Recovering it checks the main ingredients of the
perturbative framework at once: the BRST gauge fixing of the nonlocal
induced action, whose gauge parameter drops out, the ordering of the
fundamental and induced regulators, the chiral numerator prescription
for evanescent terms, and the identification of the regulated current
through its Ward identity.

The $\psi_R$ families give $-N_c^2$, the contribution of the
right-moving gaugino to the anomaly~\eqref{eq:intro-anomaly-count}. At
a generic point of the Higgs branch this gaugino pairs with the
fundamental fermions $\lambda_L$ and becomes massive. Our BRST and DDR
perturbation theory expands instead about vanishing fields, where there
is no such pairing, and there the same $-N_c^2$ comes from the
nonlocal $\psi_R$ lines, through an infrared effect anticipated
in~\cite{BRST}. Anomalies are tied to the infrared: in four dimensions
they appear as massless poles in the channel of the current, which is
why they must be
matched~\cite{Dolgov:1971ri,Frishman:1980dq,Coleman:1982yg}. In two
dimensions such a pole, $p_-/p_+$, is present in every contribution to
the level, and the induced theory adds an internal infrared region.
Although the induced gaugino propagator vanishes as $d\to2$, the
gaugino's share of the anomaly survives, carried by the soft region of
the dimension-zero scalar $H$. It would be interesting to know how
general this mechanism is, and whether it is the only way in which
induced lines survive the limit $d\to2$ in the BRST
theory.\footnote{I thank K.~Zarembo for questions and discussions on
this point.}

Related effects are known in large-$N$ vector models, where the
current two-point coefficient $C_J$, the higher-dimensional
counterpart of the level, has been computed at next-to-leading
order~\cite{Petkou:1995vu,Diab:2016spb}. In the $O(N)$ model the
auxiliary propagator also vanishes as $d\to2$, yet the $O(1/N)$
correction to $C_J$ tends to a nonzero limit. In the Gross--Neveu
model, whose loops contain only fermions, the correction
vanishes~\cite{Diab:2016spb}, as do our $\phi$ and $A$ families. In
conformal QED, the order-$1/\Nf$ correction to the stress-tensor
coefficient $C_T$, continued to $d=2$, removes one unit from the
central charge of the free fermions~\cite{Giombi:2016hkj}.

The result is consistent with the conformal interpretation of the
induced theory, the $\mathrm{iCFT}_2$. To order $\Nf^0$ the current
two-point function is chiral, as required of the holomorphic current
of an affine $\suL$ algebra. This is not automatic. Because $H$ is an
$\suL$ singlet of engineering dimension zero, symmetry and dimensional
analysis allow the bilinear to mix with dressed operators such as
$:\!H^\dagger H\mathcal J^i\!:$, the $\delta\mathcal J^i$
of~\eqref{eq:mix-finite}. They enter with a coefficient $1/\Nf$, but
their two-point function has two closed flavour lines, so they would
contribute at order $\Nf^0$. They are not holomorphic. With
$z=x_1+ix_2$, the free $H$ propagator is logarithmic,
\begin{equation}
 \langle H(z,\bar z)H^\dagger(0)\rangle_0
 \;\propto\;-\log(\mu_{\rm IR}^2|z|^2),
 \label{eq:current-scalar-log}
\end{equation}
so that
\begin{equation}
 \big\langle :\!H^\dagger H\mathcal J^i\!:(z,\bar z)\,
              :\!H^\dagger H\mathcal J^j\!:(0)\big\rangle_0
 \;\propto\;
 \frac{\delta^{ij}}{z^2}
       \big[\log(\mu_{\rm IR}^2|z|^2)\big]^2 .
 \label{eq:current-dressing-log}
\end{equation}
We have also checked, in a calculation not reproduced here, that the
first induced corrections to these two-point functions do not cancel
the logarithms, for both ways of contracting the flavour indices of $H$
and $\lambda_L$. The chirality of the
current two-point function therefore excludes such dressings at this
order, and the Ward identity with two fermion and two $H$ legs, which is
sensitive to them, confirms that $H$ is neutral. More generally, a
dimension-zero scalar is not a well-defined local field in two
dimensions~\cite{Coleman:1973ci}: the same logarithms appear in any
operator with polynomial factors of $H$ or of the adjoint scalar $T$
without derivatives. Engineering dimensions alone therefore do not
identify the conformal operators of the $\mathrm{iCFT}_2$. Establishing
the superconformal Ward identities within the DDR prescription,
starting with the stress tensor, is a natural next step.

The Schwinger--Dyson form~\eqref{eq:level-skeleton} makes the result
transparent. The whole correction is one number, the self-energy
$N_c/\Nf$ that gaugino exchange with a soft $H$ gives $\lambda_L$. The Ward
identity makes the vertex correction equal to it, so that the
fundamental loop gives $N_c\Nf(1+N_c/\Nf)^{-1}$ and, with the free
$\chi_L$ loop, $k=N_c\Nf(1+N_c/\Nf)^{-1}+N_c^2$ at this order. This
form holds only at this order, since $N_c\Nf(1+N_c/\Nf)^{-1}$ has
nonzero terms of order $1/\Nf$. If the bilinear
remains the physical current at higher orders, anomaly matching
requires the terms of order $1/\Nf$ and beyond in its two-point
function to cancel. Checking this at the next order would be a further
useful test of the framework.

Beyond protected quantities, the induced theory offers a perturbative
route to unprotected data of the Higgs-branch CFT, such as the scaling
dimensions of composite operators. Relating these for $\Nf>1$, through
the decompactification limit of~\cite{AharonyUrbach}, to the spectrum of
string theory on $\mathrm{AdS}_3\times S^3\times T^4$ is an exciting
direction for future work. Dimensions of low-lying operators there are
known at all couplings from the Quantum Spectral
Curve~\cite{Cavaglia:2021eqr,Ekhammar:2021pys,Ekhammar:2024kzp,Ekhammar:2026ykk},
and at strong coupling from the worldsheet and string field
theory~\cite{Cho:2018nzg,Alday:2026sft,ChesterZhong:2024,ChoGomide:2026}
(see also~\cite{ChoGomide:2025} for $\mathrm{AdS}_5\times S^5$).

\section*{Acknowledgments}

{\sloppy
I would like to thank A.~Cavaglià, S.~Ekhammar, N.~Gromov,
O.~Ohlsson~Sax, C.~Thull and A.~Torrielli for related
collaborations and many valuable discussions, and O.~Aharony, S.~Chester, G.~Mandal and A.~Sen for discussions. I am grateful to A.~Tseytlin and K.~Zarembo
for a careful reading of the manuscript and discussions. I acknowledge support from an STFC
Consolidated Grant ‘Theoretical Particle Physics at City, University of
London' ST/T000716/1. This research was supported in part by the
International Centre for Theoretical Sciences (ICTS) for participating
in the program -- Worldsheet String Theory and String Field Theory 2026
(code: ICTS/WSTSFT2026/11). I thank its organisers and participants for
many enjoyable discussions. I am grateful to Anthropic and OpenAI for access
to their models through the Claude Team plan for scientists and the
ChatGPT for Academic Researchers programme. These have been used to
test ideas, perform and check computations and help with the editing
of the manuscript. I take full responsibility for the content
of this paper.\par}
\appendix

\section{Component conventions and normalisation}
\label{app:conv}

We use the Euclidean conventions of~\cite{BRST} throughout. This appendix collects the barred-field
constraints, induced kernels, scalar current vertices and the free-loop contribution
needed in the main calculation.

Four commuting $\mathrm{SU}(2)$ algebras organise the fields.
On the Higgs branch, $\suL$ and $\suR$ become the left- and
right-moving R-symmetries in
$psu(1,1|2)_L\times psu(1,1|2)_R$.
The six-dimensional R-symmetry $\suB$ acts on the supercharges.
$\suC$ acts on the adjoint hypermultiplet and not on the
supercharges. Their doublet indices are, respectively,
$\dot\alpha,\alpha,\dot a,a$.
The current labels $i,j=1,2,3$ are adjoint labels of $\suL$.
The generators $\sigma^i/2$ act on the dotted doublet index.

The loop-induced vector multiplet contains the gauge field $A_\mu$,
a singlet of all four algebras, four real scalars
$\phi^{\alpha\dot\alpha}$, left-moving fermions
$\psi_L^{\alpha\dot a}$, right-moving fermions
$\psi_R^{\dot\alpha\dot a}$ and the auxiliary $\suB$ triplet.
Each of the $\Nf$ fundamental hypermultiplets contains the complex
scalars $H^{\dot a}$ and unconstrained complex fermions
$\lambda_L^{\dot\alpha}$ and $\lambda_R^\alpha$.
Thus the $\suL$-charged fermions, $\lambda_L$ and $\psi_R$,
have opposite chirality. The scalar $\phi$ also carries $\suL$
charge, but contributes no chiral fermion anomaly.
Each vector chirality has four real Grassmann components before
continuation. The barred gauginos are fixed by the constraints~\eqref{eq:smw}
and add no independent components. This is why their
Gaussian integral gives a Pfaffian, whose logarithm is half that of the
full-component determinant. The mixed couplings are given
in~\eqref{eq:action}.

\subsection{Euclidean inputs and independent components}
\label{app:kernels}
\label{app:kernel-normalisation}

The microscopic action used in the abelian calculation is the $U(1)$
hypermultiplet action of~\cite{BRST}, with the flavour sum restored.
In this calculation we omit the neutral
adjoint hypermultiplet and the vector kinetic action in the infrared,
set the matter auxiliaries $F_f^{\dot a}$ to zero by their equations,
and include no Fayet--Iliopoulos term. The weight is $e^{-S_{\rm E}}$.
The spinor continuation and Euclidean barred-field constraints are
(A.10) and (D.22) of~\cite{BRST}, respectively. For the vector fermions,
the latter read
\begin{equation}
\bar\psi_{R\,\dot\alpha\dot a}
=-i\,\epsilon_{\dot\alpha\dot\beta}\epsilon_{\dot a\dot b}
       \psi_R^{\dot\beta\dot b},\qquad
\bar\psi_{L\,\alpha\dot a}
=+i\,\epsilon_{\alpha\beta}\epsilon_{\dot a\dot b}
       \psi_L^{\beta\dot b}.
\label{eq:smw}
\end{equation}
We use the ordered contractions $\epsilon_{12}=\epsilon^{12}=1$.
The bars are continued Grassmann variables, not ordinary Euclidean
complex conjugates. A fermion dagger in a diagram has the same
meaning. A dagger on $H$ retains its usual meaning.

The auxiliary contour is rotated to $D_{\rm M}=iD_{\rm E}$,
with real $D_{\rm E}$, so that its Euclidean Gaussian integral
converges. The mixed and auxiliary couplings are
\begin{equation}
\begin{aligned}
\mathcal L_{\rm mixed,D}
={}&-\sqrt2\fh^\dagger\bar\psi_R\flamL
+\sqrt2\bar\lambda_L\fpsiR\fh
+\sqrt2\fh^\dagger\bar\psi_L\flamR
-\sqrt2\bar\lambda_R\fpsiL\fh\\
&-\frac{i}{2}\fh^\dagger\fD\fh,
\qquad D_{\rm M}=iD_{\rm E}.
\end{aligned}
\label{eq:action}
\end{equation}
These couplings follow from the fundamental action (A.2) and spinor
continuation (A.10) of~\cite{BRST}, with the index order in
\eqref{eq:LH-ordered-epsilon}. No current source insertion acts on the
$\psi_L$ sector.

For the adjoint fermions we take the unbarred fields in (A.11)
of~\cite{BRST} to be unchanged, $\chi_{{\rm M},L/R}=\chi_{L/R}$,
and use its barred-field continuation
$\chi_{\rm M}^{\dagger}=-i\bar\chi$. Together with the Lorentzian
reality conditions (A.4) and derivative continuation (A.9) of~\cite{BRST},
this gives
\begin{equation}
\begin{aligned}
\bar\chi_{L\,\dot\alpha a}
 &=-i\epsilon_{\dot\alpha\dot\beta}\epsilon_{ab}\chi_L^{\dot\beta b},
&\bar\chi_{R\,\alpha a}
 &=+i\epsilon_{\alpha\beta}\epsilon_{ab}\chi_R^{\beta b},\\
\mathcal L_{{\rm E},\chi,\rm kin}
 &=\tr\bigl(-\bar\chi_L\nabla_+\chi_L
                  +\bar\chi_R\nabla_-\chi_R\bigr).
\end{aligned}
\label{eq:adjoint-frame}
\end{equation}
The right-moving mixed terms in (A.3) of~\cite{BRST} then become
\begin{equation}
\mathcal L_{{\rm E},T\chi\psi_R}
=i\tr\bigl(\bar\psi_{R\,\dot\alpha\dot a}
 [T_a{}^{\dot a},\chi_L^{\dot\alpha a}]
 -\bar\chi_{L\,\dot\alpha a}
 [T^a{}_{\dot a},\psi_R^{\dot\alpha\dot a}]\bigr).
\label{eq:adjoint-mixed}
\end{equation}
These terms fix the adjoint mixed coupling with the same gaugino
basis and phases as in the fundamental coupling.

We use the BRST null frame $q_\pm=q_1\pm iq_2$ and
fundamental propagators\footnote{Our $G_{\lambda_L}$ and
$G_{\lambda_R}$ are denoted $S_{\lambda_L}$ and $S_{\lambda_R}$
in~\cite{BRST}. The notation $G_H$, the quadratic kernels $K$ and
all component normalisations are unchanged.}
\begin{equation}
\begin{aligned}
G_{\lambda_L}(q)&\equiv\langle\flamL\bar\lambda_L\rangle(q)
=\frac{-i q_-}{q^2},\\
G_{\lambda_R}(q)&\equiv\langle\flamR\bar\lambda_R\rangle(q)
=\frac{-i q_+}{q^2},\\
G_H(q)&\equiv\langle\fh\fh^\dagger\rangle(q)=\frac{2}{q^2}.
\end{aligned}
\label{eq:props}
\end{equation}
A continued momentum has $q^2=q_+q_-+\widehat q^{\,2}$, with the
evanescent term of~\eqref{eq:evan}.

Writing
$B_{d,d}(q)=b_\wreg(q^2)^{\wreg-1}$, the quadratic
induced kernels of~\cite{BRST} are
\begin{equation}
\begin{aligned}
K_A^{\mu\nu}&=2\Nf(q^2\delta^{\mu\nu}-q^\mu q^\nu)B_{d,d},&
K_\phi&=2\Nf q^2B_{d,d},\\
G_\phi&=K_\phi^{-1},\\
K_{\psi_R}&=2i\Nf q_-B_{d,d},&
(2K_{\psi_R})^{-1}&=-\frac{i}{4\Nf q_-B_{d,d}}.
\end{aligned}
\label{eq:brst-input-kernels}
\end{equation}
Index identities are suppressed and $L\leftrightarrow R$ interchanges
$+\leftrightarrow-$. The kernels and independent-component inverse are
(4.9)--(4.10) and (D.24) of~\cite{BRST}, respectively, at $T_F=1$.
The last expression in
\eqref{eq:brst-input-kernels} is the algebraic inverse on independent
components. It agrees with the continued propagator
$G_{\psi_R}/2$ on the physical plane. Away from that plane their
relation contains the evanescent term in~\eqref{eq:GK}.

The induced scalar propagator following
from~\eqref{eq:brst-input-kernels} and~\eqref{eq:bomega} is
\begin{equation}
\langle\phi^I(\ell)\phi^J(-\ell)\rangle_0
 =\delta^{IJ}G_\phi(\ell)
=\frac{\delta^{IJ}}{2N_fb_\omega(\ell^2)^\omega}.
\label{eq:phi-lines}
\end{equation}
With the chiral numerator rule, the $\lambda_L$--$\lambda_R$ loop that
defines $K_\phi$ gives this kernel times $(1+\omega)/(1+2\omega)$ at
physical momentum, as~\eqref{eq:ward-direct-scalar-bubble} shows. The
difference vanishes as $\omega\to0$ and does not affect the level,
since the $\phi$ families are $O(\omega^2)$. At orders where $\phi$
lines contribute, the kernel and the propagator are to be defined with
the same numerator rule. The sign of $K_{\psi_R}$
follows~\cite{BRST}. Only the products $G_{\psi_R}K_{\psi,n}$ of the
induced propagator and the current kernels enter the
graphs~\eqref{eq:ledger}, so a common contraction sign cancels.
The $q_\pm$ in the $\lambda$ propagators~\eqref{eq:props} are the
chiral components of the spacetime Dirac numerator. They multiply the identity on the
internal doublet. The matrices in~\eqref{eq:phi-yukawa} occur at the
Yukawa vertices. All squared momenta in~\eqref{eq:props}
and~\eqref{eq:phi-lines} are full
continued norms, while their $\pm$ components lie in the physical plane.

By~\eqref{eq:smw}, the barred gaugino is fixed by the unbarred one,
so the full-component quadratic term depends only on the independent
components $\Psi=(\psi_R^{\dot\alpha\dot a})$:
\begin{equation}
\bar\psi_{R\,\dot\alpha\dot a}K_\psi\psi_R^{\dot\alpha\dot a}
=-i\,\Psi^T(\epsilon\otimes\epsilon)K_\psi\Psi
=\tfrac12\Psi^TK_\Psi\Psi,\qquad
K_\Psi=-2i(\epsilon\otimes\epsilon)K_\psi .
\label{eq:gaugino-independent}
\end{equation}
The operator $(\epsilon\otimes\epsilon)K_\psi$ is antisymmetric, since
$\epsilon\otimes\epsilon$ is symmetric and $K_\psi$ is odd in the
momentum, so writing the quadratic term as $\frac12\Psi^TK_\Psi\Psi$
doubles it. Reducing the constrained sum to independent components
therefore doubles the kernel. Up to the constant matrix
$\epsilon\otimes\epsilon$, its algebraic inverse is $(2K_\psi)^{-1}$,
and the continued independent line is $G_\psi/2$. Its source vertices
carry the same factor two. The Gaussian integral over $\Psi$ is a
Pfaffian,
\begin{equation}
S_\psi=\frac12\Psi^TK_\Psi\Psi,\qquad
\int D\Psi\,e^{-S_\psi}=\operatorname{Pf}K_\Psi,
\qquad (\operatorname{Pf}K_\Psi)^2=\det K_\Psi.
\label{eq:measures}
\end{equation}
In full-component notation the matter-fermion and gaugino parts of $W=\log Z$ are
\begin{equation}
W_\lambda=\Nf\operatorname{Tr}\log K_\lambda,\qquad
W_\psi=\frac12\operatorname{Tr}_{\rm full}\log K_\psi+\text{const}.
\label{eq:ledger}
\end{equation}
The second follows from~\eqref{eq:measures}, since
$\log\operatorname{Pf}K_\Psi=\frac12\log\det K_\Psi$ and
$\det K_\Psi=\det(-2i\,\epsilon\otimes\epsilon)\det K_\psi$, whose first
factor does not depend on the source.
The constant contains fixed measure and phase factors in a
perturbative neighbourhood of $B=0$.
Complex scalars have determinant exponent $-1$ and real
bosons $-1/2$.

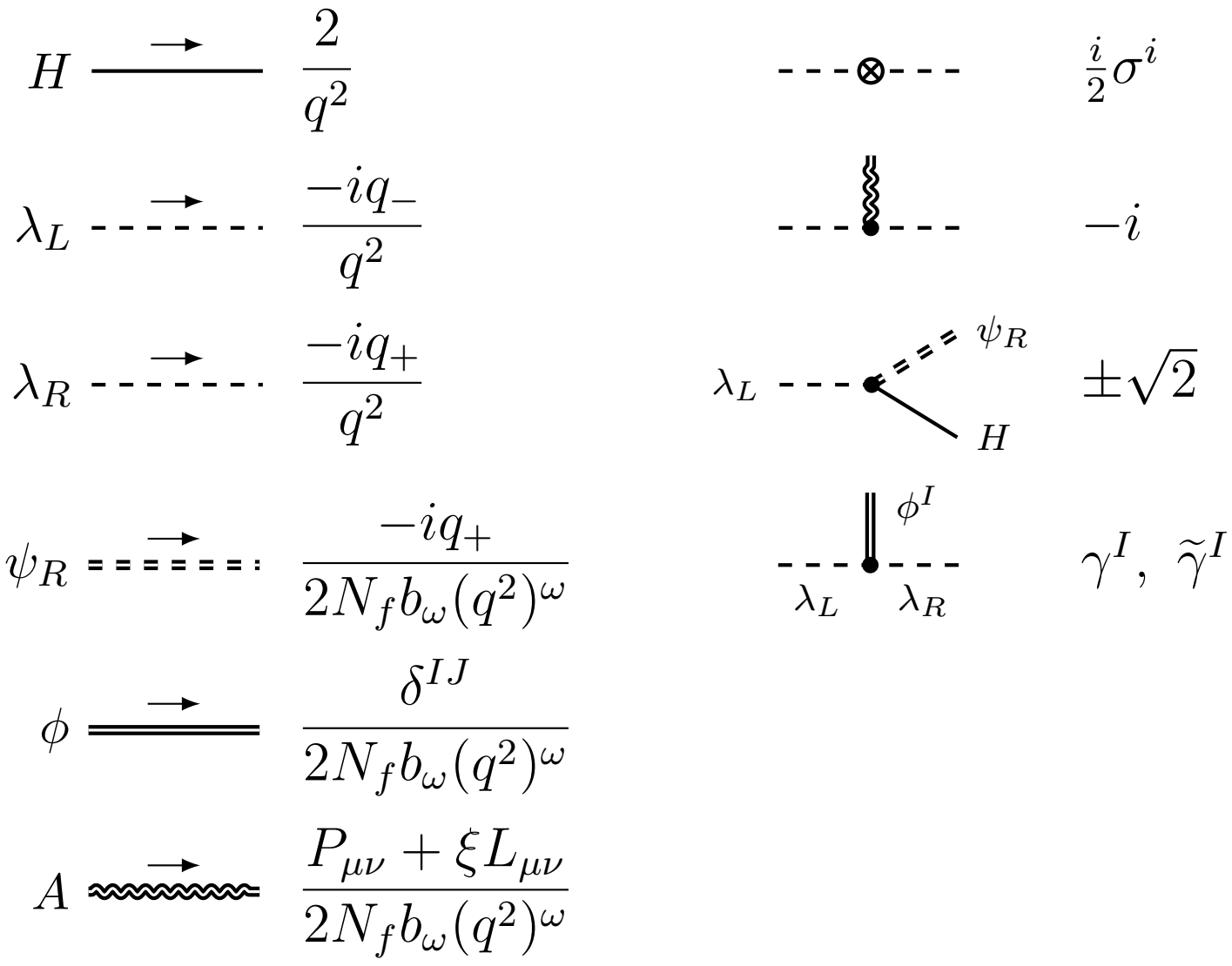
\begin{figure}[!htbp]
\centering
\begingroup
\newcommand{\rline}[2]{%
\begin{tikzpicture}[baseline=-0.5ex]
\draw[#1] (0,0) -- (1.3,0);
\draw[-latex] (0.45,0.2) -- (0.85,0.2);
\node[left] at (0,0) {\small #2};
\end{tikzpicture}}
\renewcommand{\arraystretch}{2.3}
\begin{tabular}{@{}r@{\hspace{0.6em}}l@{\hspace{2.2em}}c@{\hspace{0.6em}}l@{}}
\rline{hyp scalar}{$H$} & $\dfrac{2}{q^2}$ &
\begin{tikzpicture}[baseline=-0.5ex]
\draw[hyp fermion] (0,0) -- (1.4,0);
\jins{0.7,0}
\end{tikzpicture} & $\tfrac i2\sigma^i$ \\
\rline{hyp fermion}{$\lambda_L$} & $\dfrac{-iq_-}{q^2}$ &
\begin{tikzpicture}[baseline=-0.5ex]
\draw[hyp fermion] (0,0) -- (1.4,0);
\draw[gluon] (0.7,0) -- (0.7,0.55);
\fill (0.7,0) circle[radius=0.0625cm];
\end{tikzpicture} & $-i$ \\
\rline{hyp fermion}{$\lambda_R$} & $\dfrac{-iq_+}{q^2}$ &
\begin{tikzpicture}[baseline=-0.5ex]
\coordinate (v) at (0.7,0);
\draw[hyp fermion] (0,0) -- (v);
\draw[fermion] (v) -- (1.35,0.4);
\draw[hyp scalar] (v) -- (1.35,-0.4);
\fill (v) circle[radius=0.0625cm];
\node[left] at (0,0) {\scriptsize $\lambda_L$};
\node[right] at (1.35,0.4) {\scriptsize $\psi_R$};
\node[right] at (1.35,-0.4) {\scriptsize $H$};
\end{tikzpicture} & $\pm\sqrt2$ \\
\rline{fermion}{$\psi_R$} & $\dfrac{-iq_+}{2\Nf b_\omega(q^2)^\omega}$ &
\begin{tikzpicture}[baseline=-0.5ex]
\draw[hyp fermion] (0,0) -- (1.4,0);
\draw[scalar] (0.7,0) -- (0.7,0.55);
\fill (0.7,0) circle[radius=0.0625cm];
\node[below] at (0.3,0) {\scriptsize $\lambda_L$};
\node[below] at (1.1,0) {\scriptsize $\lambda_R$};
\node[right] at (0.75,0.45) {\scriptsize $\phi^I$};
\end{tikzpicture} & $\gamma^I,\ \widetilde\gamma^I$ \\
\rline{scalar}{$\phi$} & $\dfrac{\delta^{IJ}}{2\Nf b_\omega(q^2)^\omega}$ & & \\
\rline{gluon}{$A$} & $\dfrac{P_{\mu\nu}+\xi L_{\mu\nu}}{2\Nf b_\omega(q^2)^\omega}$ & & \\
\end{tabular}
\endgroup
\caption{Feynman rules used in sections~\ref{sec:strict}
to~\ref{sec:nonabelian}. Left: propagators, with momentum $q$ along the
line, $L_{\mu\nu}=q_\mu q_\nu/q^2$ and $P_{\mu\nu}=\delta_{\mu\nu}-L_{\mu\nu}$;
$\xi$ is the gauge parameter of~\eqref{eq:brst-input-gauge}. Right:
vertices, given by their coefficients in~\eqref{eq:LH-euclidean}
and~\eqref{eq:source-coupling}: the current, $A_+$, the two gaugino
and the $\phi$ Yukawa couplings. Currents couple to
induced lines only through fundamental loops,
as in~\eqref{eq:psi-source-kernels}. Each fundamental loop carries a
flavour sum $\Nf$, and a closed gaugino loop is a trace over all its
components with a factor $\frac12$~\eqref{eq:gaugino-rule}.}
\label{fig:rules}
\end{figure}

This gives the gaugino rule used throughout the paper:
\begin{equation}
\begin{gathered}
\text{closed gaugino loop: full-component trace with a factor }\tfrac12.\\
\text{open line with external $\suB$ components: }G_\psi/2.\\
\text{spectator sum over the two $\suB$ components: factor }2.
\end{gathered}
\label{eq:gaugino-rule}
\end{equation}
The full-trace and independent-component reductions are two ways of
performing the same calculation and must not be combined. The
closed-loop factor is the one in~\eqref{eq:ledger}. Source-independent
normalisations remain in the measure. This statement is local to the
perturbative source expansion. Figure~\ref{fig:rules} collects the
propagators, vertices and loop factors used in the main text.

\subsection{Scalar fields and current vertices}
\label{app:ward-yukawa}

We use $\epsilon_{12}=\epsilon^{12}=1$ and retain the ordered
contractions
\begin{equation}
\lambda_{L\dot\alpha}
 =\lambda_L^{\dot\beta}\epsilon_{\dot\beta\dot\alpha},\qquad
H_{\dot a}=H^{\dot b}\epsilon_{\dot b\dot a},\qquad
\bar\psi_R^{\dot\alpha\dot a}
 =\epsilon^{\dot\alpha\dot\beta}\epsilon^{\dot a\dot b}
   \bar\psi_{R\dot\beta\dot b}.
\label{eq:LH-ordered-epsilon}
\end{equation}
Doublet indices are lowered on the right and raised on the left,
with $\epsilon=\left(\begin{smallmatrix}0&1\\-1&0\end{smallmatrix}\right)$.
In the index order of~\cite{BRST}, the scalar bispinor has undotted
rows and dotted columns. Its four real components are
\begin{equation}
\phi^{\alpha\dot\alpha}
=\left(-i\phi^1\sigma_1+i\phi^2\sigma_2
       +\phi^3\mathbf1_2+i\phi^4\sigma_3\right)^{\alpha\dot\alpha}.
\label{eq:common-frame-scalar}
\end{equation}
This is the real scalar basis of (A.13)--(A.14) in~\cite{BRST}.
For the Yukawa interaction~\eqref{eq:phi-yukawa}, the lowering
convention~\eqref{eq:LH-ordered-epsilon} gives
\begin{equation}
\phi^I(\gamma^I)^{\dot\alpha}{}_{\beta}
 =-i\phi^{\alpha\dot\alpha}\epsilon_{\alpha\beta},\qquad
\phi^I(\widetilde\gamma^I)^{\alpha}{}_{\dot\beta}
 =-i\phi^{\alpha\dot\alpha}\epsilon_{\dot\alpha\dot\beta}.
\label{eq:phi-gamma-epsilon}
\end{equation}
Thus $\gamma^I$ maps the undotted $\lambda_R$ doublet to the dotted
$\lambda_L$ doublet, while $\widetilde\gamma^I$ maps in the reverse
direction. In the physical field order $I=1,2,3,4$,
\begin{equation}
\begin{aligned}
(\gamma^1,\gamma^2,\gamma^3,\gamma^4)
 &=(\sigma_3,-i\mathbf1_2,\sigma_2,\sigma_1),\\
(\widetilde\gamma^1,\widetilde\gamma^2,
 \widetilde\gamma^3,\widetilde\gamma^4)
 &=(\sigma_3,+i\mathbf1_2,\sigma_2,\sigma_1).
\end{aligned}
\label{eq:phi-gamma-pauli}
\end{equation}
Their product satisfies
\begin{equation}
\sum_{I=1}^4(\gamma^I)^{\dot\alpha}{}_{\beta}
 (\widetilde\gamma^I)^\beta{}_{\dot\gamma}
=4\delta^{\dot\alpha}{}_{\dot\gamma}.
\label{eq:phi-gamma-sum}
\end{equation}

With columns $(\lambda_L,\lambda_R)^T$ and barred rows
$(\bar\lambda_L,\bar\lambda_R)$, the matter kernel is
\begin{equation}
K_\lambda=
\begin{pmatrix}
ip_+\mathbf1_2&\phi^I\gamma^I\\
\phi^I\widetilde\gamma^I&ip_-\mathbf1_2
\end{pmatrix}.
\label{eq:common-frame-kernel}
\end{equation}
The bosonic terms are
$\tfrac12(\nabla_\mu H)^\dagger\nabla_\mu H
+\tfrac12\phi^I\phi^I H^\dagger H-iH^\dagger D_{\rm E}H/2$,
where $\nabla_\mu=\partial_\mu-iA_\mu$. No reality condition on the
continued fermions is added by this matrix representation.

The scalar contractions can be written directly in terms of the
two Yukawa maps:
\begin{equation}
\begin{aligned}
\operatorname{tr}_2(\gamma^I\widetilde\gamma^J)&=2\delta^{IJ},\\
\frac14\operatorname{tr}_2(\widetilde\gamma^I\sigma^i\gamma^J)
 &=-\frac18\operatorname{tr}_2\!\left[
 \sigma^i(\gamma^I\widetilde\gamma^J-\gamma^J\widetilde\gamma^I)\right].
\end{aligned}
\label{eq:ward-yukawa-matrices}
\end{equation}
The second line is the generator coefficient on the real scalar
indices. It is antisymmetric under $I\leftrightarrow J$.
For the scalar exchange in the two-fermion Ward identity and the
one-current scalar kernel, the needed contractions are
\begin{equation}
\begin{aligned}
\frac14\sum_{I,J}\gamma^I
 \operatorname{tr}_2(\widetilde\gamma^I\sigma^i\gamma^J)
 \widetilde\gamma^J&=2\sigma^i,\\
K_{\phi,1}^{i;IJ}(\ell+p,\ell)
 &=-\frac{\Nf}2T_\wreg(\ell,p)\,
 \operatorname{tr}_2\!\left[
 \sigma^i(\gamma^I\widetilde\gamma^J-\gamma^J\widetilde\gamma^I)\right].
\end{aligned}
\label{eq:ward-yukawa-contractions}
\end{equation}
In the last line the first scalar index is outgoing and the second
incoming, and $T_\wreg$ is the triangle~\eqref{eq:phiphi-graph}.
For the current two-point function, first keep both scalar indices
incoming. Including both orders of the scalar legs in the fundamental
loop gives
\begin{equation}
K_{\phi,1;\mathrm{in,in}}^{i;IJ}
=\frac{\Nf}2T_\omega\,
\operatorname{tr}_2\!\left[
\sigma^i(\gamma^I\widetilde\gamma^J-\gamma^J\widetilde\gamma^I)\right].
\label{eq:scalar-incoming-kernel}
\end{equation}
The outgoing/incoming kernel is the transpose in the scalar indices.
The antisymmetry of the trace accounts for the minus sign
in~\eqref{eq:ward-yukawa-contractions}. The momentum routings obey
\begin{equation}
T_\omega(-\ell-p,p)=-T_\omega(\ell,p),\qquad
T_\omega(\ell+p,-p)=T_\omega(\ell,p).
\label{eq:scalar-triangle-routings}
\end{equation}
The second source routing also reverses the scalar indices.
No constrained-fermion or Pfaffian factor belongs to these scalar
contractions.

The single-exchange contribution~\eqref{eq:main-scalar-single-proposal}
includes both current orderings and both orders of the scalar legs
in the fundamental loop, with the real-boson determinant exponent
$-1/2$. The two-triangle term instead comes from
$+\tfrac12\operatorname{Tr}(G_\phi K_{\phi,1}^iG_\phi K_{\phi,1}^j)$.
Its scalar contraction is
\begin{equation}
\frac14\sum_{I,J}
\operatorname{tr}_2\!\left[
\sigma^i(\gamma^I\widetilde\gamma^J-\gamma^J\widetilde\gamma^I)\right]
\operatorname{tr}_2\!\left[
\sigma^j(\gamma^J\widetilde\gamma^I-\gamma^I\widetilde\gamma^J)\right]
=16\delta^{ij}.
\label{eq:scalar-current-trace}
\end{equation}
The scalar indices in the second trace are reversed. Together with
the propagators~\eqref{eq:phi-lines} and the routing
identities~\eqref{eq:scalar-triangle-routings}, this gives the
coefficient $2\delta^{ij}/b_\omega^2$ in the two-scalar contribution
\eqref{eq:phiphi-graph}.

\subsection{Current insertions in the induced \texorpdfstring{$\psi_R$}{psi R} kernel}
\label{app:psi-current-vertices}

This subsection fixes the overall coefficients of the $\psi_R$
diagrams, $1/b_\omega$ in~\eqref{eq:sg-main-raw} and $-2/b_\omega^2$
in~\eqref{eq:bb-main-raw}. A current couples to an induced $\psi_R$
line through the fundamental $\lambda_L$--$H$ loop of its kernel. With
$\delta_iG_{\lambda_L}=-G_{\lambda_L}(\tfrac i2\sigma^i)G_{\lambda_L}$, one or two
source derivatives of that loop, with the Yukawa
couplings~\eqref{eq:psi-yukawa} and the propagators~\eqref{eq:props},
give the current vertices
\begin{equation}
\begin{split}
K_{\psi,1}^i(\ell+p,\ell)
&=-iN_fb_\omega V_\omega(\ell,p)(\sigma^i\otimes\mathbf1_2),\\
K_{\psi,2}^{ij}(\ell,\ell;p,-p)
&=iN_f\int_r^{(d)}
\frac{r_-^2}{(r^2)^2(r-\ell)^2}\\
&\quad\times\left[
\sigma^i\sigma^j\frac{r_-+p_-}{(r+p)^2}
+\sigma^j\sigma^i\frac{r_--p_-}{(r-p)^2}\right]\otimes\mathbf1_2.
\end{split}
\label{eq:psi-source-kernels}
\end{equation}
Here $K_{\psi,2}^{ij}$ includes both orderings of the currents, and
the identity acts on the spectator doublet of $\psi_R$. With the
full-component propagator
$G_{\psi_R}(\ell)=-i\ell_+/[2N_fb_\omega(\ell^2)^\omega]$
of~\eqref{eq:GK} and the factor $1/2$ of a closed gaugino
loop~\eqref{eq:gaugino-rule},
\begin{equation}
\begin{split}
\delta_i\delta_j W_\psi
&=\frac12\operatorname{Tr}_{\rm full}
\left(G_{\psi_R}K_{\psi,2}^{ij}
-G_{\psi_R}K_{\psi,1}^iG_{\psi_R}K_{\psi,1}^j\right),\\
\operatorname{tr}_{\rm full}[(\sigma^i\sigma^j)\otimes\mathbf1_2]
&=2\operatorname{tr}_2(\sigma^i\sigma^j)=4\delta^{ij}.
\end{split}
\label{eq:psi-diagram-coefficients}
\end{equation}
The first term has one $\psi_R$ line and one two-current vertex. It
is Figure~\ref{fig:families}(g) and (h), and gives
$\delta^{ij}/b_\omega$ times the two momentum terms
in~\eqref{eq:sg-main-raw}. The second term has two $\psi_R$ lines and
two one-current vertices. It is Figure~\ref{fig:families}(j), and
gives $-2\delta^{ij}/b_\omega^2$ times the triangle square
in~\eqref{eq:bb-main-raw}. Independent components halve the propagator
and double the vertices, with the same coefficients.

\subsubsection{Why Figure~\ref{fig:families} is complete}
\label{app:diagram-count}

A graph with $V$ fundamental loops and $I$ induced propagators is of
order $\Nf^{V-I}$, so the order-one correction has $I=V$
(section~\ref{sec:strict}). Each propagator has two ends, so the
fundamental loops carry two attachments of induced fields on average.
Figure~\ref{fig:completeness} shows the graphs that this leaves out.

\begin{figure}[!htbp]
\centering
\setlength{\tabcolsep}{5pt}
\begin{tabular}{ccccc}
\begin{tabular}{@{}c@{}}
\begin{tikzpicture}[scale=0.9,baseline=-0.5ex]
\useasboundingbox (-1.3,-1.25) rectangle (1.6,1.25);
\draw[hyp fermion] (-0.3,0) circle[radius=0.7cm];
\draw[scalar] (0.4,0) -- (1.15,0);
\filldraw[fill=gray!25,thick] (1.33,0) circle[radius=0.18cm];
\fill (0.4,0) circle[radius=0.0625cm];
\jins{-0.3,0.7}
\jins{-0.3,-0.7}
\end{tikzpicture}\\[-2pt]
{\small (a) $0$}
\end{tabular}
&
\begin{tabular}{@{}c@{}}
\begin{tikzpicture}[scale=0.9,baseline=-0.5ex]
\useasboundingbox (-1.3,-1.25) rectangle (1.3,1.25);
\draw[hyp fermion] (0,0) circle[radius=0.75cm];
\draw[gluon] (25:0.75cm) -- (-25:0.75cm);
\draw[gluon] (155:0.75cm) -- (205:0.75cm);
\foreach \a in {25,-25,155,205} \fill (\a:0.75cm) circle[radius=0.0625cm];
\jins{90:0.75cm}
\jins{270:0.75cm}
\end{tikzpicture}\\[-2pt]
{\small (b) $\Nf\cdot\Nf^{-2}$}
\end{tabular}
&
\begin{tabular}{@{}c@{}}
\begin{tikzpicture}[scale=0.9,baseline=-0.5ex]
\useasboundingbox (-1.3,-1.25) rectangle (1.3,1.25);
\draw[hyp fermion] (0,0) circle[radius=0.85cm];
\draw[gluon] (180:0.85cm) -- (-0.26cm,0);
\draw[gluon] (0.26cm,0) -- (0:0.85cm);
\draw[hyp fermion] (0,0) circle[radius=0.26cm];
\foreach \p in {(180:0.85cm),(0:0.85cm),(-0.26cm,0),(0.26cm,0)} \fill \p circle[radius=0.0625cm];
\jins{90:0.85cm}
\jins{270:0.85cm}
\end{tikzpicture}\\[-2pt]
{\small (c) in $G_A$}
\end{tabular}
&
\begin{tabular}{@{}c@{}}
\begin{tikzpicture}[scale=0.9,baseline=-0.5ex]
\useasboundingbox (-1.3,-1.25) rectangle (1.3,1.25);
\coordinate (xT) at (0,1.05cm);
\coordinate (v1) at (-0.42cm,0.38cm); \coordinate (v2) at (0.42cm,0.38cm);
\coordinate (xB) at (0,-1.05cm);
\coordinate (w1) at (-0.42cm,-0.38cm); \coordinate (w2) at (0.42cm,-0.38cm);
\draw[hyp fermion] (xT) -- (v1);
\draw[hyp fermion] (xT) -- (v2);
\draw[hyp fermion] (v1) -- (v2);
\draw[hyp fermion] (xB) -- (w1);
\draw[hyp fermion] (xB) -- (w2);
\draw[hyp fermion] (w1) -- (w2);
\draw[gluon] (v1) -- (w1);
\draw[gluon] (v2) -- (w2);
\foreach \p in {v1,v2,w1,w2} \fill (\p) circle[radius=0.0625cm];
\jins{xT}
\jins{xB}
\end{tikzpicture}\\[-2pt]
{\small (d) $\operatorname{tr}_2\sigma^i=0$}
\end{tabular}
&
\begin{tabular}{@{}c@{}}
\begin{tikzpicture}[scale=0.9,baseline=-0.5ex]
\useasboundingbox (-1.3,-1.25) rectangle (1.3,1.25);
\draw[hyp fermion] (0,0) circle[radius=0.85cm];
\draw[gluon] (180:0.85cm) -- (-0.3cm,0);
\draw[gluon] (0.3cm,0) -- (0:0.85cm);
\draw[ghost] (0,0) circle[radius=0.3cm];
\foreach \p in {(180:0.85cm),(0:0.85cm),(-0.3cm,0),(0.3cm,0)} \fill \p circle[radius=0.0625cm];
\jins{90:0.85cm}
\jins{270:0.85cm}
\node at (0,0) {\scriptsize $c$};
\end{tikzpicture}\\[-2pt]
{\small (e) $\Nf\cdot\Nf^{-2}\cdot\Nf^0$}
\end{tabular}
\end{tabular}
\caption{Graphs that do not contribute at order one, in the notation of
Figure~\ref{fig:families}. (a) A fundamental loop with a single induced
leg vanishes, whatever the rest of the graph (shaded) and with zero,
one or two currents on it. The leg is drawn as $\phi$. (b) More
attachments than two per loop need more induced propagators than
loops. (c) A fundamental loop with two induced legs and no current is the
kernel~\eqref{eq:brst-input-kernels} of an induced line. It is already
inverted into the induced propagator, here $G_A$, and is not a separate
graph. (d) Two current loops joined by two $A$
lines vanish by the trace over $\suL$. (e) In the nonabelian theory,
a ghost loop $c$ in the induced gauge line of
Figure~\ref{fig:families}(d): the fundamental loop gives $\Nf$, each
induced gauge propagator $\Nf^{-1}$, and the ghost loop $\Nf^0$, since
the factor $\Nf$ of its kinetic term cancels that of its vertices.}
\label{fig:completeness}
\end{figure}

A loop with a single attachment vanishes, with zero, one or two
currents, Figure~\ref{fig:completeness}(a). A single $\phi$ or $\psi_R$
vertex turns $\lambda_L$ into $\lambda_R$ or $H$,
by~\eqref{eq:phi-yukawa} and~\eqref{eq:action}, so the loop cannot
close, and the currents, which preserve chirality, do not help. A
single $D_{\rm E}$
vertex sits on an $H$ loop, which carries no current and whose $\suB$
trace vanishes. A single $A$ vertex gives a one-point integral that is
odd in the loop momentum without currents, the trace
$\operatorname{tr}_2\sigma^i=0$ with one current, and two loop orientations
that cancel,
$\operatorname{tr}_2(\sigma^i\sigma^j)-\operatorname{tr}_2(\sigma^j\sigma^i)=0$, with two.
Since no loop has fewer than two attachments, $I=V$ allows exactly two
on every loop. More attachments need more induced propagators than
loops and are $O(\Nf^{-1})$, Figure~\ref{fig:completeness}(b). A loop
with two attachments and no current is part of an induced propagator,
Figure~\ref{fig:completeness}(c), and is already included
in~\eqref{eq:brst-input-kernels}.

What remains is one fundamental loop carrying both currents and closed
by one induced line, or two loops with one current each joined by two
induced lines. The two attachments on a loop are of the same type: an
$A$ attachment leaves $\lambda_L$ a $\lambda_L$ line, a $\phi$
attachment turns it into $\lambda_R$ and a $\psi_R$ attachment into
$H$, and the second attachment must turn it back. $D_{\rm E}$ and
$\psi_L$ do not couple to $\lambda_L$. Two loops joined by two $A$
lines vanish, Figure~\ref{fig:completeness}(d), since each carries one
current and $\operatorname{tr}_2\sigma^i=0$. This leaves
Figure~\ref{fig:families}(b) to (j). The vertices with two $A$ or two
$\phi$ fields act only on $H$ and carry no current. Their source-free
tadpoles vanish in dimensional continuation, as in appendix~C.2
of~\cite{BRST}. In the nonabelian theory, graphs with ghost loops are
$O(\Nf^{-1})$, Figure~\ref{fig:completeness}(e)
(section~\ref{sec:nonabelian}).

\subsection{The free current two-point function}
\label{app:sign}

We introduce the background R-symmetry source through
\eqref{eq:source-coupling}, in addition to the zero-source action
of~\cite{BRST}. Its normalisation
can be read directly from the free matter loop:
\begin{equation}
\begin{aligned}
\langle j_+^i(p)j_+^j(-p)\rangle_{\rm free}
&=\frac{\Nf}4\int_q^{(d)}
\operatorname{tr}_2[G_{\lambda_L}(q)\sigma^iG_{\lambda_L}(q+p)\sigma^j]\\
&=\Nf\frac{\delta^{ij}(d-2)}{8(d-1)}
p_-^2B_{d,d}(p).
\end{aligned}
\label{eq:chainresult}
\end{equation}
The two source derivatives of $W$ cancel the $1/2$ in the quadratic
logarithm. Taking $\wreg\to0$, with the current coupling~\eqref{eq:source-coupling} and
$\wreg b_\wreg\to1/(2\pi)$, gives $k=\Nf$ in~\eqref{eq:fit}. The same two-source factor $i^2=-1$ multiplies each induced
family. We define the two-point coefficient in momentum space, without a
position-space Fourier normalisation.

\section{Integral identities}
\label{app:integral-tools}

We collect the scalar and tensor integrations used to calculate the
current two-point function, with the measures and ordered limits
of~\eqref{eq:ordered-measures}. The convergence window is explained
with~\eqref{eq:ddr-window}.

\subsection{Bubble and null integrals}
\label{app:masters}

For the scalar bubble~\eqref{eq:brst-BdDhat}, with $\widehat D=D$,
the first two null tensor reductions are
\begin{equation}
\begin{aligned}
\intq{q}\frac{q_-}{q^2(q+p)^2}
&=-\frac12p_-B_{d,D}(p),\\
\intq{q}\frac{q_-(q+p)_-}{q^2(q+p)^2}
&=-\frac{D-2}{4(D-1)}p_-^2 B_{d,D}(p).
\end{aligned}
\label{eq:bubble}
\end{equation}
These reductions follow from the angular pairings~\eqref{eq:pairing}
and one Feynman parameter. The measure factor $\mu^\ereg$ matches
the raw integrals to $B_{d,D}$ and must be expanded with any ultraviolet
pole before subtraction and the first limit. Setting $\mu=1$ in a
radial formula is a choice of units, not a statement that finite
logarithms are absent.

For integers $m,n\geq0$, the master integral (C.2) of~\cite{BRST}
is
\begin{equation}
\begin{aligned}
J(m,n;a,b)
&=\intq{q}\frac{q_+^m(\widehat q^{\,2})^n}
{(q^2)^a((q+p)^2)^b}\\
&=\frac{\mu^{d-D}(-p_+)^m(p^2)^{D/2+n-a-b}}{(4\pi)^{D/2}}
\frac{\Gamma(D/2-1+n)}{\Gamma(D/2-1)}\\
&\quad\times
\frac{\Gamma(a+b-n-D/2)\Gamma(D/2+n+m-a)\Gamma(D/2+n-b)}
{\Gamma(a)\Gamma(b)\Gamma(D+2n+m-a-b)}.
\end{aligned}
\label{eq:Jmaster}
\end{equation}
The external momentum $p$ is physical when $n>0$.
For $n=0$, the same null-tensor formula holds for an external
momentum anywhere in the shared $D$ space. Exchanging $+$ and
$-$ gives the formula for a $q_-^m$ numerator.
For a fundamental loop we set $D=d$, so the measure carries no
scale factor. This is the version used in \eqref{eq:sg-main-Q}.

\subsubsection{Angular integration over the continued sphere}
Write $\ell=rn$ in $D=2+2\omega-\epsilon$ dimensions, with
$\ell_\pm=r\sqrt{1-u}\,e^{\pm i\theta}$ and
$\widehat\ell^{\,2}=r^2u$. Here $\theta$ is the angle in the
physical plane and $u$ is the fraction of the squared momentum
in the hatted directions. We use $d\Omega_D$ for the angular
measure normalized to unit integral. After integrating over
the direction of $\widehat\ell$, a function $f(r,u,\theta)$ has
\begin{equation}
\begin{aligned}
\int\frac{d^D\ell}{(2\pi)^D}f
&=\frac{2}{(4\pi)^{D/2}\Gamma(D/2)}
\int_0^\infty dr\,r^{D-1}\int d\Omega_D\,f,\\
\int d\Omega_D\,f
&=\int_0^1du\,
\left(\omega-\frac\epsilon2\right)u^{\omega-\epsilon/2-1}
\int_0^{2\pi}\frac{d\theta}{2\pi}\,f(r,u,\theta).
\end{aligned}
\label{eq:full-angular-measure}
\end{equation}
The $u$ weight follows by splitting the radial measure into a
two-dimensional physical part and a $(D-2)$-dimensional hatted
part. For real $0\le\epsilon<2\omega$ it is positive and has unit
integral. Thus a bound uniform in $u$ and $\theta$ also bounds
the full angular integral. The sphere factor in the first line
is regular near $D=2$ and introduces no regulator pole.

The same measure derives the angular pairings~\eqref{eq:pairing}.
For a general loop dimension $n>2$, put $v=n/2-1$ and write
$q_\pm=r\sqrt{1-u}\,e^{\pm i\theta}$. Equal powers carry no phase in
$\theta$, so their average is the beta integral
\begin{equation}
\begin{aligned}
\int d\Omega_n\,(q_+q_-)^j
&=r^{2j}v\int_0^1du\,u^{v-1}(1-u)^j\\
&=r^{2j}\frac{\Gamma(v+1)\Gamma(j+1)}{\Gamma(v+j+1)}
=\frac{2^jj!(q^2)^j}{n(n+2)\cdots(n+2j-2)}.
\end{aligned}
\label{eq:angular-pairing-derivation}
\end{equation}
For unequal powers $q_+^m q_-^l$, the $\theta$ integral contains
$e^{i(m-l)\theta}$ and vanishes. These identities continue
meromorphically with the loop dimension. For $j=0$ the product in
the denominator is empty and the normalized integral is one.

For $v=D/2-1=\omega-\epsilon/2$, the hatted moments are
\begin{equation}
\int d\Omega_D\left(\frac{\widehat\ell^{\,2}}{r^2}\right)^m
=v\int_0^1du\,u^{v+m-1}=\frac{v}{v+m},\qquad m>0.
\label{eq:full-angular-powers}
\end{equation}
Setting $v=\omega$ and $m=1$ gives
\eqref{eq:psi-angular-main}.

\subsection{Vector bubbles with an induced propagator}
\label{app:chord-convolution}

The self-energies~\eqref{eq:ward-direct-selfenergies} and the single-exchange
integrals~\eqref{eq:sg-main-raw} and~\eqref{eq:main-scalar-single-proposal}
use the same two numerator integrals. With dimension $2+2v$, their ratio follows from
one Feynman parameter. We give the coefficients at $\mu=1$ and
restore $\mu^\epsilon$ before the Laurent expansion.

Combining the two denominators as in \eqref{eq:psi-feynman-parameter}
sets $k=\ell-(1-x)r$.
The integral of the odd $k_+$ term vanishes. The numerator $\ell_+$
therefore contributes \mbox{$(1-x)r_+$}, while $(r-\ell)_+$ contributes $xr_+$.
The remaining parameter weight is $x^{v-1}(1-x)^{v-\omega}$, so the two
coefficients are proportional to
$\mathrm B(v,2+v-\omega)$ and $\mathrm B(1+v,1+v-\omega)$:
\begin{equation}\begin{aligned}
\int_\ell^{(2+2v)}
 \frac{\ell_+}{(\ell^2)^\omega(r-\ell)^2}
 &=C_\psi(v;\omega)\,r_+(r^2)^{v-\omega},\\
\int_\ell^{(2+2v)}
 \frac{(r-\ell)_+}{(\ell^2)^\omega(r-\ell)^2}
 &=\frac{v}{1+v-\omega}
 C_\psi(v;\omega)\,r_+(r^2)^{v-\omega},\\
C_\psi(v;\omega)
 &=(4\pi)^{-1-v}
 \frac{\Gamma(\omega-v)\Gamma(v)\Gamma(2+v-\omega)}
 {\Gamma(\omega)\Gamma(2+2v-\omega)}.
\end{aligned}\label{eq:main-scalar-convolution-proposal}
\end{equation}

For the $\psi_R$ numerator, the radial integral after the shift
in~\eqref{eq:psi-feynman-parameter} is
\begin{equation}
\int\frac{d^Dk}{(2\pi)^D}
\frac{1}{(k^2+\Delta)^{1+\omega}}
=\frac{\Gamma(\epsilon/2)}
{(4\pi)^{1+\omega-\epsilon/2}\Gamma(1+\omega)}
\Delta^{-\epsilon/2},\qquad \Delta=x(1-x)r^2.
\label{eq:psi-radial-integral}
\end{equation}
The remaining parameter integral gives the first line of
\eqref{eq:main-scalar-convolution-proposal} at
$v=\omega-\epsilon/2$. Expanding that result with $\mu^\epsilon$
restored gives \eqref{eq:psi-bubble-laurent}, at fixed $\omega$. The
second line at the same $v$, expanded in the same way,
gives~\eqref{eq:phi-bubble-laurent}.

\section{Integrals for the current two-point function}
\label{app:response}

This appendix gives the integral reductions and regulator estimates
used in section~\ref{sec:strict}. The vertices and contractions are
given in~\eqref{eq:psi-source-kernels},
\eqref{eq:psi-diagram-coefficients} and
\eqref{eq:ward-yukawa-contractions}--\eqref{eq:scalar-current-trace}.
We use the formulas of appendix~B and the subtraction and
ordered limits of~\eqref{eq:ward-finite-part-definition}
and~\eqref{eq:ordered-measures}.

\subsection{Single-exchange integrals}
\label{app:sg-ordered-reduction}

Subsections~\ref{sec:single-psi} and~\ref{sec:single-phi} use three
results from this subsection. First, the $r$
integral~\eqref{eq:psi-remaining-bubble}, which multiplies the
$1/\omega$ term in~\eqref{eq:sg-main-value}, is the case $\nu=1$ of the
general formula~\eqref{eq:sg-main-Q}. Second, the same $r$ integral
weighted by $\log(r^2/\mu^2)$, which arises from the logarithms
in~\eqref{eq:psi-bubble-laurent} and~\eqref{eq:phi-bubble-laurent},
is~\eqref{eq:lambda-log-finite}. For~\eqref{eq:sg-main-value}
and~\eqref{eq:phi-single-leading} we only need that both integrals
stay finite as $\omega\to0$. Both are derived in
appendix~\ref{app:remaining-loop}. Third, the
reductions~\eqref{eq:psi-sequential-reduction}
and~\eqref{eq:phi-sequential-reduction}, which do the $\ell$ integral
first and insert the resulting bubble into the $r$ integral, are
justified in appendix~\ref{app:single-exchange-analyticity}.

\subsubsection{The remaining fermion loop}
\label{app:remaining-loop}

Here we evaluate the $r$ integral that remains once the inner bubble
has been inserted, with and without the logarithm, and check that
neither has a pole at $\omega=0$.
The master integral~\eqref{eq:Jmaster}, with $+$ and $-$ exchanged,
gives, for $\nu$ near one,
\begin{equation}
\begin{split}
\int_r^{(d)}
\frac{r_+r_-^2(r_-+p_-)}{(r^2)^{\nu+1}(r+p)^2}
={}&-\frac{p_-^2(p^2)^{\omega-\nu}}{(4\pi)^{1+\omega}}
\frac{\Gamma(\nu-\omega)\Gamma(2+\omega-\nu)\Gamma(1+\omega)}
{\Gamma(\nu)\Gamma(3+2\omega-\nu)}\\
&\quad\times\left[1-\frac{\omega(1+\omega)}
{\nu(3+2\omega-\nu)}\right].
\end{split}
\label{eq:sg-main-Q}
\end{equation}
To obtain this expression, use $r_+r_-=r^2-\widehat r^2$.
The four terms are $J(2,0;\nu,1)+p_-J(1,0;\nu,1)
-J(2,1;\nu+1,1)-p_-J(1,1;\nu+1,1)$, evaluated in $d=2+2\omega$.
The last two retain the evanescent numerator and give the correction
in square brackets. Setting $\nu=1$ gives
\eqref{eq:psi-remaining-bubble}.

The logarithm is obtained by differentiating the exponent,
\begin{equation}
\frac{\log(r^2/\mu^2)}{(r^2)^2}
=-\left.\frac{\partial}{\partial\nu}
\frac{(\mu^2)^{\nu-1}}{(r^2)^{\nu+1}}\right|_{\nu=1}.
\label{eq:phi-log-exponent-derivative}
\end{equation}
Applying this derivative to~\eqref{eq:sg-main-Q} gives
\begin{equation}
\begin{split}
\int_r^{(d)}
\frac{r_+r_-^2(r_-+p_-)}{(r^2)^2(r+p)^2}\log\frac{r^2}{\mu^2}
={}&-\frac{b_\omega\omega(2-\omega)}{4(1+2\omega)}\,p_-^2(p^2)^{\omega-1}
\Biggl[\log\frac{p^2}{\mu^2}-\psi(1-\omega)+\psi(1+\omega)\\
&\qquad+\psi(1)-\psi(2+2\omega)
-\frac{\omega(1+2\omega)}{2(1+\omega)(2-\omega)}\Biggr].
\end{split}
\label{eq:lambda-log-finite}
\end{equation}
The digamma functions come from differentiating the gamma quotient
in~\eqref{eq:sg-main-Q}, and the last term from its square bracket,
which carries the evanescent numerator. All are regular at $\omega=0$,
so the logarithm introduces no further $1/\omega$ enhancement. The
logarithms of the subtracted bubbles~\eqref{eq:psi-bubble-laurent}
and~\eqref{eq:phi-bubble-laurent} lead to this integral. With
$\psi(1)-\psi(2)=-1$, the physical limit is
\begin{equation}
\int_r^{(d)}
\frac{r_+r_-^2(r_-+p_-)}{(r^2)^2(r+p)^2}
\log\frac{r^2}{\mu^2}
\xrightarrow{\omega\to0}
-\frac{p_-}{4\pi p_+}\left[\log\frac{p^2}{\mu^2}-1\right].
\label{eq:lambda-log-master}
\end{equation}
In~\eqref{eq:sg-main-value} and~\eqref{eq:phi-single-leading} this
integral is multiplied by $b_\omega^{-1}=O(\omega)$, with no
compensating $1/\omega$, so none of its terms contribute to the
level.

\subsubsection{Inserting the subtracted bubble}
\label{app:single-exchange-analyticity}

In subsection~\ref{sec:single-psi} we evaluated the single-exchange
graph~\eqref{eq:sg-main-raw} in two steps: first the induced $\ell$
integral at fixed $r$, which gives the $\lambda_L$ self-energy from
gaugino exchange, and then the
$r$ integral of the fundamental loop. For the inner integral we used the
bubble
formulas~\eqref{eq:psi-feynman-parameter}--\eqref{eq:psi-bubble-laurent}.
They are derived for an external momentum lying in the
$D$-dimensional space of $\ell$, but $r$ has $d=D+\epsilon$
components, $\epsilon$ of which are orthogonal to every $\ell$. The
reduction~\eqref{eq:psi-sequential-reduction} therefore rests on two
facts, which we prove here at fixed $\omega$ as $\epsilon\to0$. First,
after symmetrising in $\ell$ and removing a term that integrates to
zero, the double integral converges absolutely, so the $\ell$ integral
may be done first. Second,
the $\epsilon$ extra components of $r$ change the subtracted graph,
after the $r$ integral, only by terms that vanish with $\epsilon$.

\paragraph{Order of integration.}
Write the sum of the two current orderings in~\eqref{eq:sg-main-raw} as
\begin{equation}
\frac{\delta^{ij}}{b_\omega}\int_r^{(d)}\int_\ell^{(D)}
\frac{\ell_+\,\mathcal F_p(r)}{(\ell^2)^\omega(r-\ell)^2},
\qquad
\mathcal F_p(r)=\frac{r_-^2}{(r^2)^2}
\left[\frac{r_-+p_-}{(r+p)^2}+\frac{r_--p_-}{(r-p)^2}\right].
\label{eq:single-exchange-Fp}
\end{equation}
First symmetrise the $\ell$ integrand at fixed $r$ under
$\ell\mapsto-\ell$, which does not change the integral. The leading
large-$\ell$ term $\ell_+/(\ell^2)^{1+\omega}$ is odd and cancels, and
what remains,
$\ell_+(\ell^2)^{-\omega}\,2r\cdot\ell/[(r-\ell)^2(r+\ell)^2]$, falls
as $|r||\ell|^{-2-2\omega}$. Its radial integral in $D$ dimensions
behaves as $\int dR\,R^{-1-\epsilon}$, so the symmetrised $\ell$
integral converges absolutely for $\epsilon>0$. For the $r$ integral we need $\mathcal F_p$ at large and
small $r$. The terms linear in $p$ cancel between the two orderings at
large $r$, and the bracket vanishes at $r=0$, so
\begin{equation}
\mathcal F_p(r)=\frac{2r_-^3}{(r^2)^3}+O\!\left(\frac{p^2}{|r|^5}\right)
\quad(|r|\gg|p|),
\qquad
\mathcal F_p(r)=O\!\left(\frac{1}{p^2|r|}\right)
\quad(|r|\ll|p|).
\label{eq:single-exchange-Fp-limits}
\end{equation}
The leading large-$r$ term would spoil absolute convergence: where
$r$ and $\ell$ are both large, of order $R$, it gives the radial
integrand $R^{-1+2\omega-\epsilon}$, which diverges throughout the
window $0<\epsilon<2\omega$. It integrates to zero, however. Rotating
$r$ and $\ell$ together by an angle $\theta$ in the physical plane
multiplies its numerator $\ell_+r_-^3$ by $e^{-2i\theta}$ and leaves
all squared momenta unchanged, so its integral over any region
invariant under these rotations vanishes. Subtracting this term from
$\mathcal F_p$ for $|r|>3|p|$ therefore leaves the amplitude
unchanged.\footnote{Any
radius larger than $|p|$ would do. The subtracted term is singular
at $r=0$, and the expansion~\eqref{eq:single-exchange-Fp-limits} fails
near $r=\pm p$. For $|r|>3|p|$
we have $|r\pm p|>2|r|/3$, so the
expansion~\eqref{eq:single-exchange-Fp-limits} holds there with
uniform constants.} After this subtraction, power counting gives
convergent integrals in every region: large $\ell$ at fixed $r$ (as
above), large $r$ at fixed $\ell$ (radial integrand
$|r|^{-6+2\omega}$, since the subtracted $\mathcal F_p$ falls as
$|r|^{-5}$ by~\eqref{eq:single-exchange-Fp-limits} and the $H$
propagator as $|r|^{-2}$), both large (radial integrand
$R^{-3+2\omega-\epsilon}$), and the integrable points $r=0,\pm p$ and
$\ell=r$. The symmetrised double integral thus converges absolutely for
$0<\epsilon<2\omega<1$, and we may do the $\ell$ integral first.

\paragraph{Mixed dimensions.}
In subsection~\ref{sec:single-psi} the
bubble~\eqref{eq:psi-bubble-gamma}--\eqref{eq:psi-bubble-laurent} was
computed as if $r$ lay in the $D$-dimensional space of $\ell$, and
then inserted into the $d$-dimensional $r$ integral
of~\eqref{eq:psi-sequential-reduction}. We show that the components of
$r$ outside that space change the result only by terms that vanish as
$\epsilon\to0$.
Take the $D$-dimensional space of $\ell$ to contain the physical
plane, and split $r=r_\parallel+r_\perp$, where $r_\parallel$ lies in
the space of $\ell$ and $r_\perp$ in the remaining $\epsilon$
dimensions. Only the $H$ propagator sees
$r_\perp$: $(r-\ell)^2=(r_\parallel-\ell)^2+r_\perp^2$, while $r_+$ and $r^2$
are unchanged. With the Feynman parameter
of~\eqref{eq:psi-feynman-parameter} and the shift
$k=\ell-(1-x)r_\parallel$,
\begin{equation}
\begin{gathered}
\int_\ell^{(D)}\frac{\ell_+}{(\ell^2)^\omega(r-\ell)^2}
=\omega\int_0^1dx\,x^{\omega-1}(1-x)\,r_+
\int_k^{(D)}\frac{1}{(k^2+\Delta_\perp)^{1+\omega}},\\[3pt]
\Delta_\perp=(1-x)\bigl[xr^2+(1-x)r_\perp^2\bigr].
\end{gathered}
\label{eq:single-exchange-mixed}
\end{equation}
At $r_\perp=0$, $\Delta_0=x(1-x)r^2$, this is~\eqref{eq:psi-feynman-parameter},
and the bubble is~\eqref{eq:psi-bubble-gamma}.
For $r_\perp\ne0$, by~\eqref{eq:psi-radial-integral}, the $k$ integral is
$\Gamma(\epsilon/2)\Delta_\perp^{-\epsilon/2}$ times a factor independent
of $r_\perp$. The pole $2/\epsilon$ is therefore independent of $r_\perp$, and the
counterterm $\delta Z_\lambda$ removes it whether or not $r$ has
components outside the space of $\ell$. What $r_\perp$ changes is the finite
part, by
\begin{equation}
\delta_\perp(r)=-\frac{r_+}{(4\pi)^{1+\omega}\Gamma(\omega)}
\int_0^1dx\,x^{\omega-1}(1-x)
\log\!\left(1+\frac{(1-x)\,r_\perp^2}{x\,r^2}\right)+O(\epsilon).
\label{eq:single-exchange-extra-components}
\end{equation}
We now show that $\delta_\perp$ does not contribute as $\epsilon\to0$.
Since $\log(1+y)\le y^\eta/\eta$ for $0<\eta\le1$, any $0<\eta<\omega$
gives
\begin{equation}
|\delta_\perp(r)|\le\frac{\mathrm B(\omega-\eta,2+\eta)}
{\eta\,(4\pi)^{1+\omega}\Gamma(\omega)}\,|r_+|
\left(\frac{r_\perp^2}{\widehat r^{\,2}}\right)^\eta,
\label{eq:single-exchange-extra-bound}
\end{equation}
using $r_\perp^2\le\widehat r^{\,2}\le r^2$, with $\widehat r^{\,2}$
the squared length of the $2\omega$ continued components of $r$.

The bound~\eqref{eq:single-exchange-extra-bound} is not small at a
given $r$, since $r_\perp^2$ can be as large as $\widehat r^{\,2}$. It is
small after the $r$ integral, because only $\epsilon$ of the $2\omega$
continued directions of $r$ lie outside the space of $\ell$. Apart from
$\delta_\perp$, the integrand depends on $r$ only through its physical
components and $r^2$, so we may first average over the directions of
the continued part of $r$ at fixed $\widehat r^{\,2}$. Split the
continued part into its $\epsilon$ components $r_\perp$ and its
$2\omega-\epsilon$ components in the space of $\ell$, and write
$r_\perp^2=w\,\widehat r^{\,2}$ with $0\le w\le1$. Polar coordinates in
each part give, as for the fraction $u$
in~\eqref{eq:full-angular-measure}, the average
\begin{equation}
\langle f\rangle
=\frac1{\mathrm B(\epsilon/2,\omega-\epsilon/2)}
\int_0^1dw\,w^{\epsilon/2-1}(1-w)^{\omega-\epsilon/2-1}f(w).
\label{eq:single-exchange-w-average}
\end{equation}
The weight has unit integral but is concentrated at $w=0$, where
$\int dw\,w^{\epsilon/2-1}$ gives $2/\epsilon$. The prefactor
$1/\mathrm B(\epsilon/2,\omega-\epsilon/2)=\epsilon/2+O(\epsilon^2)$
cancels it. The factor $w^\eta$
in~\eqref{eq:single-exchange-extra-bound} removes this endpoint
enhancement, so the prefactor survives:
\begin{equation}
\left\langle w^\eta\right\rangle
=\frac{\mathrm B(\epsilon/2+\eta,\omega-\epsilon/2)}
{\mathrm B(\epsilon/2,\omega-\epsilon/2)}
=\frac{\Gamma(\epsilon/2+\eta)\,\Gamma(\omega)}
{\Gamma(\epsilon/2)\,\Gamma(\omega+\eta)}
=\frac\epsilon2\,\frac{\Gamma(\eta)\Gamma(\omega)}{\Gamma(\omega+\eta)}
+O(\epsilon^2),
\label{eq:single-exchange-beta-average}
\end{equation}
which is $O(\epsilon)$. Finally, $\delta_\perp$ is $r_+$ times a function
invariant under rotations of the physical plane, so the subtraction of
the leading large-$r$ term described above applies to it as well. Its
contribution to the $r$ integral is then at most $O(\epsilon)$ times
$\int_r^{(d)}|r_+\mathcal F_p(r)|$, taken after that subtraction. This
integral converges by~\eqref{eq:single-exchange-Fp-limits}, so the
contribution of $\delta_\perp$ vanishes as $\epsilon\to0$ at fixed
$\omega$.\footnote{This step uses the order~\eqref{eq:ordered-measures}
of~\cite{BRST}. Other orders define other schemes, which we do not
consider.} This proves~\eqref{eq:psi-sequential-reduction}.

The scalar exchange of subsection~\ref{sec:single-phi} rests on the
same two facts, since its reduction~\eqref{eq:phi-sequential-reduction}
also inserts a $D$-dimensional bubble into the $d$-dimensional $r$
integral. Only the numerator of the bubble differs, $(r-\ell)_+$ in
place of $\ell_+$. After the shift in~\eqref{eq:single-exchange-mixed}
it leaves $xr_+$ instead of $(1-x)r_+$, so the weight
$x^{\omega-1}(1-x)$ becomes $x^\omega$
in~\eqref{eq:single-exchange-mixed}--\eqref{eq:single-exchange-extra-bound}.
This weight has no endpoint singularity, so the bounds only improve;
in~\eqref{eq:single-exchange-extra-bound}, for example,
$\mathrm B(\omega-\eta,2+\eta)$ becomes $\mathrm B(1+\omega-\eta,1+\eta)$.
The power counting of the order of integration is unchanged, since at
large $\ell$ the two numerators differ only in sign. The argument
therefore also proves~\eqref{eq:phi-sequential-reduction}, the
reduction used in subsection~\ref{sec:single-phi}.

\subsection{Two \texorpdfstring{$\psi_R$}{psi R} exchanges}
\label{app:bubble-uniform-bounds}

Subsection~\ref{sec:double-psi} showed that the soft-$H$ region of each
triangle gives a factor $1/\omega$, and stated that nothing else
contributes at this order. This appendix proves that statement,
namely~\eqref{eq:psi-bubble-comparison}. Two things prevent us from
simply substituting the soft-$H$ form~\eqref{eq:psi-triangle-soft} of
the triangle into the graph~\eqref{eq:psi-outer-integral-main}. First,
\eqref{eq:psi-triangle-soft} holds at fixed $\ell$, and it fails at
$\ell=0$ and $\ell=-p$. Second, the $\ell$ integral extends to
arbitrarily large $\ell$, where a term that is small at each fixed
momentum need not remain small after integration. Indeed, at fixed
$\omega$ the graph has an ultraviolet pole there.

We therefore fix two numbers $\rho<1/4$ and $L>\Lambda/|p|$, where
$\Lambda>4|p|$ is the radius of the ultraviolet subtraction in
appendix~\ref{app:double-psi-uv}, and divide the $\ell$ integral into
three parts: two balls of radius $\rho|p|$ about $\ell=0$ and
$\ell=-p$, the large-momentum region $|\ell|>L|p|$, and the bounded
region $\mathcal K_{\rho,L}$ between them. The argument has five steps.
\begin{enumerate}
\item Appendix~\ref{app:psi-fixed} shows that the rest of the triangle
has no factor $1/\omega$, so that~\eqref{eq:psi-triangle-soft} holds,
uniformly on $\mathcal K_{\rho,L}$.
\item Appendix~\ref{app:psi-large} derives the form of the triangle at
large $\ell$ and bounds its remainder.
\item Appendix~\ref{app:double-psi-uv} uses this form to compute the
ultraviolet pole. It shows that the existing counterterm cancels the
pole, that its finite part vanishes as $\omega\to0$, and that after the
subtraction the region $|\ell|>L|p|$ contributes at most a multiple of
$L^{-1/2}$.
\item Appendix~\ref{app:psi-endpoints} bounds the triangle near
$\ell=0$ and $\ell=-p$, and shows that each ball contributes at most a
multiple of $\rho$.
\item Appendix~\ref{app:psi-passage} combines these results. On
$\mathcal K_{\rho,L}$ the subtracted graph and the current bubble differ
by $O(\omega)$, while the other three parts contribute little to either.
Taking $\omega\to0$ first, and then $\rho\to0$ and $L\to\infty$,
gives~\eqref{eq:psi-bubble-comparison}.
\end{enumerate}
Every bound below is uniform in $\omega$, which is what allows the
limit $\omega\to0$ to be taken first.
Throughout, $p$ is nonzero and lies in the physical plane, the fundamental
triangles remain in $d=2+2\omega$, and $0<\omega\le1/4$. Radial
integrals such as $\int^\infty dR\,R^{-2+2\omega}$ converge for
$\omega<1/2$; the stronger bound keeps the constants uniform.

All bounds in this appendix and in appendix~\ref{app:phi-double}
rest on one result of power counting. Split an $r$ integral into
regions around the points where a denominator vanishes and a region of
large $r$, and bound the integrand in each region by powers of the
distance to that point. Each region then contributes its naive
scaling, and a factor $1/\omega$ can arise only from the integral of
$1/k^2$ over a ball or a shell around a point where an $H$ momentum
$k$ vanishes. The normalisation $2/b_\omega$ of the triangle cancels
it:
\begin{equation}
\frac2{b_\omega}\int_{a<|k|<c}\frac{d^dk}{(2\pi)^d}\frac1{k^2}
=\frac{\Gamma(1+2\omega)}{\Gamma(1-\omega)\Gamma(1+\omega)^3}
\bigl(c^{2\omega}-a^{2\omega}\bigr)
\le Cc^{2\omega}.
\label{eq:psi-radial-compensation}
\end{equation}
For $a=0$ this is the soft-$H$ ball~\eqref{eq:psi-triangle-soft-bubble}
times $2/b_\omega$.\footnote{In~\eqref{eq:psi-radial-compensation}
and in the rest of this appendix, $C$ denotes a positive constant
independent of $\omega$, $\epsilon$ and the loop momenta, whose value
may change from one inequality to the next.} The region arguments
below use it.

\subsubsection{The triangle away from $\ell=0$ and $\ell=-p$}
\label{app:psi-fixed}
Here we complete the argument of subsection~\ref{sec:double-psi}. The
soft-$H$ ball gives the triangle its factor $1/\omega$, and we show
that no other part of the $r$ integral does. The estimates hold for
all $\ell$ in $\mathcal K_{\rho,L}$ at once, so the result is uniform
there. Write the triangle~\eqref{eq:bb-main-triangle} as
\begin{equation}
V_\omega(\ell,p)
=\frac2{b_\omega}\int_r^{(d)}\frac{N_p(r)}{(r-\ell)^2},
\qquad
N_p(r)=\frac{r_-(r+p)_-}{r^2(r+p)^2}.
\label{eq:psi-U-def}
\end{equation}
By the power-counting result, a factor $1/\omega$ can come only from
the integral of $1/(r-\ell)^2$ over a ball or a shell around the soft
point $r=\ell$. Everywhere else the integrand grows more slowly than
$1/(r-\ell)^2$ near the points where it is large, and falls off faster
than $1/r^2$ at large $r$. Such regions give integrals that stay finite
as $\omega\to0$, and the prefactor $2/b_\omega=O(\omega)$ then makes
them vanish.

Let $\ell\in\mathcal K_{\rho,L}$, so that $|\ell|\ge\rho|p|$,
$|\ell+p|\ge\rho|p|$ and $|\ell|\le L|p|$. Take the soft-$H$ cut-off
$\tau=\rho|p|/4$, which is less than half of $|\ell|$ and of
$|\ell+p|$, and put $R_0=2(L+1)|p|$. Split the $r$ integral into four
regions.
\begin{enumerate}
\item The soft-$H$ ball $|r-\ell|<\tau$. Here neither $\lambda_L$
denominator vanishes, and the Taylor
expansion~\eqref{eq:psi-soft-taylor-main} applies, with a remainder
bounded uniformly on $\mathcal K_{\rho,L}$. By~\eqref{eq:psi-radial-compensation}
with $a=0$ and $c=\tau$, the constant term gives
$\ell_-(\ell+p)_-/[\ell^2(\ell+p)^2]$ up to a factor $1+O(\omega)$.
The term linear in $k=r-\ell$ is odd under $k\mapsto-k$ and integrates
to zero. The remaining terms are $O(k^2)$, which cancels the factor
$1/k^2$, so they give $O(\omega)$.
\item The balls $|r|<\rho|p|/2$ and $|r+p|<\rho|p|/2$, where the
momentum of one $\lambda_L$ propagator vanishes. Here
$|r-\ell|\ge\rho|p|/2$, so the $H$ propagator and the other $\lambda_L$
propagator are bounded. Since $|r_-|\le|r|$, the integrand grows only
as $1/|r|$ near $r=0$, and the integral of $1/|r|$ over the ball has no
factor $1/\omega$. The same holds near $r=-p$. These balls therefore give
$O(\omega)$.
\item The rest of $|r-\ell|<R_0$. Here $|N_p|\le C_\rho$, so the
integrand is at most $C_\rho/(r-\ell)^2$. This region excludes the soft
point, and by~\eqref{eq:psi-radial-compensation} it gives
$O(\omega\log(R_0/\tau))$.
\item Large $r$, $|r-\ell|>R_0$. Here $|r|$ and $|r+p|$ are at least
$|r-\ell|/2$, so the integrand falls as $|r-\ell|^{-4}$ and the radial
integrand as $|r-\ell|^{-3+2\omega}$. This region gives $O(\omega)$.
\end{enumerate}
Only the soft-$H$ ball survives, and therefore
\begin{equation}
V_\omega(\ell,p)=\frac{\ell_-(\ell+p)_-}{\ell^2(\ell+p)^2}+O(\omega)
\qquad\text{uniformly for }\ell\in\mathcal K_{\rho,L}.
\label{eq:psi-triangle-uniform}
\end{equation}
The constant in the remainder depends on $\rho$ and $L$, but not on
$\omega$. Since $\mathcal K_{\rho,L}$ contains any given
$\ell\ne0,-p$ once $\rho$ is small enough and $L$ large enough, this
also proves~\eqref{eq:psi-triangle-soft}.

\subsubsection{Large-momentum expansion of the triangle}
\label{app:psi-large}
Here we derive the form of the triangle~\eqref{eq:psi-U-def} at large
$\ell$ and bound its remainder uniformly in $\omega$.
Only large $\ell$ is needed here: the ultraviolet
pole~\eqref{eq:bb-main-subtraction} and the large-$\ell$
bound~\eqref{eq:psi-triangle-remainder-bound} come from
$|\ell|\ge4|p|$, while smaller $\ell$ is treated in
appendices~\ref{app:psi-fixed} and~\ref{app:psi-endpoints}. At
large $\ell$ the $r$ integral has two regions. First consider
fundamental-loop momenta $r$ of order $\ell$. At leading order we can set $p=0$ in $N_p$,
replacing it by $N_0(r)=r_-^2/(r^2)^2$. The resulting integral is the
master integral~\eqref{eq:Jmaster} with a $q_-$ numerator, $m=2$,
$n=0$, $a=2$, $b=1$, $D=d$ and external momentum $-\ell$:
\begin{equation}
\int_r^{(d)}\frac{r_-^2}{(r^2)^2(r-\ell)^2}
=\frac{\Gamma(2-\omega)\Gamma(\omega)\Gamma(1+\omega)}
{(4\pi)^{1+\omega}\Gamma(1+2\omega)}\,
\ell_-^2(\ell^2)^{\omega-2}
=\frac{b_\omega}{2}(1-\omega)
\ell_-^2(\ell^2)^{\omega-2}.
\label{eq:psi-hard-coefficient}
\end{equation}
Second, consider $r$ of order $p$, where we expand the $H$ propagator as
$(r-\ell)^{-2}=(\ell^2)^{-1}+\cdots$. The coefficient is
the current bubble~\eqref{eq:bubble} at $D=d$:
\begin{equation}
\frac1{\ell^2}\int_r^{(d)}
\frac{r_-(r+p)_-}{r^2(r+p)^2}
=-\frac{b_\omega\omega}{2(1+2\omega)}
\frac{p_-^2(p^2)^{\omega-1}}{\ell^2}.
\label{eq:psi-soft-coefficient}
\end{equation}
Multiplication by $2/b_\omega$ gives the two leading terms
of~\eqref{eq:psi-remainder-bound} below, which we call $V_\ell$ and $V_p$,
after the size of $r$ in the region each comes from.

Since $r_-^2$ averages to zero over every shell $|r|=\mathrm{const}$,
$\int_r^{(d)}N_0=0$. Adding and subtracting the two leading terms
therefore gives the remainder exactly:
\begin{equation}
E_\omega(\ell,p)\equiv V_\omega-V_\ell-V_p
=\frac2{b_\omega}\int_r^{(d)}
\bigl[N_p(r)-N_0(r)\bigr]
\left[\frac1{(r-\ell)^2}-\frac1{\ell^2}\right].
\label{eq:psi-remainder-exact}
\end{equation}
We first bound the two brackets, and then use these bounds to bound
the remainder region by region. Each bracket is small where the
corresponding region expansion applies:
\begin{equation}
|N_p(r)-N_0(r)|\le\frac{C|p|}{|r|^3}\quad(|r|\ge2|p|),
\qquad
\left|\frac1{(r-\ell)^2}-\frac1{\ell^2}\right|\le\frac{10|r|}{|\ell|^3}
\quad(|r|\le|\ell|/2).
\label{eq:psi-remainder-brackets}
\end{equation}
The first follows from $N_p-N_0=(r_-/r^2)[(r+p)_-/(r+p)^2-r_-/r^2]$,
the second from $\ell^2-(r-\ell)^2=2r\cdot\ell-r^2$.

Now let $R=|\ell|\ge4|p|$. We show that $E_\omega$ is smaller than the
leading radial scale $R^{2\omega-2}$ by a factor $|p|/R$,
uniformly in $\omega$. Split the
$r$ integral in~\eqref{eq:psi-remainder-exact} into four regions.
\begin{enumerate}
\item Small $r$, $|r|<2|p|$. Here the first bracket
of~\eqref{eq:psi-remainder-exact} is not small,
but the second is. The first is at most $1/(|r||r+p|)+1/r^2$ and the
second at most $10|r|/R^3$, by~\eqref{eq:psi-remainder-brackets}. Their product is integrable at $r=0$ and
$r=-p$, with no factor $1/\omega$. This region therefore gives at most
$C\omega|p|^{1+2\omega}R^{-3}$.
\item The shell $2|p|<|r|<R/2$. Both brackets are small here,
and by~\eqref{eq:psi-remainder-brackets} the integrand is at most
$C|p|/(r^2R^3)$. By~\eqref{eq:psi-radial-compensation} this region
gives at most $C|p|R^{2\omega-3}$.
\item The soft-$H$ region $|r-\ell|<R/2$. Here $|r|>R/2\ge2|p|$, so
by~\eqref{eq:psi-remainder-brackets} the first bracket is at most
$C|p|R^{-3}$, while the second bracket is at
most $1/(r-\ell)^2+1/R^2$. By~\eqref{eq:psi-radial-compensation}
with $c=R/2$, this region also gives at most $C|p|R^{2\omega-3}$.
\item The rest, where $|r|\ge R/2$ and $|r-\ell|\ge R/2$. The second
bracket is at most $5/R^2$, the first is at most $C|p|/|r|^3$
by~\eqref{eq:psi-remainder-brackets}, and
$\int_{|r|>R/2}d^dr\,|p|/|r|^3\le C|p|R^{2\omega-1}$ converges without a
factor $1/\omega$. This region therefore gives at most
$C\omega|p|R^{2\omega-3}$.
\end{enumerate}
Adding the four regions, we see that $|E_\omega|\le C|p|R^{2\omega-3}$.
The two possible factors $1/\omega$, from regions~2 and~3, are both
cancelled by $2/b_\omega$. Therefore the large-momentum expansion of the
triangle is
\begin{equation}
\begin{gathered}
V_\omega(\ell,p)=(1-\omega)\ell_-^2(\ell^2)^{\omega-2}
-\frac{\omega}{1+2\omega}\frac{p_-^2(p^2)^{\omega-1}}{\ell^2}
+E_\omega(\ell,p),\\[3pt]
|E_\omega(\ell,p)|\le C|p|\,|\ell|^{2\omega-3}\qquad(|\ell|\ge4|p|),
\end{gathered}
\label{eq:psi-remainder-bound}
\end{equation}
with $C$ independent of $\omega$ and of the direction of $\ell$,
including its continued components.

\subsubsection{Ultraviolet pole and large momenta}
\label{app:double-psi-uv}
Here we find the ultraviolet pole of the graph, show that the existing
counterterm cancels it, subtract it, and show that what remains is
small at large $\ell$, uniformly in $\omega$.

At large $\ell=Rn$, with $|n|=1$, we need the factor
multiplying $V_\omega^2$ in~\eqref{eq:psi-outer-integral-main}:
\begin{equation}
W(\ell)\equiv\frac{\ell_+(\ell+p)_+}
{(\ell^2)^\omega[(\ell+p)^2]^\omega}
=n_+^2R^{2-4\omega}+O\bigl(|p|R^{1-4\omega}\bigr).
\label{eq:psi-outer-weight}
\end{equation}
Squaring the two leading terms $V_\ell$ and $V_p$
of~\eqref{eq:psi-remainder-bound} gives three terms. Together with the
factor $n_+^2$, the square of $V_\ell$ has angular dependence
$n_+^2n_-^4$, the square of $V_p$ has $n_+^2$, and their cross term has
$n_+^2n_-^2$. Under a rotation of the physical plane by an angle
$\theta$, the first two carry phases $e^{\mp2i\theta}$ and average to
zero over $\theta$. Only the cross term survives. Including the
coefficient $-\delta^{ij}/2$ of~\eqref{eq:psi-outer-integral-main}, it
is
\begin{equation}
\begin{split}
&\left(-\frac{\delta^{ij}}2\right)
\left(-\frac{2\omega(1-\omega)}{1+2\omega}
p_-^2(p^2)^{\omega-1}\right)
n_+^2n_-^2 R^{(2-4\omega)+(2\omega-2)-2}
\\
&\qquad=\delta^{ij}\frac{\omega(1-\omega)}{1+2\omega}
p_-^2(p^2)^{\omega-1}n_+^2n_-^2R^{-2-2\omega}.
\end{split}
\label{eq:psi-uv-cross-term}
\end{equation}
It falls off as $R^{-2-2\omega}$, so with the radial measure
$R^{D-1}dR$ its integral diverges logarithmically at $\epsilon=0$. Fix
a radius $\Lambda>4|p|$, and let $G_{\mathrm{UV}}$ be the integral of
this cross term over $|\ell|>\Lambda$:
\begin{equation}
\begin{split}
G_{\mathrm{UV}}^{ij}
&=\delta^{ij}\frac{\omega(1-\omega)}{1+2\omega}\,p_-^2(p^2)^{\omega-1}
\mu^\epsilon\int_{|\ell|>\Lambda}\frac{d^D\ell}{(2\pi)^D}
\frac{\ell_+^2\ell_-^2}{(\ell^2)^{3+\omega}}\\
&=\delta^{ij}p_-^2(p^2)^{\omega-1}
\frac{4\omega(1-\omega)}
{(1+2\omega)(4\pi)^{D/2}\Gamma(2+D/2)}
\frac{(\mu/\Lambda)^\epsilon}{\epsilon}.
\end{split}
\label{eq:bb-main-subtraction}
\end{equation}
The second line follows from~\eqref{eq:angular-pairing-derivation}
with $j=2$, which gives $\int d\Omega_D\,n_+^2n_-^2=8/[D(D+2)]$, from
the angular-measure factor $2/[(4\pi)^{D/2}\Gamma(D/2)]$
of~\eqref{eq:full-angular-measure}, and from the radial integral
\begin{equation}
\mu^\epsilon\int_\Lambda^\infty dR\,
R^{D-1}R^{-2-2\omega}
=\mu^\epsilon\int_\Lambda^\infty\frac{dR}{R^{1+\epsilon}}
=\frac{1}{\epsilon}
\left(\frac\mu\Lambda\right)^\epsilon.
\label{eq:psi-uv-radial-main}
\end{equation}

For every fixed positive $\omega$, \eqref{eq:bb-main-subtraction} is a
pole in $\epsilon$, the ultraviolet pole of the graph. It comes from the
region in which one triangle has all its momenta of order $\ell$ while
the other has its momentum $s$ of order $p$. The hard part is then the
$\psi_R$ correction $\Gamma_\psi^i$ to the current
vertex~\eqref{eq:ward-direct-vertices}, inserted into the free
$\lambda_L$ loop~\eqref{eq:chainresult}. Either triangle can be the
hard one, and the residue of~\eqref{eq:bb-main-subtraction} is
twice that of $\Gamma_\psi^i$, divided by its free value
$\tfrac i2\sigma^i$, times the free loop. This is what
the $\psi_R$ part of the counterterm $\delta c_B$
of~\eqref{eq:ward-counterterms} gives when inserted at each of
the two current vertices of the free loop. The pole is therefore
cancelled by the counterterm that already cancels the pole of the
current vertex, and the graph needs no new one.

We therefore split the graph as
\begin{equation}
G_{\omega,\epsilon}^{ij}=G_{\mathrm{UV}}^{ij}+G_{\mathrm{sub}}^{ij},
\label{eq:psi-uv-split}
\end{equation}
where $G_{\mathrm{sub}}$ is~\eqref{eq:psi-outer-integral-main} with
the cross term~\eqref{eq:psi-uv-cross-term} subtracted from its
integrand for $|\ell|>\Lambda$. Minimal subtraction removes the pole
of $G_{\mathrm{UV}}$. The $D$-dependent multiplier
of~\eqref{eq:bb-main-subtraction} has the expansion
\begin{equation}
\begin{split}
\frac{(\mu/\Lambda)^\epsilon}
{(4\pi)^{1+\omega-\epsilon/2}\Gamma(3+\omega-\epsilon/2)}
={}&\frac1{(4\pi)^{1+\omega}\Gamma(3+\omega)}
\\[-2pt]
&\times\left\{1+\frac\epsilon2
\left[\log\frac{4\pi\mu^2}{\Lambda^2}
+\psi(3+\omega)\right]
+O(\epsilon^2)\right\}.
\end{split}
\label{eq:psi-uv-laurent}
\end{equation}
At fixed $d$, its term of order $\epsilon$ gives the minimally
subtracted finite part of $G_{\mathrm{UV}}$:
\begin{equation}
\begin{split}
&\frac{2\delta^{ij}\omega(1-\omega)p_-^2(p^2)^{\omega-1}}
{(1+2\omega)(4\pi)^{1+\omega}\Gamma(3+\omega)}
\left[\log\frac{4\pi\mu^2}{\Lambda^2}
+\psi(3+\omega)\right]\\
&\qquad=\frac{\delta^{ij}}{4\pi}\frac{p_-}{p_+}\,
\omega\left[\log\frac{4\pi\mu^2}{\Lambda^2}
+\frac32-\gamma_E\right]+O(\omega^2).
\end{split}
\label{eq:psi-tail-finite-main}
\end{equation}
This vanishes as $\omega\to0$. The pole must be subtracted before
$\omega\to0$, since its residue vanishes with $\omega$ but $\epsilon$
is removed first, and the subtraction produces no compensating factor
$1/\omega$. The subtraction has also removed the ultraviolet divergence
from $G_{\mathrm{sub}}$, so the DDR limit $D\to d$ can be taken in it.
Then\footnote{The plus sign inside the square bracket removes the
negative cross term in the triangle square.}
\begin{equation}
G_{\mathrm{sub}}^{ij}
=-\frac{\delta^{ij}}2\int_\ell^{(d)}
\Biggl[W(\ell)V_\omega^2
+\frac{2\omega(1-\omega)}{1+2\omega}
p_-^2(p^2)^{\omega-1}
\frac{\ell_+^2\ell_-^2}{(\ell^2)^{3+\omega}}
\Theta(|\ell|-\Lambda)\Biggr],
\label{eq:psi-subtracted-outer-integral}
\end{equation}
and the minimally subtracted graph is
\begin{equation}
G_{\omega,\epsilon}^{ij}\rightarrow
G_{\mathrm{MS}}^{ij}=G_{\mathrm{sub}}^{ij}+\delta^{ij}\frac{p_-}{p_+}\,O(\omega).
\label{eq:psi-ms-split}
\end{equation}
The arbitrary radius $\Lambda$ cancels between $G_{\mathrm{sub}}$ and
the finite part~\eqref{eq:psi-tail-finite-main}.

It remains to show that $G_{\mathrm{sub}}$ gets little from large
$\ell$. We bound its integrand for $|\ell|=R>\Lambda$. Write
$W_0=n_+^2R^{2-4\omega}$ for the leading term
of~\eqref{eq:psi-outer-weight}, and expand $V_\omega$
by~\eqref{eq:psi-remainder-bound}. For $R>\Lambda$ the subtraction term
is exactly $-2W_0V_\ell V_p$, so the bracket
in~\eqref{eq:psi-subtracted-outer-integral} is
\begin{equation}
W_0\bigl(V_\ell^2+V_p^2\bigr)
+(W-W_0)\bigl(V_\ell+V_p\bigr)^2
+WE_\omega\bigl(2V_\ell+2V_p+E_\omega\bigr).
\label{eq:psi-subtracted-integrand}
\end{equation}
The first term has angular factors $n_+^2n_-^4$ and $n_+^2$, so it
vanishes on angular integration. Using $|W-W_0|\le C|p|R^{1-4\omega}$,
$|V_\ell|\le R^{2\omega-2}$, $|V_p|\le|p|^{2\omega}R^{-2}$ and
$|E_\omega|\le C|p|R^{2\omega-3}$, each of the other terms is at most
$C|p|R^{-3}$. With the radial measure $R^{D-1}$,
\begin{equation}
\left|\text{angular-integrated radial integrand}\right|
\le C|p|R^{-2+2\omega-\epsilon},\qquad R>\Lambda.
\label{eq:psi-triangle-remainder-bound}
\end{equation}
This is integrable at infinity, uniformly for $0<\omega\le1/4$ and
$\epsilon\ge0$, so $\epsilon\to0$ may be taken first. Integrating it
from $R=L|p|$, with $L|p|>\Lambda$, shows that the region $|\ell|>L|p|$
contributes at most $C'L^{-1+2\omega}\le C'L^{-1/2}$ to
$G_{\mathrm{sub}}$. Neither the first corrections
in~\eqref{eq:psi-outer-weight} nor the first correction
to~\eqref{eq:psi-remainder-bound} needs to be computed. Once the cross
term has been subtracted, the large-$\ell$ region therefore gives a
contribution bounded uniformly in $\omega$, which vanishes as
$L\to\infty$.

\subsubsection{The regions $\ell=0$ and $\ell=-p$}
\label{app:psi-endpoints}
Here we bound the triangle near $\ell=0$ and $\ell=-p$, where its
soft-$H$ form~\eqref{eq:psi-triangle-soft} fails, and show that small
balls about these points contribute little to the graph.
Take $|\ell|<|p|/4$. Since $|k_\pm|\le|k|$ for every continued vector,
\begin{equation}
|V_\omega(\ell,p)|\le\frac2{b_\omega}\int_r^{(d)}
\frac1{(r-\ell)^2\,|r|\,|r+p|}.
\label{eq:psi-collision-absolute}
\end{equation}
We show that $V_\omega$ grows at most as the inverse distance to the
endpoint, uniformly in $\omega$. Split the $r$ integral into four
regions, as in appendix~\ref{app:psi-large}.
\begin{enumerate}
\item The soft-$H$ ball $|r-\ell|<|\ell|/2$. Here $|r|>|\ell|/2$ and
$|r+p|>|p|/2$, so the integrand is at most $4/[|\ell||p|(r-\ell)^2]$.
By~\eqref{eq:psi-radial-compensation} this region gives at most
$C|p|^{-1}|\ell|^{2\omega-1}$.
\item The rest of $|r|<2|\ell|$. Here $(r-\ell)^2\ge\ell^2/4$ and
$|r+p|>|p|/2$, and $\int_{|r|<2|\ell|}d^dr/|r|\le C|\ell|^{1+2\omega}$
has no factor $1/\omega$. With the prefactor $2/b_\omega$, this region
gives at most $C\omega|p|^{-1}|\ell|^{2\omega-1}$.
\item The shell $2|\ell|<|r|<|p|/2$. Here $|r-\ell|\ge|r|/2$, so the
integrand is at most $8/(|p||r|^3)$. The radial integral
$\int_{2|\ell|}^{|p|/2}dr\,r^{2\omega-2}$ is controlled by its lower
cutoff and bounded by $C|\ell|^{2\omega-1}/(1-2\omega)$.
Since $\omega\le1/4$, it introduces no factor $1/\omega$,
so this region gives at most
$C\omega|p|^{-1}|\ell|^{2\omega-1}$.
\item Large $r$, $|r|>|p|/2$. The integrand is at most
$4/(|r|^3|r+p|)$, which is integrable at $r=-p$ and at infinity. This
region gives at most $C\omega|p|^{2\omega-2}$, which is smaller still.
\end{enumerate}
We therefore see that the soft-$H$ ball dominates, and that its factor
$1/\omega$ is cancelled by $2/b_\omega$. Hence
\begin{equation}
|V_\omega(\ell,p)|\le C|p|^{-1}|\ell|^{2\omega-1},
\qquad |\ell|<|p|/4,
\label{eq:psi-collision-triangle}
\end{equation}
uniformly in $\omega$. With $y=|\ell|$ in units $|p|=1$, the
radial measure, the outer
numerator, the induced powers and the triangle square bound the complete
graph near $\ell=0$ by
\begin{equation}
C\int_0^\rho dy\,
y^{1+2\omega}\,y\,y^{-2\omega}\,y^{4\omega-2}
=C\int_0^\rho dy\,y^{4\omega}\leq C\rho.
\label{eq:psi-collision-integral}
\end{equation}
The reflection $\ell\mapsto-p-\ell$, accompanied by $r\mapsto-p-r$,
leaves the triangle unchanged and gives the same estimate near
$\ell=-p$. At fixed positive $\omega$, these integrals also remain
convergent for $D$ sufficiently close to $d$. The two endpoint balls
therefore contribute at most $C\rho$, uniformly in $\omega$, and vanish
as $\rho\to0$.

\subsubsection{Passage to the current bubble}
\label{app:psi-passage}
Here we combine the previous results to
prove~\eqref{eq:psi-bubble-comparison}. We compare its two sides on
each of the three parts of the $\ell$ integral.

On the bounded region $\mathcal K_{\rho,L}$ the contributions differ
by $O(\omega)$ after angular integration, as follows. There the triangle has its soft-$H$
form~\eqref{eq:psi-triangle-uniform} uniformly, the induced powers
$(\ell^2)^{-\omega}$ and $[(\ell+p)^2]^{-\omega}$ tend to one, and the
subtraction term in~\eqref{eq:psi-subtracted-outer-integral} is
explicitly $O(\omega)$. What still separates the integrand of
$G_{\mathrm{sub}}$ from that of the current bubble is the outer
numerator. Using $\ell^2=\ell_+\ell_-+\widehat\ell^{\,2}$ and the fact
that $p$ lies in the physical plane,
\begin{equation}
\ell_+(\ell+p)_+
\left[\frac{\ell_-(\ell+p)_-}{\ell^2(\ell+p)^2}\right]^2
=\frac{\ell_-(\ell+p)_-}{\ell^2(\ell+p)^2}
\left(1-\frac{\widehat\ell^{\,2}}{\ell^2}\right)
\left(1-\frac{\widehat\ell^{\,2}}{(\ell+p)^2}\right).
\label{eq:psi-continued-numerator}
\end{equation}
The continued components of $\ell$ enter only through the last two
factors. Because both denominators stay away from zero on
$\mathcal K_{\rho,L}$, the difference between their product and one is
bounded by $C_{\rho,L}(u+u^2)\le2C_{\rho,L}u$, where
$u=\widehat\ell^{\,2}/\ell^2\le1$. The angular average
\begin{equation}
\int d\Omega_d\,\frac{\widehat\ell^{\,2}}{\ell^2}
=\frac{\omega}{1+\omega},
\label{eq:psi-angular-main}
\end{equation}
derived in~\eqref{eq:full-angular-measure}--\eqref{eq:full-angular-powers},
therefore gives
\begin{equation}
\begin{split}
\int d\Omega_d\,\mathbf1_{\mathcal K_{\rho,L}}\left|
\left(1-\frac{\widehat\ell^{\,2}}{\ell^2}\right)
\left(1-\frac{\widehat\ell^{\,2}}{(\ell+p)^2}\right)-1
\right|
&\leq\frac{2C_{\rho,L}\,\omega}{1+\omega}.
\end{split}
\label{eq:psi-compact-bound}
\end{equation}
The indicator restricts the angular integral to $\mathcal K_{\rho,L}$.
The contribution of $\mathcal K_{\rho,L}$ to the difference of the two
sides of~\eqref{eq:psi-bubble-comparison} therefore vanishes as
$\omega\to0$.

The other three parts contribute little to either side, uniformly in
$\omega$. For the graph, the region $|\ell|>L|p|$ contributes at most
$C'L^{-1/2}$ (appendix~\ref{app:double-psi-uv}), and each ball at most
$C\rho$~\eqref{eq:psi-collision-integral}. The current bubble obeys the
same two bounds. Its integrand is $N_p(\ell)$ of~\eqref{eq:psi-U-def},
which grows only as the inverse distance at either endpoint. At large
$\ell$ its leading term $N_0(\ell)$ vanishes on angular integration,
and $|N_p-N_0|\le C|p|R^{-3}$ by~\eqref{eq:psi-remainder-brackets},
leaving the radial integrand $C|p|R^{-2+2\omega}$.

Combining the three parts with the $O(\omega)$ finite part of
$G_{\mathrm{UV}}$ in~\eqref{eq:psi-ms-split} gives
\begin{equation}
\limsup_{\omega\to0}
\left|
G_{\mathrm{MS}}^{ij}(p)
+\frac{\delta^{ij}}2\int_\ell^{(d)}
\frac{\ell_-(\ell+p)_-}{\ell^2(\ell+p)^2}
\right|
\leq C\rho+C'L^{-1/2}.
\label{eq:psi-integrated-limit-bound}
\end{equation}
The left-hand side does not depend on $\rho$ or $L$, so taking
$\rho\to0$ and $L\to\infty$ proves~\eqref{eq:psi-bubble-comparison},
with $\epsilon$ removed before $\omega$ and the excluded regions
restored last.

\subsection{Two \texorpdfstring{$\phi$}{phi} exchanges}
\label{app:phi-double}

Subsection~\ref{sec:double-phi} uses three results from this appendix,
and appendix~\ref{app:charge-ward} uses the first two. First,
appendix~\ref{app:phi-large} derives the leading
triangle~\eqref{eq:phiphi-reference} at large $\ell$ and bounds its
remainder~\eqref{eq:phiphi-triangle-UV}. Second,
appendix~\ref{app:phi-endpoints} bounds the triangle near $\ell=0$ and
$\ell=-p$~\eqref{eq:phiphi-collision}. Third,
appendix~\ref{app:phi-subtraction} uses these two bounds to subtract the
ultraviolet pole and to show that the rest of the graph is bounded
uniformly in $\omega$, with the large-$\ell$ terms left after the
subtraction bounded in appendix~\ref{app:phi-subtracted}.
The power-counting result stated at the start of
appendix~\ref{app:bubble-uniform-bounds} applies. Here
there is no factor $2/b_\omega$, and none is needed: the triangle
$T_\omega$ itself has no factor $1/\omega$.

\subsubsection{Large induced momentum}
\label{app:phi-large}
Here we derive the leading large-$\ell$ form~\eqref{eq:phiphi-reference}
of the triangle and bound its remainder. With $N_p$ as
in~\eqref{eq:psi-U-def}, the triangle in~\eqref{eq:phiphi-graph} is
\begin{equation}
T_\omega(\ell,p)=\int_r^{(d)}N_p(r)\,\frac{(r-\ell)_+}{(r-\ell)^2}.
\label{eq:phiphi-triangle-Np}
\end{equation}
For $|\ell|\gg|p|$ the two regions of appendix~\ref{app:psi-large}
again give exact integrals. For $r$ of order $p$, replace the
$\lambda_R$ factor $(r-\ell)_+/(r-\ell)^2$ by its value $-\ell_+/\ell^2$
at $r=0$. The current bubble~\eqref{eq:psi-final-current-bubble} then
gives
\begin{equation}
-\frac{\ell_+}{\ell^2}\int_r^{(d)}N_p(r)
=\frac{\omega b_\omega}{2(1+2\omega)}\,
\frac{\ell_+}{\ell^2}\,p_-^2(p^2)^{\omega-1}.
\label{eq:phiphi-soft}
\end{equation}
For $r$ of order $\ell$, set $p=0$ in $N_p$. Combine
$(r^2)^2$ and $(r-\ell)^2$ with weight $2(1-x)$ and shift $r=k+x\ell$.
Under the $k$ integral the numerator $(k+x\ell)_-^2(k-(1-x)\ell)_+$
leaves $4x\ell_-k^2/d-x^2(1-x)\ell_-^2\ell_+$, and both $x$ integrals
give $\mathrm B(1+\omega,1+\omega)$:
\begin{equation}
\int_r^{(d)}\frac{r_-^2(r-\ell)_+}{(r^2)^2(r-\ell)^2}
=\frac{\Gamma(1-\omega)\mathrm B(1+\omega,1+\omega)}{(4\pi)^{1+\omega}}
\,\ell_-(\ell^2)^{\omega-1}
\left[2-(1-\omega)\frac{\ell_+\ell_-}{\ell^2}\right].
\label{eq:phiphi-hard}
\end{equation}
By~\eqref{eq:bomega} the coefficient is $\omega b_\omega/[2(1+2\omega)]$,
and $\ell_+\ell_-=\ell^2-\widehat\ell^{\,2}$ turns the bracket into
$1+\omega+(1-\omega)\widehat\ell^{\,2}/\ell^2$. The sum
of~\eqref{eq:phiphi-soft} and~\eqref{eq:phiphi-hard} is therefore
$\widetilde T_\omega$ in~\eqref{eq:phiphi-reference}.

As in~\eqref{eq:psi-remainder-exact}, the remainder is
\begin{equation}
T_\omega-\widetilde T_\omega
=\int_r^{(d)}\bigl[N_p(r)-N_0(r)\bigr]
\left[\frac{(r-\ell)_+}{(r-\ell)^2}+\frac{\ell_+}{\ell^2}\right].
\label{eq:phiphi-remainder-exact}
\end{equation}
For $R=|\ell|\ge4|p|$ and $|r|\le R/2$, the second bracket is at most
$C|r|/R^2$. The four regions of appendix~\ref{app:psi-large} then give
at most $C|p|^{1+2\omega}R^{-2}$,
$C|p|R^{-2}\int_{2|p|}^{R/2}dr\,r^{2\omega-1}$,
$C|p|R^{-3}\int_{|k|<R/2}d^dk/|k|$ and
$C|p|R^{-1}\int_{|r|>R/2}d^dr/|r|^3$, respectively. Without
$2/b_\omega$, we bound the second radial integral by
$R^{2\omega}\log(R/4|p|)$. Hence the logarithm in
\begin{equation}
T_\omega(\ell,p)-\widetilde T_\omega(\ell,p)
=O\!\left(|p||\ell|^{-2+2\omega}
\left[1+\log\frac{|\ell|}{|p|}\right]\right),
\label{eq:phiphi-triangle-UV}
\end{equation}
with a constant independent of $\omega$. The remainder is smaller than
the leading radial scale $|\ell|^{-1+2\omega}$ by a factor
$|p|/|\ell|$, up to a logarithm.

\subsubsection{The two IR endpoints}
\label{app:phi-endpoints}
Here we show that $T_\omega$ grows only logarithmically
near $\ell=0$ and $\ell=-p$. To bound $T_\omega$ there, take absolute
values in~\eqref{eq:phiphi-graph}. Since $|k_\pm|\le|k|$ for any continued
vector,
\begin{equation}
|T_\omega(\ell,p)|\le\int_r^{(d)}
\frac1{|r-\ell|\,|r|\,|r+p|}.
\label{eq:phiphi-triangle-absolute}
\end{equation}
Take $|\ell|<|p|/4$. On the ball $|r|<2|\ell|$ we have $|r+p|\ge|p|/2$,
and scaling bounds its contribution by $C|p|^{-1}|\ell|^{2\omega}$. On
the shell $2|\ell|<|r|<|p|/2$ we have $|r-\ell|\ge|r|/2$, and the radial
integral $\int dr\,r^{2\omega-1}$ gives at most
$C|p|^{-1+2\omega}\log(|p|/4|\ell|)$. For $|r|>|p|/2$ we have
$|r-\ell|\ge|r|/2$, leaving the integrable singularity at $r=-p$ and the
convergent tail $r^{-2+2\omega}$. All constants are uniform for
$0<\omega\le1/4$, so
\begin{equation}
|T_\omega(\ell,p)|
\le C|p|^{-1+2\omega}\left(1+\log\frac{|p|}{|\ell|}\right).
\label{eq:phiphi-collision}
\end{equation}
The change of variable $r\mapsto-p-r$ gives
$T_\omega(-p-\ell,p)=-T_\omega(\ell,p)$, proving the same bound at the
other endpoint. The same estimate shows that $T_\omega$ is bounded
uniformly in $\omega$ on compact sets away from these two points.

\subsubsection{Subtraction and remainder}
\label{app:phi-subtraction}
Here we subtract the ultraviolet pole of~\eqref{eq:phiphi-graph} and show
that the rest of the graph is bounded uniformly in $\omega$.
Throughout, $0<\omega\le1/4$. We subtract the cross term
above a fixed radius $\Lambda>4|p|$, with
the induced denominators replaced by their large-$\ell$ form
$(\ell^2)^{-2\omega}$. Writing $u=\widehat\ell^{\,2}/\ell^2$ and using
$\ell_+\ell_-=\ell^2(1-u)$, the subtraction term is
\begin{equation}
S_\omega(\ell)=\frac{\omega^2b_\omega^2}{2(1+2\omega)^2}\,
p_-^2(p^2)^{\omega-1}\,
\frac{(1-u)\bigl[1+\omega+(1-\omega)u\bigr]}{(\ell^2)^{1+\omega}}\,
\Theta(|\ell|-\Lambda),
\label{eq:phiphi-uv-subtraction}
\end{equation}
and the graph splits as
\begin{equation}
\begin{gathered}
G_{\phi\phi,\omega,\epsilon}^{ij}
=\frac{2\delta^{ij}}{b_\omega^2}
\int_\ell^{(D)}S_\omega(\ell)
+\frac{2\delta^{ij}}{b_\omega^2}\mathcal R_{\omega,\epsilon},\\[3pt]
\mathcal R_{\omega,\epsilon}
=\int_\ell^{(D)}
\left[\frac{T_\omega^2}{(\ell^2)^\omega[(\ell+p)^2]^\omega}
-S_\omega(\ell)\right].
\end{gathered}
\label{eq:phiphi-split}
\end{equation}
The subtraction term is elementary. Its angular average follows
from~\eqref{eq:full-angular-powers} with $v=\omega-\epsilon/2$, and its
radial integral is $(\mu/\Lambda)^\epsilon/\epsilon$:
\begin{equation}
\frac{2\delta^{ij}}{b_\omega^2}
\int_\ell^{(D)}S_\omega
=\frac{2\delta^{ij}\omega^2p_-^2(p^2)^{\omega-1}}
{(1+2\omega)^2(4\pi)^{D/2}\Gamma(D/2)}
\frac{(\mu/\Lambda)^\epsilon}{\epsilon}
\left[1+\omega-\frac{2\omega v}{1+v}-\frac{(1-\omega)v}{2+v}\right].
\label{eq:phiphi-pole}
\end{equation}
All
factors multiplying $\omega^2(\mu/\Lambda)^\epsilon/\epsilon$ are regular
at $\omega=0$ and $\epsilon=0$, so after minimal subtraction this term
is $\delta^{ij}(p_-/p_+)O(\omega^2)$.

For the remainder it is enough that $\mathcal R$ stays bounded as
$\omega\to0$, since $b_\omega^{-2}=O(\omega^2)$. At large $R=|\ell|$,
both $T_\omega$ and $\widetilde T_\omega$ are $O(R^{-1+2\omega})$,
while~\eqref{eq:phiphi-triangle-UV} shows that their difference gains
one power of $1/R$, up to a logarithm. Factoring
$T_\omega^2-\widetilde T_\omega^2=(T_\omega-\widetilde T_\omega)(T_\omega+\widetilde T_\omega)$
therefore gives
\begin{equation}
R^{D-1}\left|
\frac{T_\omega^2-\widetilde T_\omega^2}
{(\ell^2)^\omega[(\ell+p)^2]^\omega}\right|
\le C|p|R^{-2+2\omega-\epsilon}
\left(1+\log\frac R{|p|}\right).
\label{eq:phiphi-UV-difference}
\end{equation}
The remaining large-$\ell$ difference, between $\widetilde T_\omega^2$ with
the original induced denominators and $S_\omega$, has an
angular-averaged radial integrand bounded by
$C\omega|p|R^{-2+2\omega-\epsilon}$~\eqref{eq:phiphi-subtracted-bound}. The ultraviolet part of $\mathcal R$
is therefore bounded uniformly in $\omega$.

Near $\ell=0$ and $\ell=-p$, only one induced propagator is singular.
If $y$ denotes the distance to that endpoint, the measure and this
propagator give $y^{D-1-2\omega}=y^{1-\epsilon}$. The triangle itself
has only the logarithmic singularity~\eqref{eq:phiphi-collision}. Up
to the distance $|p|/4$, its contribution is therefore bounded by
\begin{equation}
C\int_0^{|p|/4}dy\,y^{1-\epsilon}
\left[1+\log\frac{|p|}{y}\right]^2=O(\omega^0).
\label{eq:phiphi-original-IR}
\end{equation}
On the rest of the bounded region $|\ell|<\Lambda$, $T_\omega$ is
uniformly bounded. Thus $\mathcal R_{\omega,\epsilon}$ is bounded
uniformly in $\omega$ for $D$ near $d$, and $\epsilon$ can be removed
without a further pole.

\subsubsection{The subtracted large-momentum terms}
\label{app:phi-subtracted}
Here we bound the large-$\ell$ terms that remain after the
subtraction~\eqref{eq:phiphi-uv-subtraction}.
For $|\ell|=R>\Lambda>4|p|$, write $\widetilde T_\omega=T_\ell+T_p$ for
the two terms of~\eqref{eq:phiphi-reference}, which come from $r$ of
order $\ell$ and of order $p$, and
$w_\phi=(\ell^2)^{-\omega}[(\ell+p)^2]^{-\omega}$ for the induced
denominators. In this region $S_\omega=2R^{-4\omega}T_\ell T_p$, so
\begin{equation}
w_\phi \widetilde T_\omega^2-S_\omega
=R^{-4\omega}\bigl(T_\ell^2+T_p^2\bigr)
+\bigl(w_\phi-R^{-4\omega}\bigr)\widetilde T_\omega^2.
\label{eq:phiphi-subtracted-split}
\end{equation}
The first term vanishes on integration over $\theta$, since
$T_\ell^2\propto\ell_-^2$ and $T_p^2\propto\ell_+^2$. For the second,
$|w_\phi-R^{-4\omega}|\le C\omega|p|R^{-1-4\omega}$ and
$|\widetilde T_\omega|\le CR^{-1+2\omega}$. With the measure $R^{D-1}$,
\begin{equation}
\left|\text{angular-integrated radial integrand of }
w_\phi \widetilde T_\omega^2-S_\omega\right|
\le C\omega|p|R^{-2+2\omega-\epsilon}.
\label{eq:phiphi-subtracted-bound}
\end{equation}
This and~\eqref{eq:phiphi-UV-difference} bound the angular-averaged
integrand of $\mathcal R_{\omega,\epsilon}$ in~\eqref{eq:phiphi-split}
for $R>\Lambda$ by $C|p|R^{-2+2\omega}(1+\log R/|p|)$,
uniformly for $0<\omega\le1/4$ and $D$ near $d$. The ultraviolet
part of $\mathcal R_{\omega,\epsilon}$ is therefore finite and bounded
uniformly in $\omega$, as used in subsection~\ref{sec:double-phi}.

\subsection{Gauge exchange}
\label{app:gauge-general}

In the gauge $\xi=1$ the gauge diagrams vanish identically,
by~\eqref{eq:main-gauge-zero-proposal}. Here we show that at general
fixed finite $\xi$ they still vanish in the physical limit, which is the
statement~\eqref{eq:gauge-ordered-bound} of
subsection~\ref{sec:gauge-exchange}. Every diagram carries
$(\xi-1)/b_\omega=O(\omega)$, so it suffices to show that nothing
compensates this factor. Appendix~\ref{app:gauge-xi} reduces the
diagrams to products of two bubbles and a
remainder~$R_A$~\eqref{eq:gauge-R-definition}, and shows that the
bubble terms are $O(\omega)$ after MS~\eqref{eq:gauge-adjacent-ms}. The bubbles themselves are evaluated in
appendix~\ref{app:gauge-bubbles}. Appendix~\ref{app:gauge-ms} justifies
using the compact induced bubble~\eqref{eq:gauge-ell-beta} inside the
$d$-dimensional integral over the fundamental loop, as in
appendix~\ref{app:single-exchange-analyticity}. Finally,
appendix~\ref{app:gauge-remainder} shows that $R_A$ has no pole and is
bounded as $\omega\to0$~\eqref{eq:gauge-R-bound}.

\subsubsection{General gauge parameter}
\label{app:gauge-xi}
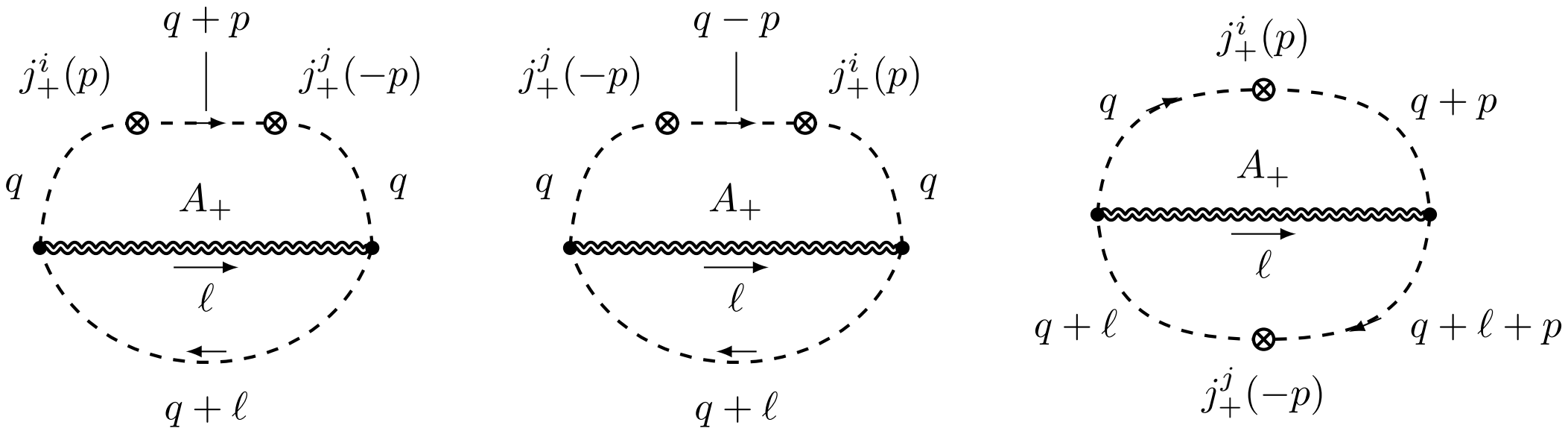
\begin{figure}[htbp]
\centering
\begingroup
\newcommand{\gaugesegraph}[3]{%
\begin{tikzpicture}[x=0.72cm,y=0.82cm,font=\footnotesize,baseline=(current bounding box.center)]
  \coordinate (L) at (-2.05,0); \coordinate (R) at (2.05,0);
  \coordinate (a) at (-0.85,1.35); \coordinate (b) at (0.85,1.35);
  \draw[hyp fermion] (L) .. controls (-1.95,1.15) and (-1.4,1.35) .. (a);
  \draw[hyp fermion] (a) -- (b);
  \draw[-latex] (-0.25,1.35) -- (0.25,1.35);
  \draw[hyp fermion] (b) .. controls (1.4,1.35) and (1.95,1.15) .. (R);
  \draw[hyp fermion] (R) .. controls (1.45,-1.65) and (-1.45,-1.65) .. (L);
  \draw[gluon] (L) -- (R);
  \fill (L) circle[radius=0.0625cm]; \fill (R) circle[radius=0.0625cm];
  \jins{a}\jins{b}
  \node[above left=2pt] at (a) {$#1$};
  \node[above right=2pt] at (b) {$#2$};
  \node[above] at (0,0.12) {$A_+$};
  \draw[-latex] (-0.40,-0.21) -- (0.40,-0.21) node[midway,below] {$\ell$};
  \node[left] at (-2.05,0.66) {$q$};
  \node[right] at (2.05,0.66) {$q$};
  \node[above] at (0,2.10) {$q #3 p$};
  \draw[thin] (0,2.12) -- (0,1.48);
  \node[below] at (0,-1.38) {$q+\ell$};
  \draw[-latex] (0.25,-1.12) -- (-0.25,-1.12);
\end{tikzpicture}}
\gaugesegraph{j_+^i(p)}{j_+^j(-p)}{+}
\hspace{3mm}
\gaugesegraph{j_+^j(-p)}{j_+^i(p)}{-}
\hspace{3mm}
\begin{tikzpicture}[x=0.72cm,y=0.82cm,font=\footnotesize,baseline=(current bounding box.center)]
  \coordinate (L) at (-2.05,0); \coordinate (R) at (2.05,0);
  \coordinate (a) at (0,1.35); \coordinate (b) at (0,-1.35);
  \draw[hyp fermion] (L) .. controls (-1.95,1.15) and (-1.1,1.35) .. (a);
  \draw[hyp fermion] (a) .. controls (1.1,1.35) and (1.95,1.15) .. (R);
  \draw[hyp fermion] (R) .. controls (1.95,-1.15) and (1.1,-1.35) .. (b);
  \draw[hyp fermion] (b) .. controls (-1.1,-1.35) and (-1.95,-1.15) .. (L);
  \draw[gluon] (L) -- (R);
  \fill (L) circle[radius=0.0625cm]; \fill (R) circle[radius=0.0625cm];
  \jins{a}\jins{b}
  \node[above=3pt] at (a) {$j_+^i(p)$};
  \node[below=3pt] at (b) {$j_+^j(-p)$};
  \node[above] at (0,0.12) {$A_+$};
  \draw[-latex] (-0.40,-0.21) -- (0.40,-0.21) node[midway,below] {$\ell$};
  \node[above left=0pt] at (-1.6,0.85) {$q$};
  \node[above right=0pt] at (1.6,0.85) {$q+p$};
  \node[below left=0pt] at (-1.6,-0.85) {$q+\ell$};
  \node[below right=0pt] at (1.6,-0.85) {$q+\ell+p$};
  \draw[-latex] (-1.45,1.12) -- (-1.05,1.27);
  \draw[-latex] (1.45,-1.12) -- (1.05,-1.27);
  \path (0,2.10) -- (0,-1.66);
\end{tikzpicture}
\endgroup
\caption{The first two drawings are diagrams (b) and (c) of
Figure~\ref{fig:families}, with both gauge attachments on the same
segment of the loop between the currents. The third drawing is
diagram (d), with one attachment on each segment.
Every dashed line is $\lambda_L$, and the double wavy line is
the induced gauge propagator. Before the gauge legs are joined,
interchanging their labels gives two orderings for each drawing.
The first two drawings therefore represent four orderings,
and the third represents two.
The corresponding factor $1/2$ for joining the two identical
gauge legs is included in~\eqref{eq:gauge-main-raw}.}
\label{fig:gauge-placements}
\end{figure}

Here we write the gauge diagrams at general $\xi$, reduce them to
products of two bubbles and the remainder $R_A$, and show that the
bubble terms are $O(\omega)$ after minimal subtraction.
For general fixed finite $\xi$, the propagators
\eqref{eq:props}, the induced gauge
propagator~\eqref{eq:brst-input-gauge} and current
vertices \eqref{eq:source-coupling} give
\begin{equation}
\begin{split}
&\left.\langle j_+^i(p)j_+^j(-p)\rangle\right|_A
=-\frac{\delta^{ij}(\xi-1)}{8b_\omega}
\int_\ell^{(D)}\int_q^{(d)}\frac{\ell_+^2}{(\ell^2)^{1+\omega}}
\\
&\quad\times\Biggl[
\frac{4q_-^2(q_-+p_-)(q_-+\ell_-)}{(q^2)^2(q+p)^2(q+\ell)^2}
\\
&\hspace{26mm}+\frac{2q_-(q_-+p_-)(q_-+\ell_-)(q_-+\ell_-+p_-)}
{q^2(q+p)^2(q+\ell)^2(q+\ell+p)^2}
\Biggr].
\end{split}
\label{eq:gauge-main-raw}
\end{equation}
The flavour sum cancels the inverse $N_f$ in the gauge propagator.
The coefficients four and two count the orderings in the figure,
with the factor $1/2$ for joining identical gauge legs included
in the overall coefficient.

The $q$ integral is in $d$ dimensions and the $\ell$ integral
in $D$. The fundamental fermion box depends on the
continued momentum $\ell$, so its two-dimensional limit cannot
be taken before the $\ell$ integration and its subtraction.

We keep $p$ physical and $p^2\ne0$.
By \eqref{eq:bomega-limit}, $b_\omega^{-1}=O(\omega)$.
We need to check that the renormalised integrations do not
compensate this zero. Diagrams (b) and (c) of Figure~\ref{fig:families}
can be evaluated directly as two successive bubbles. Diagram (d)
then reduces to the same $\ell$ bubble and a term with two
hatted numerators. We will evaluate the bubble contributions
and show that the remaining integral is uniformly bounded.

The first term on the right-hand side of \eqref{eq:gauge-main-raw}
is evaluated by two successive bubbles, given in
\eqref{eq:gauge-ell-beta} and \eqref{eq:gauge-adjacent-q-bubble}.
Combining them with the normalisation \eqref{eq:bomega} and
expanding in $\epsilon$ gives the coefficient of $1/\epsilon$:
\begin{equation}
-\frac{\delta^{ij}(\xi-1)\omega(2-\omega)
p_-^2(p^2)^{\omega-1}}
{2(1+2\omega)(4\pi)^{1+\omega}\Gamma(3+\omega)}.
\label{eq:gauge-adjacent-residue}
\end{equation}
MS subtracts this pole at fixed $\omega$. Both bubbles are regular
at $\omega=0$, so the finite part keeps the factor $(\xi-1)/b_\omega$:
\begin{equation}
\left.\langle j_+^i(p)j_+^j(-p)\rangle\right|_{(b)+(c),\mathrm{MS}}
=\delta^{ij}(\xi-1)\frac{p_-}{p_+}\,O(\omega).
\label{eq:gauge-adjacent-ms}
\end{equation}
This gives no contribution in the two-dimensional limit.

For diagram (d), the current
identity~\eqref{eq:current-identity} reduces the second term
of~\eqref{eq:gauge-main-raw} as follows. The first
equality applies it to the pair $(q+\ell,q+\ell+p)$. In the second, the
reflection $(q,\ell)\mapsto(-q-p,-\ell)$ combines the first two terms in
the square bracket, and the identity is applied again, now to the pair
$(q,q+p)$ multiplying the third. In the third, the interchange
$(q,\ell)\mapsto(q+\ell,-\ell)$, followed for the second term by the
reflection, combines the first two terms of the new bracket, and its last
term gives~$R_A$:
\begin{equation}
\begin{aligned}
&\left.\langle j_+^i(p)j_+^j(-p)\rangle\right|_{(d)}
\\
&=-\frac{\delta^{ij}(\xi-1)}{4b_\omega p_+}
\int_\ell^{(D)}\int_q^{(d)}\frac{\ell_+^2}{(\ell^2)^{1+\omega}}
\frac{q_-(q_-+p_-)}{q^2(q+p)^2}
\\
&\qquad\times\left[\frac{q_-+\ell_-}{(q+\ell)^2}
-\frac{q_-+\ell_-+p_-}{(q+\ell+p)^2}
+p_-\frac{\widehat{q+\ell}^{\,2}}{(q+\ell)^2(q+\ell+p)^2}\right]
\\
&=-\frac{\delta^{ij}(\xi-1)}{2b_\omega p_+}
\int_q^{(d)}\frac{q_-(q_-+p_-)}{q^2(q+p)^2}
\int_\ell^{(D)}\frac{\ell_+^2(q_-+\ell_-)}
{(\ell^2)^{1+\omega}(q+\ell)^2}
\\
&\quad-\frac{\delta^{ij}(\xi-1)p_-}{4b_\omega p_+^2}
\int_\ell^{(D)}\int_q^{(d)}\frac{\ell_+^2}{(\ell^2)^{1+\omega}}
\frac{\widehat{q+\ell}^{\,2}}{(q+\ell)^2(q+\ell+p)^2}
\\
&\qquad\times\left[\frac{q_-}{q^2}-\frac{q_-+p_-}{(q+p)^2}
+p_-\frac{\widehat q^{\,2}}{q^2(q+p)^2}\right]
\\
&=-\frac{\delta^{ij}(\xi-1)}{2b_\omega p_+}
\int_q^{(d)}\int_\ell^{(D)}
\frac{q_-(q_-+p_-)+(p_-/p_+)\widehat q^{\,2}}{q^2(q+p)^2}
\frac{\ell_+^2(q_-+\ell_-)}{(\ell^2)^{1+\omega}(q+\ell)^2}
\\
&\quad-\frac{\delta^{ij}(\xi-1)}{4b_\omega}\frac{p_-^2}{p_+^2}R_A,
\end{aligned}
\label{eq:gauge-alternating-reduction}
\end{equation}
where
\begin{equation}
R_A=\int_\ell^{(D)}\int_q^{(d)}
\frac{\ell_+^2}{(\ell^2)^{1+\omega}}
\frac{\widehat q^{\,2}\widehat{q+\ell}^{\,2}}
{q^2(q+p)^2(q+\ell)^2(q+\ell+p)^2}.
\label{eq:gauge-R-definition}
\end{equation}
All shifts are in the shared directions.\footnote{For fixed
generic induced momentum, these changes of variables can
be made in convergent fundamental-loop integrals with $2<d<3$.
The repeated soft endpoint has radial power $d-3>-1$,
and the large-momentum terms have power at most $d-4<-1$.
One may keep cutoffs on the induced momentum while making
the identities, and then continue after removing them.}

The first term of \eqref{eq:gauge-alternating-reduction}
is again two successive bubbles: the same $\ell$ integral
\eqref{eq:gauge-ell-beta} and the $q$ integral
\eqref{eq:gauge-alternating-q-bubble}. Their product has
the $1/\epsilon$ coefficient
\begin{equation}
\frac{\delta^{ij}(\xi-1)\omega p_-^2(p^2)^{\omega-1}}
{(1+2\omega)(4\pi)^{1+\omega}\Gamma(3+\omega)}.
\label{eq:gauge-alternating-residue}
\end{equation}
For the same reason its minimally subtracted finite part is
$\delta^{ij}(\xi-1)(p_-/p_+)\,O(\omega)$. This completes the
ultraviolet subtraction of the bubble terms. The poles
\eqref{eq:gauge-adjacent-residue} and~\eqref{eq:gauge-alternating-residue}
are subdivergences of the $\lambda_L$ self-energy and current vertex
from gauge exchange, and the gauge parts of $\delta Z_\lambda$ and
$\delta c_B$ in~\eqref{eq:ward-counterterms} cancel them.

To conclude that the gauge contribution vanishes, we need $R_A$
in~\eqref{eq:gauge-R-definition} to have no regulator pole and to remain
bounded as $\omega\to0$. Appendix~\ref{app:gauge-remainder} shows that
$|R_A|\le C(p^2)^\omega$, with $C$ independent of
$\omega$~\eqref{eq:gauge-R-bound}. The bubble
terms are $O(\omega)$, and
with the prefactor $b_\omega^{-1}=O(\omega)$ the bounded remainder is
$O(\omega)$. Together they give the result~\eqref{eq:gauge-ordered-bound}
quoted in the main text.

\subsubsection{Bubble integrals}
\label{app:gauge-bubbles}

Here we evaluate the tensor bubbles used in
appendix~\ref{app:gauge-xi}. They follow from the master
integral~\eqref{eq:Jmaster}.
For the induced $\ell$ bubble in both diagrams, replace
the external $p$ in \eqref{eq:Jmaster} by $q$.
Differentiating with $q_-$ and the hatted components held fixed gives
\begin{equation}
\begin{aligned}
&\int_\ell^{(D)}\frac{\ell_+^2(q_-+\ell_-)}
{(\ell^2)^{1+\omega}(q+\ell)^2}
\\
&=-\lim_{b\to0}\frac1b\frac{\partial}{\partial q_+}
J(2,0;1+\omega,b)
\\
&=\frac{\mu^\epsilon\Gamma(\epsilon/2)\Gamma(2-\epsilon/2)
\Gamma(1+\omega-\epsilon/2)}
{(4\pi)^{1+\omega-\epsilon/2}\Gamma(1+\omega)
\Gamma(3+\omega-\epsilon)}
\frac{q_+}{(q^2)^{\epsilon/2}}
\left[-2+\frac\epsilon2\frac{q_+q_-}{q^2}\right].
\end{aligned}
\label{eq:gauge-ell-beta}
\end{equation}
This equality holds for $q$ in the shared $D$ directions.
For the mixed-dimensional diagrams, it gives the same pole
and finite part after the $q$ integration, as shown in
appendix~\ref{app:gauge-ms}.
The explicit $\epsilon$ in its numerator must be retained
when multiplying the bubbles, since it contributes to the
finite part through $\Gamma(\epsilon/2)$.

For the fundamental $q$ bubbles, set $D=d$ in the master integral.
Since $p$ is physical, exchanging the two null components
in a rank-two integral multiplies its value by $p_-^2/p_+^2$.
After taking the factor $-2$ out of \eqref{eq:gauge-ell-beta},
use $q_+q_-=q^2-\widehat q^{\,2}$ to obtain the $q$ bubble of
diagrams (b) and (c):
\begin{equation}
\begin{aligned}
&\int_q^{(d)}\frac{q_+q_-^2(q_-+p_-)}
{(q^2)^{2+\epsilon/2}(q+p)^2}
\left[1-\frac\epsilon4\frac{q_+q_-}{q^2}\right]
\\
&=\frac{p_-^2}{p_+^2}\Biggl\{
\left(1-\frac\epsilon4\right)
\left[J(2,0;1+\tfrac\epsilon2,1)
+p_+J(1,0;1+\tfrac\epsilon2,1)\right]
\\
&\qquad-\left(1-\frac\epsilon2\right)
\left[J(2,1;2+\tfrac\epsilon2,1)
+p_+J(1,1;2+\tfrac\epsilon2,1)\right]
\\
&\qquad-\frac\epsilon4
\left[J(2,2;3+\tfrac\epsilon2,1)
+p_+J(1,2;3+\tfrac\epsilon2,1)\right]\Biggr\}
\\
&=-\frac{p_-^2(p^2)^{\omega-1-\epsilon/2}}{(4\pi)^{1+\omega}}
\frac{\Gamma(1-\omega+\epsilon/2)\Gamma(1+\omega)
\Gamma(1+\omega-\epsilon/2)}
{\Gamma(1+\epsilon/2)\Gamma(2+2\omega-\epsilon/2)}
\\
&\quad\times\Biggl[1-\frac\epsilon4
-\left(1-\frac\epsilon2\right)
\frac{\omega(1+\omega)}{(1+\epsilon/2)(2+2\omega-\epsilon/2)}
\\
&\hspace{20mm}-\frac\epsilon4
\frac{\omega(1+\omega)^2(2+\omega)}
{(1+\epsilon/2)(2+\epsilon/2)(2+2\omega-\epsilon/2)(3+2\omega-\epsilon/2)}
\Biggr].
\end{aligned}
\label{eq:gauge-adjacent-q-bubble}
\end{equation}

For diagram (d), the numerator identity
\begin{equation}
\begin{aligned}
&q_+\bigl[q_-(q_-+p_-)+(p_-/p_+)\widehat q^{\,2}\bigr]
+p_+q_-(q_-+p_-)
\\
&\qquad=q_-(q+p)^2
+\widehat q^{\,2}\bigl[(p_-/p_+)q_+-q_-\bigr]
\end{aligned}
\label{eq:integrated-display-12}
\end{equation}
reduces the $q$ integral to the same master cases.
The first term on the right cancels $(q+p)^2$ and integrates
to zero by physical spin. The other two cancel after integration,
since their vector coefficients are proportional to the
physical external momentum $p$. Thus the required bubble is
\begin{equation}
\begin{aligned}
&\int_q^{(d)}
\frac{q_+\bigl[q_-(q_-+p_-)+(p_-/p_+)\widehat q^{\,2}\bigr]}
{(q^2)^{1+\epsilon/2}(q+p)^2}
\left[1-\frac\epsilon4\frac{q_+q_-}{q^2}\right]
\\
&=-\frac{p_-^2}{p_+}\Biggl\{
\left(1-\frac\epsilon4\right)
\left[J(2,0;1+\tfrac\epsilon2,1)
+p_+J(1,0;1+\tfrac\epsilon2,1)\right]
\\
&\qquad+\frac\epsilon4
\left[J(2,1;2+\tfrac\epsilon2,1)
+p_+J(1,1;2+\tfrac\epsilon2,1)\right]\Biggr\}
\\
&=\frac{p_-(p^2)^{\omega-\epsilon/2}}{(4\pi)^{1+\omega}}
\frac{\Gamma(1-\omega+\epsilon/2)\Gamma(1+\omega)
\Gamma(1+\omega-\epsilon/2)}
{\Gamma(1+\epsilon/2)\Gamma(2+2\omega-\epsilon/2)}
\\
&\quad\times\left[1-\frac\epsilon4+
\frac\epsilon4\frac{\omega(1+\omega)}
{(1+\epsilon/2)(2+2\omega-\epsilon/2)}\right].
\end{aligned}
\label{eq:gauge-alternating-q-bubble}
\end{equation}
Both fundamental $q$ bubbles are finite as $\epsilon\to0$ at
fixed $\omega$. The poles come from
\eqref{eq:gauge-ell-beta}.

\subsubsection{Regulated use of the induced bubble}
\label{app:gauge-ms}

Here we justify the evaluation of the induced bubble used in
appendix~\ref{app:gauge-xi}.
Equation~\eqref{eq:gauge-ell-beta} evaluates the induced bubble as if
$q$ lay in the $D$-dimensional space of $\ell$, whereas $q$ is a
fundamental-loop momentum in $d$ dimensions. This is the situation of
appendix~\ref{app:single-exchange-analyticity} with $r$ replaced by $q$,
and the same argument applies. There are two differences. The
bracket contains an explicit $\epsilon$, which multiplies the pole and
gives a finite term, and the outer $q$ integrals need their own
convergence check.

Write $q=q_\parallel+q_\perp$, as there. A Feynman parameter $x$ for
the two denominators of the $\ell$ bubble and the shift
$\ell=k-(1-x)q_\parallel$ give
\begin{equation}
\begin{aligned}
&\int_\ell^{(D)}
\frac{\ell_+^2(q_-+\ell_-)}{(\ell^2)^{1+\omega}(q+\ell)^2}
=\frac{\mu^\epsilon\Gamma(\epsilon/2)q_+}
{(4\pi)^{D/2}\Gamma(1+\omega)}\\
&\qquad\times\int_0^1dx\,x^\omega(1-x)^{1-\epsilon/2}
\bigl[xq^2+(1-x)q_\perp^2\bigr]^{-\epsilon/2}
\left[-2+\frac\epsilon2\frac{xq_+q_-}{xq^2+(1-x)q_\perp^2}\right].
\end{aligned}
\label{eq:gauge-Tf-mixed}
\end{equation}
At $q_\perp=0$ this is~\eqref{eq:gauge-ell-beta}. The pole is independent of
$q_\perp$. The finite parts differ by the logarithm
$\log[1+(1-x)q_\perp^2/(xq^2)]$ of~\eqref{eq:single-exchange-extra-components},
now with weight $x^\omega(1-x)$, and by a term from the explicit
$\epsilon$ in the bracket, where $\tfrac\epsilon2\Gamma(\tfrac\epsilon2)$
is finite. Both are bounded as in~\eqref{eq:single-exchange-extra-bound}
by $C|q_+|(q_\perp^2/\widehat q^{\,2})^\eta$, and the average over
directions~\eqref{eq:single-exchange-beta-average} makes them $O(\epsilon)$.
The error in the coefficient of $q_+$ is therefore
$O(\epsilon)(q^2)^{-\epsilon/2}$ at fixed $\omega$.

To carry this estimate through the remaining $q$ integration,
perform the physical angular integral before the ultraviolet
bound. In the $q$ integrand of diagrams (b) and (c), the first two
terms of the large-$q$ expansion have nonzero physical spin:
\begin{equation}
\int_0^{2\pi}\frac{d\theta}{2\pi}
\frac{q_+q_-^2(q_-+p_-)}{(q^2)^2(q+p)^2}
=O\!\left(\frac{p^2}{|q|^4}\right).
\label{eq:gauge-adjacent-angular-decay}
\end{equation}
The extra $q_+q_-/q^2$ is independent of this angle.
The radial integral therefore converges for $d<4$,
and its soft weights are at worst inverse distance.
This proves the integrated $O(\epsilon)$ estimate
for diagrams (b) and (c).

For diagram (d), keep its complete numerator. Its $q$ integrand contains
the same induced bubble as that of diagrams (b) and (c).
Adding the two factors that multiply this bubble, each with the factor
$q_+$ of the bubble, and
using the current identity~\eqref{eq:current-identity} for
$q_-(q_-+p_-)$, gives
\begin{equation}
\begin{aligned}
&\frac{q_+q_-^2(q_-+p_-)}{(q^2)^2(q+p)^2}
+\frac{q_+[q_-(q_-+p_-)+(p_-/p_+)\widehat q^{\,2}]}{p_+q^2(q+p)^2}\\
&\qquad=\frac{q_+q_-^2}{p_+(q^2)^2}
+\frac{p_-}{p_+}\frac{\widehat q^{\,2}}{q^2}
\frac{q_+q_-/q^2+q_+/p_+}{(q+p)^2}.
\end{aligned}
\label{eq:integrated-display-13}
\end{equation}
The first term on the right depends on $q$ only through
$q_+q_-^2/(q^2)^2$, which vanishes by physical spin. Expanding
$(q+p)^{-2}$ at large $q$, the terms of odd physical spin in the second,
including $q_+/(p_+q^2)$, vanish under the angular integral, and the
leading remaining terms average to zero:
\begin{equation}
\begin{aligned}
&\int_0^{2\pi}\frac{d\theta}{2\pi}
\frac{q_+q_-/q^2+q_+/p_+}{(q+p)^2}
\\
&\quad=\frac1{q^4}\int_0^{2\pi}\frac{d\theta}{2\pi}
\left[q_+q_--\frac{2q_+q\cdot p}{p_+}\right]
+O\!\left(\frac{p^2}{|q|^4}\right)
=O\!\left(\frac{p^2}{|q|^4}\right).
\end{aligned}
\label{eq:gauge-sum-angular-decay}
\end{equation}
The soft endpoints are integrable.
The error in the sum is consequently $O(\epsilon)$,
and subtracting the error of diagrams (b) and (c) proves the same for
diagram (d). The compact bubble
\eqref{eq:gauge-ell-beta} therefore retains the pole and
finite part of both diagrams, as used in
\eqref{eq:gauge-adjacent-ms} and
\eqref{eq:gauge-alternating-residue}.

\subsubsection{The remainder \texorpdfstring{$R_A$}{R\_A}}
\label{app:gauge-remainder}

Here we show that the remainder $R_A$ has no pole and stays bounded as
$\omega\to0$, so that its prefactor $(\xi-1)/b_\omega$ makes it vanish.
Write the two matter factors in~\eqref{eq:gauge-R-definition} as $F(q)$
and $F(q+\ell)$, with $F(q)=\widehat q^{\,2}/[q^2(q+p)^2]$. Since $p$ is
physical, $\widehat q^{\,2}\le\min\{q^2,(q+p)^2\}$, so $F$ is bounded and
$R_A$ has no infrared problem. The difficulty is ultraviolet. At large
$\ell$ the $q$ integral behaves as $2F(\ell)\int_{|q|<|\ell|/2}F(q)$,
from the regions $q\approx0$ and $q+\ell\approx0$, and this integral is
$O(|\ell|^{2\omega})$: the radial integral gives
$1/\omega$ and the angular average of $\widehat q^{\,2}/q^2$ gives
$\omega$. Absolute values would then give a divergent $\ell$ integral.
The leading term is removed by the angular integration, because it is
invariant under rotations of the physical plane while $\ell_+^2$ carries
a phase. We make this explicit by comparing $F$ with
\begin{equation}
\begin{aligned}
F_0(q)&=\frac{\widehat q^{\,2}}{(q^2+p^2)^2},\\
\Delta_p(q)&=F(q)-F_0(q)
=\frac{\widehat q^{\,2}}{q^2(q+p)^2}\,
\frac{p^2(q^2+p^2)-2q^2\,q\cdot p}{(q^2+p^2)^2}.
\end{aligned}
\label{eq:gauge-subtracted-pair}
\end{equation}
The reference $F_0$ depends only on $q^2$, $\widehat q^{\,2}$ and $p^2$.
The difference decays one power faster. With
$\widehat q^{\,2}\le\min\{q^2,(q+p)^2\}$ and $|p|\le|q|+|q+p|$, the first
factor of $\Delta_p$ is at most $5/(q^2+p^2)$, and the numerator of the
second is at most $3|p|(q^2+p^2)^{3/2}$. Hence, for
$0<\omega\le1/4$,
\begin{equation}
|\Delta_p(q)|\le\frac{15|p|}{(q^2+p^2)^{3/2}},
\qquad
\int_q^{(d)}|\Delta_p(q)|\le C(p^2)^\omega.
\label{eq:gauge-w-envelope}
\end{equation}
Accordingly $R_A$ is defined with the physical angle of $\ell$
integrated first, like the integrals of
appendix~\ref{app:psi-large}; done shell by shell, this gives the
dimensionally continued value. We work at $\epsilon=0$, with both
integrals in $d$ dimensions, and remove $\epsilon$ at the end.
Expanding $F(q)F(q+\ell)=[F_0+\Delta_p](q)\,[F_0+\Delta_p](q+\ell)$
splits $R_A$ into three kinds of terms.

\paragraph{Both factors $F_0$.} After the $q$ integration this term is a
function of $\ell$ invariant under rotations of the physical plane.
Multiplied by $\ell_+^2$, its integral over the physical angle of $\ell$
vanishes at every $|\ell|$. This term therefore does not contribute to
$R_A$.

\paragraph{Both factors $\Delta_p$.} This term converges absolutely. For
every $q$, at least one of $|q|$ and $|q+\ell|$ is at least $|\ell|/2$.
By~\eqref{eq:gauge-w-envelope} and $|\ell_+^2|\le\ell^2$,
\begin{equation}
\begin{aligned}
\left|\int_q^{(d)}\Delta_p(q)\Delta_p(q+\ell)\right|
&\le\frac{C|p|^{1+2\omega}}{(\ell^2+p^2)^{3/2}},\\
\left|\int_\ell^{(d)}\int_q^{(d)}
\frac{\ell_+^2\Delta_p(q)\Delta_p(q+\ell)}{(\ell^2)^{1+\omega}}\right|
&\le C(p^2)^\omega.
\end{aligned}
\label{eq:gauge-two-differences-bound}
\end{equation}
This term is therefore bounded uniformly in $\omega$.

\paragraph{One factor of each.} The two such terms are equal: substitute
$q\mapsto q-\ell$ and then $\ell\mapsto-\ell$. Each equals
$\int_q^{(d)}\Delta_p(q)\,\mathcal I(q)$, where $\mathcal I$ is the
$\ell$ integral, done first. Combine its denominators with parameter
$x$ and shift $\ell=k-(1-x)q$. Under the $k$ integral, the contractions
of $k_+^2$ and of $k_+$ with $\widehat k$ vanish, leaving
$(1-x)^2q_+^2(\widehat k^{\,2}+x^2\widehat q^{\,2})$. The trace
$\widehat k^{\,2}\to2\omega k^2/d$ over the hatted directions gives
\begin{equation}
\begin{aligned}
\mathcal I(q)&\equiv\int_\ell^{(d)}
\frac{\ell_+^2\widehat{q+\ell}^{\,2}}
{(\ell^2)^{1+\omega}[(q+\ell)^2+p^2]^2}
\\
&=\frac{q_+^2}{(4\pi)^{1+\omega}\Gamma(1+\omega)}
\int_0^1dx\,x^\omega
\left[\frac{\omega(1-x)^2}{p^2+xq^2}
+\frac{x^2\widehat q^{\,2}(1-x)}{(p^2+xq^2)^2}\right].
\end{aligned}
\label{eq:gauge-Tv-common}
\end{equation}
With $|q_+^2|\le q^2$, $\widehat q^{\,2}\le q^2$ and $p^2+xq^2\ge xq^2$,
the first term is at most $\omega\int_0^1dx\,x^{\omega-1}=1$ and the
second at most $1/2$, uniformly in $q$. The factor $\omega$ from the
hatted trace cancels the $1/\omega$ from the endpoint $x=0$. Hence
$|\mathcal I(q)|\le3/[2(4\pi)^{1+\omega}\Gamma(1+\omega)]$, and
by~\eqref{eq:gauge-w-envelope} each cross term is at most
$C(p^2)^\omega$.

\paragraph{Removing $\epsilon$.}
The $F_0F_0$ angular zero holds for every $\epsilon$, and the
$\Delta_p\Delta_p$ bound~\eqref{eq:gauge-two-differences-bound} holds
equally with the $\ell$ integral in $D$ dimensions. For
$0<\epsilon<2\omega$ the cross terms converge absolutely, so their
integrations may be exchanged. Write $q=q_\parallel+q_\perp$, with
$q_\parallel$ in the shared $D$-dimensional subspace, so that
$\widehat q^{\,2}=\widehat q_\parallel^{\,2}+q_\perp^2$, where
$\widehat q_\parallel^{\,2}$ is the hatted part of $q_\parallel$.
With $v=\omega-\epsilon/2$ and $M=p^2+xq_\parallel^2+q_\perp^2$, the same
parameter calculation gives the mixed-dimensional counterpart
of~\eqref{eq:gauge-Tv-common}:
\begin{equation}
\begin{aligned}
\mathcal I_D(q)={}&\frac{\mu^\epsilon q_+^2}
{(4\pi)^{1+v}\Gamma(1+\omega)}
\int_0^1dx\,x^\omega
\left[\frac{v\Gamma(1+\epsilon/2)(1-x)^{2-\epsilon/2}}
{M^{1+\epsilon/2}}\right.\\
&\left.\hspace{23mm}+
\frac{\Gamma(2+\epsilon/2)
(x^2\widehat q_\parallel^{\,2}+q_\perp^2)(1-x)^{1-\epsilon/2}}
{M^{2+\epsilon/2}}\right].
\end{aligned}
\label{eq:gauge-Tv-mixed}
\end{equation}
Both radial gamma factors are regular at $\epsilon=0$, and $v\ge0$.
Extract the common bounded factor $(\mu^2/(p^2+q_\perp^2))^{\epsilon/2}$. As
in~\eqref{eq:gauge-Tv-common}, $xq_\parallel^2\le M$ bounds the first
term by $v/\omega$ and the $\widehat q_\parallel^{\,2}$ term by
$\mathrm B(1+\omega,2-\epsilon/2)$. The $q_\perp^2$ term needs the $x$
integral first. With $y=q_\parallel^2/(p^2+q_\perp^2)$,
\begin{equation}
\int_0^1dx\,\frac{q_\parallel^2\,q_\perp^2}{M^2}
=\frac{q_\perp^2}{p^2+q_\perp^2}\int_0^1dx\,\frac{y}{(1+xy)^2}
=\frac{q_\perp^2}{p^2+q_\perp^2}\,\frac{y}{1+y}
\le\frac{q_\perp^2}{p^2+q_\perp^2}.
\label{eq:gauge-t-term}
\end{equation}
Thus $|\mathcal I_D(q)|$ has a bound independent of $q$ and $\epsilon$
for $0<\epsilon<2\omega$. At fixed physical components and fixed
$\widehat q^{\,2}$, the integrand of $R_A$ averages over the directions
of the continued part of $q$, and the fraction $q_\perp^2/\widehat
q^{\,2}$ has the moments~\eqref{eq:single-exchange-beta-average}. Its
mean is $\epsilon/(2\omega)$, so it concentrates at zero as
$\epsilon\to0$ at fixed $\omega$. Since $\Delta_p(q)$ does not depend
on how $\widehat q^{\,2}$ is split, we may average $\mathcal I_D$ over
this split first. With the integrable envelope~\eqref{eq:gauge-w-envelope},
dominated convergence then gives~\eqref{eq:gauge-Tv-common} in the
limit $\epsilon\to0$.
Adding the three contributions,
\begin{equation}
|R_A|\le C(p^2)^\omega,
\label{eq:gauge-R-bound}
\end{equation}
with $C$ independent of $\omega$. Therefore $R_A$ has no regulator pole
and stays bounded as $\omega\to0$. With the prefactor
$b_\omega^{-1}=O(\omega)$ in~\eqref{eq:gauge-alternating-reduction}, its
contribution to the level vanishes.

\section{The two-fermion Ward identity}
\label{app:charge-ward}

The charge test in section~\ref{sec:ward-two-fermion} compares the
independently subtracted fermion self-energy and current vertex.
We give their amplitudes and then show how the regulator-dependent
terms vanish in the ordered physical limit.

\subsection{The two-fermion amplitudes}
\label{app:ward-amplitudes}

We compute the self-energy and current vertex that enter
\eqref{eq:ward-residual}. The inverse propagator is
$G_{\lambda_L,\rm full}^{-1}
=i\kappa_++\Sigma_\psi+\Sigma_\phi+\Sigma_A$, and the proper
current vertex is $\tfrac i2\sigma^i+\Gamma_\psi^i+\Gamma_\phi^i+\Gamma_A^i$.
The diagrams use physical nonexceptional external momenta and the
Feynman-like gauge.

At fixed $\wreg$, the ultraviolet poles are proportional to
$i\kappa_+$ and $\sigma^i$. They are cancelled separately by the
counterterms~\eqref{eq:ward-counterterms}, with the finite
part~\eqref{eq:ward-finite-part-definition}.

\subsubsection{The self-energy and its finite term}

The Yukawa couplings~\eqref{eq:action} and propagators
\eqref{eq:props}, \eqref{eq:brst-input-kernels} and~\eqref{eq:GK}
give
\begin{equation}
 \begin{aligned}
 \Sigma_\psi(\kappa)
   &=\frac{2i}{\Nf b_\wreg}
       \int_\ell^{(D)}\!
       \frac{\ell_+}{(\ell^2)^\wreg(\kappa-\ell)^2},\\
 \Sigma_\phi(\kappa)
   &=\frac{2i}{\Nf b_\wreg}
       \int_\ell^{(D)}\!
       \frac{(\kappa-\ell)_+}{(\ell^2)^\wreg(\kappa-\ell)^2}.
 \end{aligned}
 \label{eq:ward-direct-selfenergies}
\end{equation}
The gaugino rule~\eqref{eq:gaugino-rule} includes
the half in its propagator. Here it cancels the spectator sum,
leaving the displayed coefficient. The $\phi$ contraction uses
$\sum_I\gamma^I\widetilde\gamma^I=4\mathbf1$.

Both integrals are instances of the vector bubble
\eqref{eq:main-scalar-convolution-proposal}. Put
$v=D/2-1=\wreg-\ereg/2$. The first becomes
\begin{equation}
 \begin{aligned}
 \Sigma_\psi(\kappa)
 &=\frac{2i\kappa_+}{\Nf b_\wreg}
   \Gamma(\wreg-v)
   \left(\frac{\kappa^2}{\mu^2}\right)^{v-\wreg}
   \mathcal Q(v,\wreg),\\
 \mathcal Q(v,\wreg)
 &=\frac{\Gamma(v)\Gamma(2+v-\wreg)}
 {(4\pi)^{1+v}\Gamma(\wreg)\Gamma(2+2v-\wreg)},\qquad
 \mathcal Q(\wreg,\wreg)=\frac{(4\pi)^{-1-\wreg}}{\Gamma(2+\wreg)}.
 \end{aligned}
 \label{eq:ward-selfenergy-bubble}
\end{equation}
Expanding the pole $\Gamma(\ereg/2)$ before subtraction gives
\begin{equation}
 [\Sigma_\psi(\kappa)]_{\mathrm{MS}}
 =\frac{2i\kappa_+}{\Nf b_\wreg}
 \left[-\left.\partial_v\mathcal Q\right|_{v=\wreg}
 -\left(\gamma_{\rm E}+\log\frac{\kappa^2}{\mu^2}\right)
 \mathcal Q(\wreg,\wreg)\right].
 \label{eq:ward-selfenergy-finite}
\end{equation}
Since $\partial_v\log\mathcal Q|_{v=\wreg}=-1/\wreg+O(1)$,
the derivative compensates $b_\wreg^{-1}=O(\wreg)$ and leaves
$i\kappa_+/\Nf$ in the physical limit. As in
subsection~\ref{sec:single-psi}, this term comes from the endpoint $x=0$
of the $\ell$ integral, where the $H$ momentum vanishes.

For the scalar graph, replace $\mathcal Q$ in the same calculation by
\begin{equation}
 \mathcal Q_\phi(v,\wreg)=
 (4\pi)^{-1-v}\frac{\Gamma(1+v)\Gamma(1+v-\wreg)}
              {\Gamma(\wreg)\Gamma(2+2v-\wreg)}.
 \label{eq:ward-scalar-selfenergy-coefficient}
\end{equation}
Equivalently, $\mathcal Q_\phi=v\mathcal Q/(1+v-\wreg)$ before subtraction.
Both $\mathcal Q_\phi$ and its $v$ derivative are $O(\wreg)$
at $v=\wreg$: the digamma arguments are near one or two, with
none near zero. The additional $b_\wreg^{-1}$ therefore gives
$[\Sigma_\phi]_{\mathrm{MS}}=O(\wreg^2/\Nf)$.
In the chosen gauge $G_{A,++}=0$, so both $\Sigma_A$ and
$\Gamma_A^i$ vanish. The action has no auxiliary coupling to
two $\lambda_L$ fields.

\subsubsection{Contracting the current vertex}

Insert the bilinear on the $\lambda_L$ line in the fundamental
loop of each charged induced field. With the
contractions~\eqref{eq:psi-source-kernels} for the gaugino
and~\eqref{eq:ward-yukawa-contractions} for the scalar, this gives
\begin{equation}
 \begin{aligned}
 \Gamma_\psi^i(\kappa+p,\kappa)
 &=\frac{2i\sigma^i}{\Nf b_\wreg^2}
   \int_\ell^{(D)}
    \frac{\ell_+(\ell+p)_+}
    {(\ell^2)^\wreg((\ell+p)^2)^\wreg(\kappa-\ell)^2}
   \int_r^{(d)}
    \frac{r_-(r+p)_-}{(r-\ell)^2r^2(r+p)^2},\\
 \Gamma_\phi^i(\kappa+p,\kappa)
 &=-\frac{2i\sigma^i}{\Nf b_\wreg^2}
   \int_\ell^{(D)}
    \frac{(\kappa-\ell)_+}
    {(\ell^2)^\wreg((\ell+p)^2)^\wreg(\kappa-\ell)^2}
   \int_r^{(d)}
    \frac{(r-\ell)_+r_-(r+p)_-}
         {(r-\ell)^2r^2(r+p)^2}.
 \end{aligned}
 \label{eq:ward-direct-vertices}
\end{equation}
The $r$ integrals use $d$, and the $\ell$ integrals use $D$.
The gaugino coefficient includes the independent propagators and
source vertex of~\eqref{eq:gaugino-rule}. The $\phi$ contraction
gives $2\sigma^i$ with the orientation fixed by
\eqref{eq:ward-yukawa-contractions}.

Multiplication by $p_+$ uses~\eqref{eq:current-identity}.
The propagator cancellations in its first two terms produce the
bubble
\begin{equation}
 \int_r^{(d)}\frac{r_-}{r^2(r-\ell)^2}
   =\frac{\ell_-}{2}\int_r^{(d)}\frac1{r^2(r-\ell)^2}
   =\frac{b_\wreg}{2}\ell_-(\ell^2)^{\wreg-1},
 \label{eq:ward-vector-bubble}
\end{equation}
and the same expression at $\ell+p$. Shifting the integration
variable in $\Sigma_\psi(\kappa+p)$ makes the neutral denominator
$(\kappa-\ell)^2$ common to both sides. The two bubble terms
then give the self-energy difference, apart from the
$\widehat\ell^{\,2}$ in
$\ell_+\ell_-=\ell^2-\widehat\ell^{\,2}$. The last term of
\eqref{eq:current-identity} leaves the fundamental-loop
$\widehat r^{\,2}$ integral. We retain both contributions below.

For the scalar vertex the extra numerator gives instead
\begin{equation}
 \int_r^{(d)}\frac{(r-\ell)_+r_-}{(r-\ell)^2r^2}
 =-\frac{b_\wreg}{2}(\ell^2)^\wreg
       \frac{1+\wreg-\wreg\widehat\ell^{\,2}/\ell^2}{1+2\wreg}.
 \label{eq:ward-direct-scalar-bubble}
\end{equation}
The second bubble again has argument $\ell+p$. This expression
is not simply the inverse scalar propagator at continued momentum.
The scalar Ward difference must retain that discrepancy together
with the fundamental-loop term, as in~\eqref{eq:ward-bound-scalar-direct}.

\subsection{Removing the regulators in the two-fermion identity}
\label{app:ward-two-fermion}

The contraction above has reduced the Ward test to the difference
\begin{equation}
 \mathcal W_X^i(\kappa,p)=p_+\Gamma_X^i(\kappa+p,\kappa)
 -\tfrac12[\Sigma_X(\kappa+p)-\Sigma_X(\kappa)]\sigma^i.
 \label{eq:ward-appendix-amplitude-difference}
\end{equation}
We must show that its minimally subtracted finite part vanishes
as $\wreg\to0$. The external invariants remain fixed and positive.
We use $d=2+2\wreg$, $D=2+2v$, $v=\wreg-\ereg/2$ and the
outer measure $\intq{\ell}$. The only fundamental triangle needed
for the gaugino difference is
\begin{equation}
 {I_{\widehat r}}(\ell,p)=\int_r^{(d)}
  \frac{\widehat r^{\,2}}{(r-\ell)^2r^2(r+p)^2}.
 \label{eq:ward-appendix-Ihat}
\end{equation}

\subsubsection{Gaugino exchange}

The two uncancelled terms have different origins and different
ultraviolet behaviour. The first comes from the continued inverse
propagator, the second from the hatted numerator in the fundamental
triangle. Substitution in the outer integral gives
\begin{equation}
 \begin{aligned}
 \mathcal W_\psi^i
 &=\left[\frac{iJ_{\rm inv}}{\Nf b_\wreg}
       +\frac{2ip_-J_{\rm ev}}{\Nf b_\wreg^2}\right]\sigma^i,\\
 J_{\rm inv}
 &=\intq{\ell}\frac{\widehat\ell^{\,2}}{(\kappa-\ell)^2}
    \left[\frac{\ell_+(\ell^2)^{-\wreg}}{((\ell+p)^2)}
          -\frac{(\ell+p)_+((\ell+p)^2)^{-\wreg}}{(\ell^2)}\right],\\
 J_{\rm ev}
 &=\intq{\ell}\frac{\ell_+(\ell+p)_+}{(\ell^2)^\wreg ((\ell+p)^2)^\wreg(\kappa-\ell)^2}
       {I_{\widehat r}}(\ell,p).
 \end{aligned}
 \label{eq:ward-bound-psi-split}
\end{equation}
We evaluate the pole-bearing integral $J_{\rm inv}$ first. Combining
its denominators with $\alpha+\beta+\gamma=1$ and shifting $\ell$ introduces
\begin{equation}
 \begin{aligned}
 \Delta_1&=\alpha\beta p^2+\alpha\gamma \kappa^2
                         +\beta\gamma(\kappa+p)^2,
 &u_1&=-\beta p+\gamma \kappa,\\
 \Delta_2&=\alpha\beta p^2+\alpha\gamma(\kappa+p)^2
                         +\beta\gamma \kappa^2,
 &u_2&=\beta p+\gamma(\kappa+p).
 \end{aligned}
 \label{eq:ward-bound-inverse-parameters}
\end{equation}
The external momenta have no hatted components, so the shifted
$\widehat\ell^{\,2}$ contracts to a factor $v$. The linear numerator
leaves $u_{1+}$ or $u_{2+}$, and the integral becomes
\begin{equation}
 \begin{aligned}
 J_{\rm inv}&=\Gamma(\wreg-v)\mathcal F(v,\wreg),\\
 \mathcal F(v,\wreg)
 &=\frac{(4\pi)^{-1-v}v}{\Gamma(\wreg)}
   \int_\triangle\!d\alpha\,d\beta\,\alpha^{\wreg-1}
   \left[u_{1+}\left(\frac{\Delta_1}{\mu^2}\right)^{v-\wreg}
        -u_{2+}\left(\frac{\Delta_2}{\mu^2}\right)^{v-\wreg}\right].
 \end{aligned}
 \label{eq:ward-bound-inverse-exact}
\end{equation}
At $v=\wreg$ the parameter integral is $O(1/\wreg)$,
so $\mathcal F(\wreg,\wreg)=O(\wreg)$. Expanding
$\Gamma(\wreg-v)$, including the $v$ dependence of its
coefficient, gives
\begin{equation}
 [J_{\rm inv}]_{\mathrm{MS}}
 =-\left.\partial_v\mathcal F\right|_{v=\wreg}
   -\gamma_{\rm E}\mathcal F(\wreg,\wreg)
 =O(1).
 \label{eq:ward-bound-inverse-finite}
\end{equation}
To see the bound, note that the two $\Delta_i$ are bounded by
positive multiples of $\alpha\beta+\alpha\gamma+\beta\gamma$.
Their endpoint logarithms are integrable. The weight
$\alpha^{\wreg-1}$ gives at most $1/\wreg$, while the logarithmic
part of $\partial_v\mathcal F$ has the factor
$\wreg/\Gamma(\wreg)=O(\wreg^2)$. Differentiating the explicit
$v$ factor leaves a bounded term. Thus $J_{\rm inv}$, after
subtraction, is multiplied by $b_\wreg^{-1}=O(\wreg)$ and makes
no contribution to the physical Ward identity.

For $J_{\rm ev}$ we need a bound, rather than its finite value.
Feynman parameters $x+y+z=1$ in the fundamental loop give
\begin{equation}
 \begin{aligned}
 I_{\widehat r}
 &=\frac{\Gamma(1-\wreg)}{(4\pi)^{1+\wreg}}\left[
   \wreg\int_\triangle\Delta^{\wreg-1}
  +(1-\wreg)\widehat\ell^{\,2}
       \int_\triangle x^2\Delta^{\wreg-2}\right],\\
 \Delta&=xy\ell^2+xz(\ell+p)^2+yzp^2.
 \end{aligned}
 \label{eq:ward-bound-I1-outer}
\end{equation}
Writing $y=(1-x)t$, $z=(1-x)(1-t)$ gives
$\Delta=x(1-x)Q$, where
\begin{equation}
 Q=(\ell+(1-t)p)^2+\frac{t(1-t)p^2}{x}
   \geq t(\ell^2)+(1-t)((\ell+p)^2).
 \label{eq:ward-bound-Q}
\end{equation}
The two parameter weights are now explicit:
\begin{equation}
 I_{\widehat r}=\frac{\Gamma(1-\wreg)}{(4\pi)^{1+\wreg}}
 \int_0^1dt\int_0^1dx\,
 \left[
 \frac{\wreg x^{\wreg-1}(1-x)^\wreg}{Q^{1-\wreg}}
 +\frac{(1-\wreg)\widehat\ell^{\,2}
 x^\wreg(1-x)^{\wreg-1}}{Q^{2-\wreg}}
 \right].
 \label{eq:ward-hatted-parameter-weights}
\end{equation}
Combine these denominators with the outer ones before bounding
the numerator. The Gaussian contraction of two plus components
vanishes. The surviving numerator is $h_+(h+p)_+$, where $h$
is a convex combination of $0,-p,\kappa,-(1-t)p$, so it is
bounded by the fixed external momenta. Taking absolute values of
$\ell_+(\ell+p)_+$ before this integration would lose that
cancellation and give an unnecessary ultraviolet divergence.

The hatted numerator in the second term obeys
$\int^{(D)}\widehat\ell^{\,2}\cdots
=4\pi v\int^{(D+2)}\cdots$. Both $x$ integrals give
$\mathrm B(\wreg,1+\wreg)$ after using
the lower bound on $Q$, and together with the prefactor
$\Gamma(1-\wreg)/(4\pi)^{1+\wreg}$ this is $b_\wreg/2$. The remaining $t$ integral can be bounded
by its endpoint values, since for small positive $\wreg$ the
negative power is convex:
\begin{equation}
 \int_0^1\!dt\,
 [t\ell^2+(1-t)(\ell+p)^2]^{\wreg-j}
 \leq (\ell^2)^{\wreg-j}+((\ell+p)^2)^{\wreg-j},
 \quad j=1,2.
 \label{eq:ward-triangle-bound-step}
\end{equation}
Combining these powers with the two induced denominators gives,
after $v\to\wreg$, a bound on $|J_{\rm ev}|$ by
a constant depending only on the external momenta times
\begin{equation}
 \begin{aligned}
 &\frac{\wreg b_\wreg}{2}
   \bigl[\mathcal T_d(1,\wreg,1)+\mathcal T_d(\wreg,1,1)\bigr]\\
 &\quad+2\pi\wreg(1-\wreg)b_\wreg
   \bigl[\mathcal T_{d+2}(2,\wreg,1)
        +\mathcal T_{d+2}(\wreg,2,1)\bigr],\\
 &\mathcal T_m(a,b,c)=\int\frac{d^m\ell}{(2\pi)^m}
                      \frac1{(\ell^2)^a((\ell+p)^2)^b((\kappa-\ell)^2)^c}.
 \end{aligned}
 \label{eq:ward-bound-positive-triangles}
\end{equation}
Each triangle is $O(1/\wreg)$. Indeed, the possible soft
enhancements occur at the separate points $0,-p,\kappa$, and
each is at most $\int_0^r ds\,s^{-1+2\wreg}$. The ultraviolet
tail is $s^{-3}$. They add rather than multiply. The estimates
also hold for $v$ near $\wreg$ at fixed positive $\wreg$, so
$J_{\rm ev}$ has no outer $\ereg$ pole. Since
$\wreg b_\wreg=O(1)$, the bound is $O(1/\wreg)$.
Its factor $b_\wreg^{-2}=O(\wreg^2)$ in
\eqref{eq:ward-bound-psi-split} makes the Ward difference
$O(\wreg/\Nf)$, as required in~\eqref{eq:ward-direct-psi-finite}.

\subsubsection{Scalar exchange}

The scalar vertex uses the triangle $T_\wreg$ defined
in~\eqref{eq:phiphi-graph}. Keeping both its hatted contribution
and the discrepancy between the bubble
\eqref{eq:ward-direct-scalar-bubble} and the inverse propagator,
the difference on the induced line is
\begin{equation}
 D_\phi=\frac{p_+(\ell^2)^{-\wreg}((\ell+p)^2)^{-\wreg}}{\Nf b_\wreg^2}
            T_\wreg(\ell,p)
       -\frac{(\ell^2)^{-\wreg}-((\ell+p)^2)^{-\wreg}}{2\Nf b_\wreg}.
 \label{eq:ward-bound-scalar-direct}
\end{equation}
The outer integral is
\begin{equation}
 \mathcal W_\phi^i=-2i\intq{\ell}
 \frac{(\kappa-\ell)_+}{(\kappa-\ell)^2}D_\phi\,\sigma^i.
 \label{eq:ward-bound-closures}
\end{equation}
This form keeps the terms that must be subtracted together.

Use the leading expression $\widetilde T_\wreg$ in
\eqref{eq:phiphi-reference} and its remainder
\eqref{eq:phiphi-triangle-UV}. After multiplication by the neutral
fermion propagator in~\eqref{eq:ward-bound-closures}, the
remainder has an integrable radial tail
$R^{-2}(1+\log R)$, where $R=|\ell|$. The term proportional to
$\ell_+p_-^2(p^2)^{\wreg-1}/\ell^2$ in
$\widetilde T_\wreg$ leaves the tail
$\ell_+^2(\ell^2)^{-2\wreg-2}$, whose angular integral is zero.
Corrections gain an inverse power of $R$.

The endpoint bound~\eqref{eq:phiphi-collision} controls the
compact regions. The neutral fermion pole at $\ell=\kappa$ is
also integrable. For the propagator difference in
\eqref{eq:ward-bound-scalar-direct}, use
\begin{equation}
 |(\ell^2)^{-\wreg}-((\ell+p)^2)^{-\wreg}|
 \leq\wreg|\log (\ell^2)-\log ((\ell+p)^2)|
                \max((\ell^2)^{-\wreg},((\ell+p)^2)^{-\wreg}).
 \label{eq:ward-bound-endpoint}
\end{equation}
With their prefactors, these contributions to $\mathcal W_\phi^i$
are $O(\wreg^2/\Nf)$. Only the following large-$\ell$ term still
requires subtraction:
\begin{equation}
 D_{\phi,\rm hard}
 =\frac{\wreg (\ell^2)^{-\wreg-1}}{2\Nf b_\wreg}
   \left[p_+\ell_-\frac{-\wreg+(1-\wreg)u}{1+2\wreg}
                     -p_-\ell_+\right].
 \label{eq:ward-bound-scalar-hard}
\end{equation}
After contraction with the
leading neutral propagator, the $p_-\ell_+$ term has zero
angular integral. For the other term, the normalised angular
measure~\eqref{eq:full-angular-measure} gives
\begin{equation}
 \int d\Omega_D\,(1-u)=\frac1{1+v},\qquad
 \int d\Omega_D\,u(1-u)
 =\frac{v}{(1+v)(2+v)}.
 \label{eq:ward-scalar-angular}
\end{equation}
The coefficient of its radial pole is therefore determined by
\begin{equation}
 \mathcal Q_{\rm UV}(v,\wreg)
 =\frac{(4\pi)^{-1-v}}{\Gamma(1+v)}
   \frac{v-2\wreg-2\wreg v}
        {(1+2\wreg)(1+v)(2+v)}.
 \label{eq:ward-bound-scalar-H}
\end{equation}
Above a fixed radius $\Lambda$, the contribution is
$i\wreg p_+\sigma^i\mathcal Q_{\rm UV}(v,\wreg)
(\Lambda/\mu)^{2(v-\wreg)}/
[\Nf b_\wreg(\wreg-v)]$. Its finite part is
\begin{equation}
 -\frac{i\wreg p_+\sigma^i}{\Nf b_\wreg}
  \left[\left.\partial_v\mathcal Q_{\rm UV}\right|_{v=\wreg}
       +2\mathcal Q_{\rm UV}(\wreg,\wreg)\log(\Lambda/\mu)\right]
 =O(\wreg^2/\Nf).
 \label{eq:ward-bound-scalar-finite}
\end{equation}
The estimate follows from
$\mathcal Q_{\rm UV}(\wreg,\wreg)=-\wreg(4\pi)^{-1-\wreg}/\Gamma(3+\wreg)$
and $\partial_v\mathcal Q_{\rm UV}|_{v=\wreg}=O(1)$.
The arbitrary radius cancels against the remainder.
This proves~\eqref{eq:ward-direct-scalar-finite}.

The finite-part operation is linear, so subtracting these
differences compares the two separately minimally subtracted
amplitudes in~\eqref{eq:ward-direct-selfenergies} and
\eqref{eq:ward-direct-vertices}. No finite term has been chosen
to enforce the identity. The bounds use distinct soft centres
and are not uniform as an external invariant vanishes.
At the nonzero momenta used in the test, dividing the vanishing
Ward difference by $p_+$ and using
\eqref{eq:ward-direct-selfenergy-results} gives the vertex and
canonical charge in~\eqref{eq:ward-test} and
\eqref{eq:ward-canonical-charge}.

\end{document}